\documentclass{JFM-FLM_Au}
\useAMSsubequations
\usepackage{graphicx}
\usepackage{array}
\usepackage{bm}
\usepackage{xcolor}

\newcommand{\q}{\bm{q}}
\newcommand{\f}{\bm{f}}
\newcommand{\M}{\mathsfbi{M}}
\newcommand{\J}{\mathsfbi{J}}

\newcommand{\EMS}{E_{\mathrm{MS}}}
\newcommand{\EES}{E_{\mathrm{ES}}}
\newcommand{\qms}{\q_{\mathrm{MS}}}
\newcommand{\thetav}{\bm{\theta}}
\newcommand{\dv}{\bm{\delta}}
\newcommand{\Fl}{\boldsymbol{\Phi}}

\makeatletter
\renewcommand\paragraph[1]{\par\addvspace{6\p@ \@plus 3\p@ \@minus 2\p@}%
  \noindent\phantomsection{\normalfont #1}\enskip\ignorespaces}
\makeatother

\lefttitle{C. Leclercq and J. King}
\righttitle{Landing on the edge}

\title{Landing on the edge: minimal seeds and their sensitivity to parameters}

\author{Colin Leclercq\aff{1} \and James King\aff{2,3}}

\affiliation{\aff{1}DAAA, ONERA, Institut Polytechnique de Paris, 92190 Meudon, France\\
\aff{2}Institute for Mechanical Systems, ETH Zurich, Zurich, Switzerland\\
\aff{3}Department of Mathematics, ETH Zurich, Zurich, Switzerland}

\corresau{Colin Leclercq, \email{colin.leclercq@onera.fr}}

\makeatletter
\def\ps@titlepage{\let\@mkboth\@gobbletwo
  \def\@oddhead{\hbox to \textwidth{\normalfont\indexsize\itshape Preprint\hfill}}\let\@evenhead\@oddhead
  \def\@oddfoot{\hfil \thepage\hfil}\let\@evenfoot\@oddfoot}
\def\ps@headings{\let\@mkboth\markboth
  \def\@oddhead{\hfill{\itshape\@righttitle}\hfill}\def\@evenhead{\hfill{\itshape\@lefttitle}\hfill}%
  \def\@oddfoot{\hfil \thepage\hfil}\let\@evenfoot\@oddfoot}
\usepackage{etoolbox}
\patchcmd{\@maketitle}{(Received xx; revised xx; accepted xx)}{}{}{\typeout{CHECK: date line not removed}}
\makeatother
\begin{document}
\maketitle

\begin{abstract}
The minimal seed is the least-energy perturbation that triggers turbulence in a
subcritical shear flow. It is usually computed by direct--adjoint looping with
bisection on the initial energy, which gives a few digits and no derivative. We compute it instead as the point of the stable manifold
of the edge state closest to the laminar state. A landing condition imposes this: at a
finite horizon, the trajectory has no component
along the unstable direction of the edge state (equilibrium, travelling
wave or periodic orbit). The energy $\EMS$ of the seed becomes the optimal value of a
smooth constrained problem. The multiplier of the landing condition gives
its derivative with respect to all parameters from one adjoint integration. However, the
stable manifold repels trajectories. The condition is therefore only meaningful for
initial conditions in a thin band around this manifold, and for a window of horizons. After
each descent step, a correction brings the iterate back onto the manifold, so that the next
step starts within the band. In the Waleffe,
Moehlis--Faisst--Eckhardt and Barkley models, we obtain $\EMS$ to ten to
thirteen digits with $15$ to $150$ times fewer time integrations than the
classical approach needs for three to six digits. Its sensitivities to model
parameters agree with finite
differences of recomputed seeds to $5\times10^{-8}$. In plane
Couette flow at $Re=400$, the seed that we find lies on the stable manifold of an equilibrium of
lower energy than that found by edge tracking, and $\EMS$
varies locally like $Re^{-3.36}$.
\end{abstract}

\section{Introduction}
\label{sec:intro}

Subcritical shear flows become turbulent although their laminar state is
linearly stable. Transition therefore requires a perturbation of finite
amplitude, and the question of \emph{how large} this perturbation must be is a
question about the size of the basin of attraction of the laminar state. The
most economical way of crossing the boundary of this basin was first defined
and computed by \citet{cossu2004,cossu2005} for low-dimensional models of
transition, as the `nonlinear optimal perturbation' of least energy that does
not relaminarize. He showed that it must be a minimum of the energy along its
own trajectory. In a two-dimensional model, it is the point of the
basin boundary closest to the laminar state. For the Navier--Stokes equations,
it was computed almost simultaneously in pipe flow by \citet{pringle2010}, who
named it the \emph{minimal seed}, in the boundary layer by
\citet{cherubini2010,cherubini2011}, and in plane Couette flow by
\citet{monokrousos2011}. Since then, it has been computed in many
configurations~\citep{pringle2012,rabin2012,duguet2013,cherubini2015}, which
are reviewed by \citet{kerswell2014} and \citet{kerswell2018}. If $\EMS$
denotes the energy of the minimal seed, its amplitude $(2\EMS)^{1/2}$ is the
radius, in the energy norm, of the largest ball around the laminar state in
which no perturbation triggers turbulence.

All of these computations use the same construction. At a prescribed initial
energy $E_0$ and a long horizon $T$, the energy reached at time $T$ is
maximized by direct--adjoint looping (DAL). The smallest value of $E_0$ at
which the optimal perturbation triggers turbulence is then found by bisection.
\citet{juniper2011} used a variant of this construction to find the `most
dangerous initial state' of a thermoacoustic model, in which the amplitude of a
short-horizon optimum is reduced until its trajectory neither grows nor
decays. The construction is robust and only needs a time stepper and its
adjoint. However, it has two structural limitations.

(i)~It approaches the answer from above, and the approach is costly. A
perturbation only counts as supercritical if it has become turbulent by time
$T$. Since perturbations close to the minimal seed stay near the edge state for a
time that diverges as their energy approaches $\EMS$, the threshold found at
horizon $T$ exceeds $\EMS$. Long horizons reduce this
bias, but they are expensive and degrade the optimization itself. Once trial
trajectories reach turbulence, the final energy depends on the initial
condition with an exponential sensitivity, and the iteration stops converging.
This failure has become the diagnostic of the
threshold~\citep{pringle2012,kerswell2014}. Moreover, each bisection step
halves the interval of energies at the cost of a complete optimization. In
practice, $\EMS$ is therefore only known to a few digits.

(ii)~It returns a number but no derivative. For linear instabilities, the
sensitivity of an eigenvalue to a modification of the base flow or to a steady
force is obtained from one adjoint
calculation~\citep{giannetti2007,marquet2008,luchini2014}, which has made
stability analysis a tool for design. The threshold of a subcritical transition
has no such counterpart, as the dependence of $\EMS$ on the Reynolds number, on
the geometry or on a control law requires a new campaign for every parameter
value. In principle, finite differences between neighbouring values give the
derivative. However, every energy must then be known much more accurately than the small
difference between them, for each parameter, which is too costly with a bisection. As a consequence, scaling exponents of transition thresholds, a
long-standing question~\citep{trefethen1993,baggett1997,duguet2013}, are
estimated from a handful of points. Similarly, controls designed to enlarge the
laminar basin have been assessed by computing the minimal seed for a few values
of the control parameters~\citep{rabin2014,marensi2019}, or by scanning them
for a related objective such as the probability of
relaminarization~\citep{pershin2022}. Maximizing $\EMS$ over many feedback
gains is out of reach without its gradient.

These limitations are not intrinsic to the minimal seed.
If every trajectory on the boundary of the basin of attraction of a stable
equilibrium, such as the laminar state, converges to an
equilibrium or a periodic orbit, this boundary is, under generic conditions, the
union of the stable manifolds of these equilibria and periodic
orbits~\citep{chiang1988}.
In subcritical shear flows, the central invariant set in the
boundary is the \emph{edge state}, a relative attractor within the
boundary that has a single unstable direction transverse to
it~\citep{skufca2006,schneider2007,schneider2008}.
For instance, \citet{kawahara2005} identified the local stable manifold of a
periodic orbit of minimal plane Couette flow as a separatrix between the
laminar and turbulent basins. When turbulence is transient, as it is in small
domains, the laminar state is the only attractor and there is no basin
boundary. In that case, the stable manifold of the edge state separates the
perturbations that decay directly from those that first go through a turbulent
episode. We call this separating surface the \emph{edge} in both
cases~\citep{skufca2006}. The minimal seed is the point of that manifold
closest to the laminar state~\citep{cossu2004}, and the optimal trajectory
approaches the edge state before it either decays or
escapes~\citep{pringle2010,rabin2012}.

In the present paper, we take this characterization as the \emph{definition}
and compute the minimal seed directly from it. We express membership of
the stable manifold by a \emph{landing condition}, which requires that the
trajectory from the seed has no component along the unstable direction of the
edge state once it has reached the neighbourhood of that state. The closest
point is then a stationary point of a Lagrangian. Importantly, the loop of
forward and adjoint integrations of the classical computation is kept, and
only the terminal datum of the adjoint changes, from the final state to the
adjoint unstable direction of the edge state.

The stable manifold is as smooth as the flow itself, both for a hyperbolic
equilibrium and for a periodic orbit or the group orbit of a travelling wave
that is normally hyperbolic~\citep{hirsch1977,guckenheimer1983}. Therefore, the
minimal seed is the solution of a smooth constrained problem, and $\EMS$ is a
differentiable function of the parameters wherever the minimizer is
nondegenerate. In particular, the Lagrange multiplier of the landing condition
gives its derivative with respect to all parameters from a single adjoint
integration. Moreover, since trajectories on the manifold approach the edge
state exponentially fast, the error of the landing condition decays
exponentially with the horizon. This means that $\EMS$ is obtained to round-off
rather than to the tolerance of a bisection.

However, the edge state is repelling, and any trajectory that starts slightly
off the stable manifold leaves it exponentially fast. As a consequence, the
landing condition only measures the distance to the manifold in an
exponentially thin band around it and within a window of horizons. We
therefore follow each descent step by a correction along the normal to the
constraint surface, which brings the iterate back onto it.
We first formulate the problem and its sensitivity for an edge state that is a
saddle point (\S\,\ref{sec:method}). The extension to travelling waves and
periodic orbits is detailed in appendix~\ref{sec:extension}. Next, we present the
algorithm and explain on a planar model what each of its ingredients prevents
(\S\,\ref{sec:algorithm}). Finally, \S\,\ref{sec:results} gives the results.

Edge states are not, in general, fixed points. They are travelling waves in
pipe flow restricted to a symmetry subspace~\citep{duguet2008} and in Barkley's
model of puffs~\citep{barkley2016,frishman2022}. Moreover, they are periodic
orbits in plane Couette flow in a minimal
domain~\citep{kawahara2001,kawahara2005,vanveen2011}, in the asymptotic suction
boundary layer~\citep{kreilos2013}, in plane Poiseuille
flow~\citep{zammert2014} and in low-order models~\citep{kim2008}. In pipe flow
without symmetry restriction, they are
chaotic~\citep{schneider2007,duguet2008}, a case that we only address in the
discussion of \S\,\ref{sec:discussion}. The formulation therefore has to treat a
\emph{family} of anchor points, namely the group orbit of a travelling wave or
the closed curve of a periodic orbit. We show that this costs one additional
unknown per continuous symmetry or time direction, the phase of the closest
point, together with a gauge condition that keeps the system square.

The ingredients we use are not new in isolation. First-order optimality
conditions for nonlinear optimal perturbations underlie all DAL
computations~\citep{kerswell2014}, and boundary-value formulations of orbit
segments ending on stable manifolds are classical in the computation of
invariant manifolds and connecting orbits~\citep{krauskopf2007}. There, an
orbit that reaches a stationary point in infinite time is truncated to a finite
interval by asymptotic boundary conditions at its ends. As for the landing
condition, the resulting error decays exponentially with the length of the
interval~\citep{beyn1990}. Furthermore, adjoint-based and variational
computations of connecting orbits have been carried to shear
flows~\citep{farano2019,ashtari2023}, and \citet{kaszas2024} captured a piece of
the edge in pipe flow as a spectral submanifold~\citep{haller2016}. Closest to the present work,
\citet{cherubini2015} minimized the initial energy of perturbations required to
come within a prescribed distance of the edge state at a finite time, and
observed that this energy levels off at the minimal-seed energy as the time
grows. However, constraining the trajectory to reach the edge \emph{state}
makes the answer depend on the tolerance and on the time. In contrast,
constraining it to lie on the stable \emph{manifold}, as we do, leaves an error
that decays exponentially with the horizon, down to round-off.

Our contribution is to combine these ingredients so that the minimal seed
becomes a well-posed problem with a computable sensitivity, for edge states
that are fixed points, travelling waves or periodic orbits. Specifically, we
provide
\begin{itemize}
\item the landing condition, which expresses membership of the stable manifold
  at a finite horizon;
\item the sensitivity of the threshold energy to any parameter, from the
  multiplier of the landing condition;
\item a descent that stays on the constraint and does not need an initial
  guess close to the minimal seed;
\item an analysis of what makes a descent on a repelling manifold fail, and of
  what prevents it;
\item a matrix-free Newton step on the optimality system.
\end{itemize}

We demonstrate the method on four systems of increasing size, which cover the
three types of edge object, and we compute and check sensitivities in each. In
the four-mode model of \citet{waleffe1997}, whose edge state is a fixed point,
we follow $\EMS$ over two decades of Reynolds number and obtain its sensitivity
to every model parameter. In the nine-mode model of \citet{moehlis2004}, whose
edge state is an unstable periodic orbit~\citep{kim2008}, the minimal seed lies
$29\%$ lower in energy than a recent estimate obtained with a finite-horizon
optimal perturbation. Next, we consider Barkley's model of transitional pipe
flow~\citep{barkley2016}, which consists of two partial differential equations
and whose edge state, the `decay edge' of a puff~\citep{frishman2022}, is a
travelling wave. To our knowledge, its minimal seed is computed here for the
first time. Finally, in plane Couette flow in the domain of
\citet{gibson2008,gibson2009}, edge tracking finds the lower-branch equilibrium
of \citet{nagata1990}. However, the seed that we find lies on the stable
manifold of another equilibrium, of lower energy.

\section{Formulation}
\label{sec:method}

We consider an autonomous system $\dot\q=\f(\q;\bm\gamma)$ with
$\q\in\mathbb R^n$, which is the spatial discretization of a flow. The state
$\q$ is the perturbation about a linearly stable base state, the laminar state
$\q=\bm 0$. The vector $\bm\gamma$ collects the parameters, such as the Reynolds
number, the geometry, model coefficients or control gains. We denote the flow
map over a horizon $T$ by $\Fl_T$, so that $\Fl_T(\q_0)$ is the state reached at
time $T$ by the trajectory that starts from $\q_0$ at $t=0$.

We compare states with the energy scalar product $\langle\bm x,\bm
y\rangle=\bm x^{\top}\M\bm y$. The symmetric positive-definite matrix $\M$
contains the quadrature weights of the discretization, which makes
$\langle\cdot,\cdot\rangle$ the discrete counterpart of the $L^2$ scalar product
of the velocity fields. With the associated norm $\|\bm x\|=\langle\bm x,\bm
x\rangle^{1/2}$, the energy is $E(\q)=\tfrac12\|\q\|^2$. Every scalar product,
norm, distance, adjoint and gradient below refers to this structure. In
particular, the adjoint $\mathsfbi A^{\dagger}=\M^{-1}\mathsfbi A^{\top}\M$ of a
linear operator $\mathsfbi A$ is defined by $\langle\mathsfbi A\bm x,\bm
y\rangle=\langle\bm x,\mathsfbi A^{\dagger}\bm y\rangle$, and the gradient of $E$
is $\q$ itself. The Euclidean structure of $\mathbb R^n$ depends on the
discretization and has no physical meaning. Therefore, it only enters the
implementation (appendix~\ref{app:implementation}). For an incompressible flow,
$\q$ collects independent degrees of freedom of a divergence-free
discretization, so that $\M$ is positive definite.

\subsection{An introductory example: the planar model}
\label{sec:planar}

We illustrate the argument on a planar model with $\q=(x,y)$ and
$E=\tfrac12(x^2+y^2)$, which is built to have the geometry of a subcritical
transition. It reads
\begin{equation}
  \dot x=\lambda_u\,z\Bigl(1+\frac{z}{z_L}\Bigr)\Bigl(1-\frac{z}{z_T}\Bigr)+y\,\dot y,\qquad
  \dot y=\lambda_s\bigl(y-y_e-c_1z-c_2z^2\bigr),\qquad
  z=x-2-\frac{y^2}{2},
  \label{eq:planar}
\end{equation}
with $\lambda_u=0.9489$, $\lambda_s=-0.6778$, $z_L=2$, $z_T=1.8$, $y_e=1.45$,
$c_1=0.0949$ and $c_2=-0.3151$. The parabola $x=2+y^2/2$ is invariant, and the
variable $z$ is the signed offset from it along $x$. Indeed, $\dot z=\dot
x-y\,\dot y$ vanishes on the parabola $z=0$. Since $y$ relaxes to $y_e$ there,
the parabola is the stable manifold of the saddle point $\q_e=(3.05,1.45)$,
whose eigenvalues are $\lambda_u$ and $\lambda_s$. The parabolas $z=-z_L$ and
$z=z_T$ are also invariant. The coefficients $c_1$ and $c_2$ place the two
attractors on them, namely the laminar state $L=(0,0)$ and a `turbulent' state
$(3.98,0.6)$. The minimal seed is the point $(2,0)$ of the parabola $z=0$, with
$\EMS=2$. We integrate the model with the classical fourth-order Runge--Kutta
scheme and a time step of $0.01$ (script \texttt{planar.py} of the code that
accompanies the paper).

\subsection{The classical approach, and why it gives no sensitivity}
\label{sec:classical}

\begin{figure}[t]
  \centering
  \includegraphics[width=\textwidth]{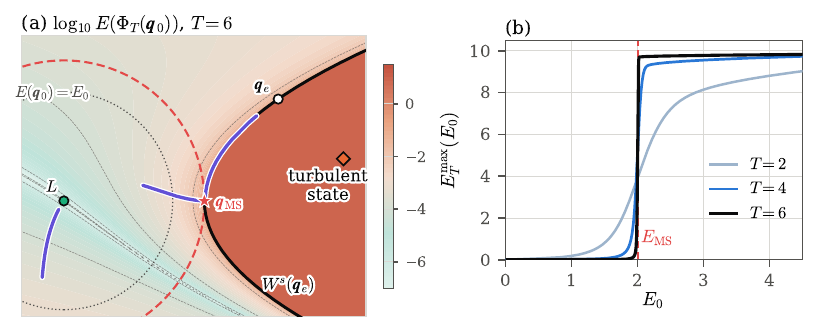}
  \caption{The classical characterization of the minimal seed, on the planar
    model~\eqref{eq:planar}. (a)~Energy $E(\Fl_T(\q_0))$ reached at $T=6$ from every initial
    condition $\q_0$ of the plane (logarithmic colour scale), with the stable
    manifold $W^s(\q_e)$ of the edge state, the laminar state $L$ and the
    turbulent state. Dotted circle: an initial energy $E(\q_0)=E_0$; dashed:
    $E_0=\EMS$, which touches $W^s(\q_e)$ at the minimal seed $\qms$ (star).
    Violet: the initial conditions that maximize the final energy for each fixed
    initial energy $E_0$. Beyond $\EMS$, they lie just past the crossing of the
    circle with $W^s(\q_e)$.
    (b)~Maximal final energy~\eqref{eq:emax} against the initial energy: a
    smooth curve that steepens into a step at $\EMS$ as $T$ grows.}
  \label{fig:classical}
\end{figure}

The classical
computation~\citep{pringle2010,cherubini2010,monokrousos2011,kerswell2014}
rests on the energy $E(\Fl_T(\q_0))$ reached at time $T$ from an initial
condition $\q_0$ of prescribed energy $E_0$. The maximal final energy
\begin{equation}
  E_T^{\max}(E_0)=\max_{E(\q_0)=E_0}\ E\bigl(\Fl_T(\q_0)\bigr)
  \label{eq:emax}
\end{equation}
is computed by direct--adjoint looping (DAL). The gradient of the final energy
with respect to $\q_0$ is the adjoint field at $t=0$ launched from the final
state. This gradient is projected on the sphere $E(\q_0)=E_0$ and followed by an
ascent method. \citet{monokrousos2011} and \citet{duguet2013} maximize the
dissipation averaged over $[0,T]$ instead of the final energy, which does not
affect the argument below.

Below the minimal-seed energy, every initial condition decays, and
$E_T^{\max}(E_0)$ is small at long horizons. Above it, some initial conditions
reach turbulence, and $E_T^{\max}(E_0)$ is of the order of the turbulent energy.
Therefore, $E_T^{\max}$ tends to a step as $T\to\infty$, and $\EMS$ is the
location of this step (figure~\ref{fig:classical}b;
\citealt{kerswell2014}, figure~3). In state space, the graph of the final energy
has a cliff along the stable manifold of the edge state. As soon as the sphere
$E(\q_0)=E_0$ crosses the cliff, the maximizer jumps to its far side
(figure~\ref{fig:classical}a). In practice, the step is located by bisection on
$E_0$, where each bisection step is a complete non-convex optimization.
Alternatively, it is identified as the lowest energy at which the ascent stops
converging because the trial trajectories have become
turbulent~\citep{pringle2012,kerswell2014}. We call the construction described
above the \emph{classical approach}, i.e.\ a maximization by DAL at fixed initial
energy together with a search on that energy. A variant by \citet{juniper2011}
belongs to this class. It alternates between a maximization of the growth over a
short horizon and a reduction of the amplitude, until the trajectory neither
grows nor decays.

Since the classical approach characterizes $\EMS$ by a jump, and not as the
optimal value of a smooth problem, it does not yield sensitivities with respect
to parameters. At a finite horizon, $E_T^{\max}$ is smooth, but the location of
its steep part carries a bias that depends on the horizon. Moreover, long
horizons bring back the exponential sensitivity of turbulent trajectories. To
compute derivatives of $\EMS$ by finite differences, we would have to evaluate
$\EMS$ at neighbouring values of each parameter. Each evaluation requires a
complete bisection campaign, which would have to be converged to an accuracy
that is prohibitively expensive for bisection. Gradients with respect to many
parameters, such as the gains of a feedback law, are even further out of reach.
We therefore need a formulation in which $\EMS$ is the optimal value of a smooth
constrained problem. Its derivative then follows from the Lagrange multiplier of
the constraint. The geometry of the minimal seed provides such a formulation.

\subsection{The minimal seed as the closest point of a stable manifold}
\label{sec:closest}

\begin{figure}[t]
  \centering
  \includegraphics[width=0.96\textwidth]{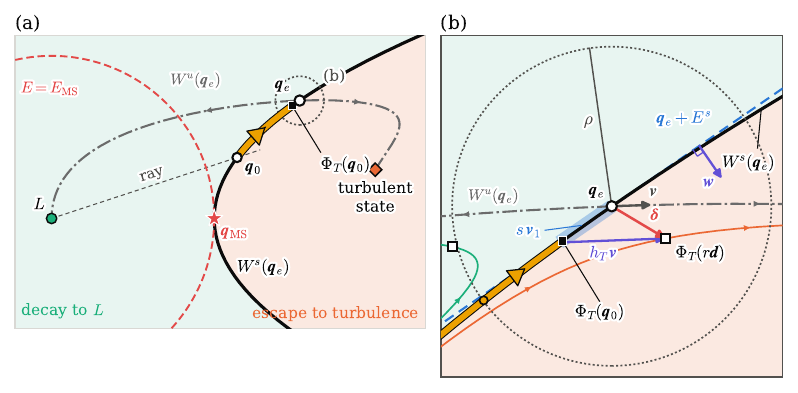}
  \caption{Geometry of the landing condition~\eqref{eq:h} for an edge state $\q_e$ that is a saddle
    point, on the planar model~\eqref{eq:planar}. (a)~The stable manifold $W^s(\q_e)$ separates
    the initial conditions that decay to the laminar state $L$ from those that
    escape to the turbulent state; the two branches of the unstable manifold
    $W^u(\q_e)$ (grey, dash-dotted) lead to these two attractors. The minimal seed $\qms$ is the
    point of $W^s(\q_e)$ closest to $L$, where the circle $E=\EMS$ touches it.
    From a point $\q_0$ of $W^s(\q_e)$ on the ray shown (dashed), the
    trajectory (yellow) enters the neighbourhood $\|\Fl_t(\q_0)-\q_e\|<\rho$
    of $\q_e$ (dotted circle) and is still in it at the horizon $T=3.5$
    (square: the terminal state $\Fl_T(\q_0)$).
    (b)~Close-up of that neighbourhood, magnified $6.5$ times. The landing
    hyperplane $\q_e+E^s$ (dashed) is tangent to $W^s(\q_e)$ at $\q_e$; the unstable
    eigenvector $\bm v$ is oblique to it, and the adjoint vector $\bm w$ is
    orthogonal to it (arrows: directions only). The trajectory of (a) enters
    the neighbourhood at $t=2.0$ (circle) and ends at
    the filled square. Trajectories from the points $r\bm d$ of the same ray
    $0.4\%$ farther from $L$ than $\q_0$ (orange) and $0.4\%$ closer (green)
    pass close to $\q_e$ and leave along $\pm\bm v$ (open squares: $t=T$). The
    terminal deviation $\dv$ of the orange one (red arrow) is
    the sum of its stable part $s\bm v_1$, the highlighted stretch
    from $\q_e$, and of $h_T\bm v$, the arrow parallel to $\bm v$ that joins
    $\q_e+E^s$ to the terminal state. The landing function $h_T=\langle\bm
    w,\dv\rangle$ is the coordinate of $\dv$ along $\bm v$, here $0.20$ (the
    distance from this state to $\q_e+E^s$ is $h_T/\|\bm w\|$). For the
    trajectory of (a), $h_T$ is not exactly zero, because $W^s(\q_e)$ is curved and
    only tangent to $\q_e+E^s$. It is quadratic in the terminal deviation,
    $h_T=O(\|\dv\|^2)$, here $2\times10^{-3}$ for $\|\dv\|=0.11$.}
  \label{fig:schematic}
\end{figure}

For simplicity, we first assume that the edge state $\q_e$ is a saddle point,
$\f(\q_e)=\bm 0$, and treat the other cases in \S\,\ref{sec:othertypes}. Its
Jacobian $\J=\mathrm D\f(\q_e)$ has a single eigenvalue $\lambda_u>0$ with
positive real part, which is real and simple. The corresponding unit eigenvector
$\bm v$ is oriented towards the escaping side. All the other eigenvalues have
negative real parts, and $\lambda_1<0$ denotes the real part of the slowest of
them. Let $\bm w$ be the eigenvector of the adjoint that corresponds to $\lambda_u$, $\J^{\dagger}\bm
w=\lambda_u\bm w$, normalized by $\langle\bm w,\bm v\rangle=1$. It is orthogonal
to every stable eigenvector and hence to the stable eigenspace $E^s$.

The stable manifold $W^s(\q_e)$ is the set of states whose trajectories converge
to $\q_e$, and $E^s$ is its tangent space at $\q_e$
(figure~\ref{fig:schematic}). This manifold has codimension one and separates the
trajectories that decay from those that escape. We define the minimal-seed energy
as
\begin{equation}
  \EMS=\min_{\q_0\in W^s(\q_e)}\ E(\q_0).
  \label{eq:ems}
\end{equation}
The minimizer $\qms$ is the point of the stable manifold closest to the laminar
state, at which the sphere $E=\EMS$ touches $W^s(\q_e)$
(figure~\ref{fig:schematic}a). We write an initial condition as
$\q_0=r\bm d$, where $r=\|\q_0\|=(2E(\q_0))^{1/2}$ is its radius and the unit
vector $\bm d$ is its direction. The half-line $\{r\bm d:r>0\}$ issued from the
laminar state $\q=\bm 0$ is called the \emph{ray} in the direction $\bm d$.
Minimizing the energy on $W^s(\q_e)$ is then equivalent to minimizing the radius
at which rays cross it.

By the stable manifold theorem, $W^s(\q_e)$ is a manifold as smooth as the
flow~\citep{guckenheimer1983}. Therefore, \eqref{eq:ems} is a smooth minimization
under an equality constraint near any of its local minimizers. On the planar
model, the energy along $W^s(\q_e)$ has a smooth minimum at the seed
(figure~\ref{fig:landing}b, black), where the classical approach sees a step.
However, there can be several local minimizers, since the manifold may approach the
laminar state in several places. The initial guess then determines which one is
found (\S\,\ref{sec:discussion}). Moreover, $W^s(\q_e)$ can fold back on itself many times.
When turbulence is transient, it even crosses a given region in many smooth sheets that
accumulate on one another~\citep{skufca2006,vollmer2009}. A ray can then cross it several
times, and the first crossing is the relevant one.

Definition~\eqref{eq:ems} coincides with the usual one, i.e.\ the least energy of
a perturbation that triggers turbulence~\citep{pringle2010}, provided that the
lowest point of the edge lies on the stable manifold of the chosen edge state. In
that case, the trajectory from the minimal seed approaches this edge state
before it decays or escapes~\citep{pringle2010,rabin2012}. However, this condition
is not always met, because the edge may contain several invariant sets with a single
unstable direction, and edge tracking only finds one of them
(\S\,\ref{sec:pcf}). The trajectory from the computed seed shows which object it
approaches, and the problem is then formulated for that object. In plane Couette
flow, for instance, we impose the landing condition on another equilibrium than the one found by edge
tracking, within a symmetry subspace in which it has a single unstable direction (\S\,\ref{sec:pcf}). We
discuss chaotic edge states in \S\,\ref{sec:discussion}.

\subsection{The landing condition}
\label{sec:terminalcond}

\begin{figure}[t]
  \centering
  \includegraphics[width=\textwidth]{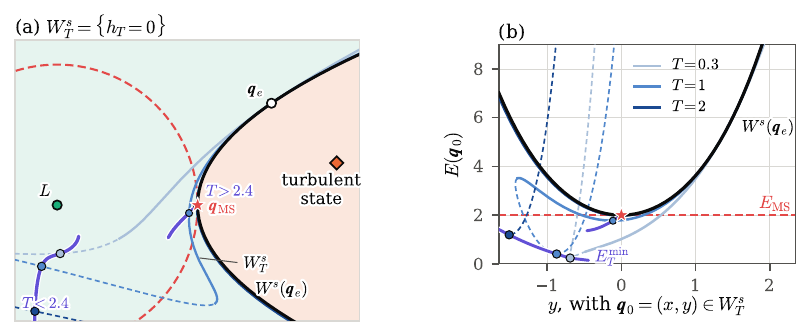}
  \caption{The landing condition, on the planar model~\eqref{eq:planar}, in the frames of
    figure~\ref{fig:classical}. (a)~Approximate stable manifolds $W^s_T=\{h_T=0\}$
    (\S\,\ref{sec:terminalcond}) at three horizons, $T=0.3$, $1$ and $2$ (light to dark blue, as in (b)), shorter than the time, $T_{\min}=3.1$,
    that the trajectory from the seed takes to enter the neighbourhood
    $\|\dv\|<0.3$ of $\q_e$ (\S\,\ref{sec:close}), solid where the trajectory lands on the landing
    hyperplane within $\|\dv\|<3$ of $\q_e$, dashed beyond, where $W^s_T$
    folds back towards $L$ (spurious roots of $h_T$, \S\,\ref{sec:close}). Violet: the minima of the energy on $W^s_T$ for
    every $T$, near $L$ and, from $T=0.62$, near the seed; the least energy
    on $W^s_T$, $E_T^{\min}$, passes from the first to the second at
    $T=2.42$. (b)~Energy along $W^s_T$ against the coordinate $y$ of
    $\q_0=(x,y)$, which runs along $W^s(\q_e)$ at the seed: smooth curves,
    whose minimum near the seed tends to $\EMS$ as $T$ grows, where
    $E_T^{\max}$ has a step (figure~\ref{fig:classical}b). Black: the energy
    along $W^s(\q_e)$, $\EMS+\tfrac32y^2+\tfrac18y^4$.}
  \label{fig:landing}
\end{figure}

To solve~\eqref{eq:ems}, we need a characterization of the stable manifold that
can be evaluated. Since $W^s(\q_e)$ has codimension one, it is natural to
characterize it implicitly, as the zero level set of a scalar function of $\q_0$.
We obtain such a function from the geometry near the edge state.

Because $W^s(\q_e)$ is invariant, $\q_0$ lies on it if and only if $\Fl_T(\q_0)$
does. The trajectory from a point of the manifold enters, after a finite time, a
neighbourhood $\|\Fl_t(\q_0)-\q_e\|<\rho$ of the edge state in which the
linearization is accurate (figure~\ref{fig:schematic}). There, we describe the
deviation from the edge state by one unstable coordinate $u$ and stable
coordinates $s_i$. Let $\bm v_i$ be the stable eigenvectors of $\J$, with
eigenvalues $\lambda_i$, and let $\bm w_i$ be the corresponding eigenvectors of
$\J^{\dagger}$, with $\langle\bm w_i,\bm v_j\rangle=\delta_{ij}$ (for a complex
pair, we take the real and imaginary parts). The deviation $\dv=\Fl_T(\q_0)-\q_e$
at the horizon $T$, which we call the terminal deviation, then reads
\begin{equation}
  \dv=u\,\bm v+\textstyle\sum_is_i\bm v_i,\qquad
  u=\langle\bm w,\dv\rangle,\quad s_i=\langle\bm w_i,\dv\rangle.
  \label{eq:us}
\end{equation}

The stable manifold consists precisely of the states that converge to $\q_e$.
Therefore, the unstable coordinate $u$ of a trajectory on $W^s(\q_e)$ tends to
zero as $T\to\infty$. Conversely, if a trajectory passes close to the edge state
but does not lie on $W^s(\q_e)$, its unstable coordinate grows and the trajectory
is ejected along $\pm\bm v$.

This characterization is asymptotic, whereas a computation has a finite horizon.
We therefore require that the unstable coordinate vanishes at a finite time $T$,
at which the trajectory has already entered the neighbourhood of $\q_e$. This
yields the \emph{landing condition}
\begin{equation}
  h_T(\q_0)=\bigl\langle\bm w,\,\Fl_T(\q_0)-\q_e\bigr\rangle=0.
  \label{eq:h}
\end{equation}
The \emph{landing function} $h_T$ outputs the unstable coordinate of the terminal
deviation. Geometrically, the landing condition states that the trajectory lands
at time $T$ on the hyperplane $\q_e+E^s$, which we call the \emph{landing
hyperplane}. It thus replaces the stable manifold by its tangent space at $\q_e$.
Since the trajectories on the manifold approach $\q_e$, the error of this
approximation vanishes as $T$ grows (\S\,\ref{sec:horizon}). Equivalently, the
landing condition is the unstable component of the Lyapunov--Perron equation of the
stable manifold, truncated at the horizon $T$ (appendix~\ref{app:quadratic}).

The classical approach relies on the classification of trajectories as decaying
or escaping, which only gives the side of the manifold on which $\q_0$ lies. In
contrast, $h_T$ varies smoothly across the manifold, so that the crossing can be
computed as the root of a smooth function. The smooth constrained problem
\begin{equation}
  \min_{\q_0}\ E(\q_0)\quad\text{subject to}\quad h_T(\q_0)=0
  \label{eq:problem}
\end{equation}
approximates~\eqref{eq:ems} at any horizon long enough for the trajectory from
the seed to reach the neighbourhood of $\q_e$ in which the linearization is
accurate. Its constraint defines the set $W^s_T=\{\q_0:\,h_T(\q_0)=0\}$ of the
initial conditions whose trajectory is on the landing hyperplane at time $T$.
Near the seed, $W^s_T$ approximates the stable manifold and tends to it as $T$
grows (figure~\ref{fig:landing}). We therefore call it the \emph{approximate stable
manifold}. At short horizons, $W^s_T$ also has points of low
energy far from the seed (dashed in figure~\ref{fig:landing}a), which we have to
exclude (\S\,\ref{sec:close}).
Moreover, $h_T$ carries no useful information far from the manifold. There, we
resort to bisection to find a starting point close to it
(\S\,\ref{sec:forward}).

\subsection{Optimality conditions}
\label{sec:kkt}

Problem~\eqref{eq:problem} is a minimization under one scalar constraint, with
the Lagrangian
\begin{equation}
  \mathcal L(\q_0,\nu;\bm\gamma)=E(\q_0)-\nu\,h_T(\q_0;\bm\gamma).
  \label{eq:lagred}
\end{equation}
The trajectory does not appear in it, because it is eliminated through the flow
map. Therefore, $h_T$ is a function of the initial condition and of the
parameters only. Since the gradient of the energy is $\nabla E(\q_0)=\q_0$, the
stationarity of $\mathcal L$ with respect to $\q_0$ and $\nu$ gives the
optimality conditions
\begin{equation}
  \q_0=\nu\,\nabla h_T(\q_0),\qquad h_T(\q_0)=0.
  \label{eq:kktq}
\end{equation}
Differentiating~\eqref{eq:h} yields $\nabla h_T(\q_0)=\mathrm
D\Fl_T(\q_0)^{\dagger}\bm w$, i.e.\ the adjoint vector $\bm w$ mapped back to the
initial time by the adjoint of the linearized flow map. As we will see in
\S\,\ref{sec:dal}, it can be obtained by one integration backward in time.
Geometrically, \eqref{eq:kktq} states that the gradient of the energy is normal
to $W^s_T$ at the seed, where the sphere $E=\EMS$ touches the manifold
(figure~\ref{fig:schematic}a).

The first condition also determines the multiplier. Let $r_{\rm
MS}=\|\qms\|=(2\EMS)^{1/2}$ and $\bm d_{\rm MS}=\qms/r_{\rm MS}$ be the radius and
the direction of the seed. We evaluate~\eqref{eq:kktq} at $\q_0=\qms$ and take the
scalar product with $\bm d_{\rm MS}$. Since $\langle\qms,\bm d_{\rm
MS}\rangle=r_{\rm MS}$, we obtain
\begin{equation}
  \nu=\frac{r_{\rm MS}}{\partial_rh_T(\qms)},\qquad
  \partial_rh_T(\qms)=\bigl\langle\nabla h_T(\qms),\bm d_{\rm MS}\bigr\rangle .
  \label{eq:nu}
\end{equation}
The multiplier is the radius of the seed divided by the directional derivative of
$h_T$ along its ray.

Conditions~\eqref{eq:kktq} are $n+1$ equations for the $n+1$ unknowns $\q_0$ and
$\nu$. Newton's method on these equations converges quadratically, but only from
close to the solution. In \S\,\ref{sec:algorithm}, we therefore approach the
solution by a descent along the constraint, which is more robust, and only apply
Newton's method at the end.

\subsection{Sensitivity}
\label{sec:sensitivity}

The multiplier $\nu$, which we obtain together with the seed, gives the
derivative of $\EMS$ with respect to any parameter. This multiplier has no counterpart in the
classical approach. Like the optimality conditions, all results of this section
hold for the local minimum of~\eqref{eq:problem} on which the computation
converges. We discuss in \S\,\ref{sec:discussion} how several local minima share
the role of the global one.

We assume that the minimizer is nondegenerate, i.e.\ that the Hessian of the
Lagrangian restricted to the tangent space of the constraint is nonsingular. The
seed $\qms(\bm\gamma)$ and the multiplier $\nu(\bm\gamma)$ are then locally smooth
functions of the parameters. Since the constraint $h_T=0$ holds at the seed, we
have $\EMS(\bm\gamma)=\mathcal L(\qms(\bm\gamma),\nu(\bm\gamma);\bm\gamma)$. Both
$\qms$ and $\nu$ change with the parameters, so that the chain rule gives three terms,
\begin{equation}
  \frac{\mathrm d\EMS}{\mathrm d\bm\gamma}
  =\Bigl\langle\nabla_{\q_0}\mathcal L,\,\frac{\mathrm d\qms}{\mathrm d\bm\gamma}\Bigr\rangle
  +\frac{\partial\mathcal L}{\partial\nu}\,\frac{\mathrm d\nu}{\mathrm d\bm\gamma}
  +\frac{\partial\mathcal L}{\partial\bm\gamma} .
  \label{eq:chain}
\end{equation}
The optimality conditions~\eqref{eq:kktq} state precisely that the factors
$\nabla_{\q_0}\mathcal L=\q_0-\nu\nabla h_T$ and $\partial\mathcal L/\partial\nu=-h_T$ vanish at the seed.
The first two terms are therefore zero, whatever the values of $\mathrm d\qms/\mathrm d\bm\gamma$ and
$\mathrm d\nu/\mathrm d\bm\gamma$. Only the explicit dependence of the Lagrangian on the parameters
remains (the envelope theorem),
\begin{equation}
  \frac{\mathrm d\EMS}{\mathrm d\bm\gamma}=-\nu\,\frac{\partial h_T}{\partial\bm\gamma}\bigg|_{\q_0=\qms},
  \label{eq:dEMS}
\end{equation}
i.e.\ the derivative of the landing function at fixed initial condition,
multiplied by $-\nu$. Therefore, we never need the derivative of the seed itself,
which would require the solution of one linearized optimality system per
parameter.

The parameters enter $h_T(\q_0;\bm\gamma)=\langle\bm w(\bm\gamma),
\Fl_T(\q_0;\bm\gamma)-\q_e(\bm\gamma)\rangle$ in three places, namely through the
flow map, the edge state and its adjoint vector. As we will see in
\S\,\ref{sec:senscomp}, the three contributions are obtained for all
components of $\bm\gamma$ from one integration backward in time and at most two
linear systems at the edge state. Hence, we easily obtain
not only the minimal seed, but also the gradient of its energy.

The sensitivity also has a geometric interpretation. Let $r_T(\bm d;\bm\gamma)$
be the radius at which the ray in the direction $\bm d$ crosses the approximate
stable manifold, i.e.\ $h_T(r_T(\bm d;\bm\gamma)\,\bm d;\bm\gamma)=0$. We
differentiate this identity with respect to $\bm\gamma$ at fixed direction $\bm d$
and obtain $\partial_rh_T\,\partial_{\bm\gamma}r_T+\partial_{\bm\gamma}h_T=\bm 0$.
Inserting this relation and~\eqref{eq:nu} into~\eqref{eq:dEMS} gives
\begin{equation}
  \frac{\mathrm d\EMS}{\mathrm d\bm\gamma}
  =-\nu\,\frac{\partial h_T}{\partial\bm\gamma}
  =r_{\rm MS}\,\frac{\partial r_T}{\partial\bm\gamma}\bigg|_{\bm d_{\rm MS}}
  =\frac{\partial}{\partial\bm\gamma}\Bigl(\tfrac12\,r_T^2\Bigr)\bigg|_{\bm d_{\rm MS}} .
  \label{eq:frozen}
\end{equation}
To first order, the minimal-seed energy changes as if the direction of the seed
were frozen and only the radius at which its ray crosses the manifold moved. The
rotation of the seed only contributes at second order. Moreover,
\eqref{eq:frozen} provides an independent check of the computed sensitivity,
which uses neither the landing condition nor the edge state. For two neighbouring
values of a parameter, we locate the crossing of the edge along the fixed ray of
the seed by bisection, classifying the trajectories as decaying or escaping. The
difference quotient of the two radii then approximates $\partial_{\bm\gamma}r_T$
(\S\,\ref{sec:pcf}).

\subsection{Travelling waves and periodic orbits}
\label{sec:othertypes}

Edge states are not, in general, saddle points. However, the formulation carries
over to any edge object $\Gamma$ with a single unstable direction, such as a
travelling wave, a periodic orbit or a relative periodic orbit, since its stable
manifold $W^s(\Gamma)$ also has codimension one. The difference is that $\Gamma$
is now a family of points $\bm a(\thetav)$, parametrized by phases $\thetav$. We
therefore compare the terminal state with the closest point of $\Gamma$. The
landing condition becomes $\langle\bm w(\thetav),\Fl_T(\q_0)-\bm
a(\thetav)\rangle=0$, where $\bm w(\thetav)$ is the adjoint unstable vector at
$\bm a(\thetav)$. The phases are determined by the additional condition that the
deviation $\Fl_T(\q_0)-\bm a(\thetav)$ is orthogonal to the tangents of $\Gamma$.
After the phases have been eliminated, the problem has the form
of~\eqref{eq:problem}, and the optimality conditions and the sensitivity follow in
the same way. Appendix~\ref{sec:extension} gives the details. We exclude chaotic
edge states, which have further unstable directions within the edge
(\S\,\ref{sec:discussion}).

\section{Algorithm}
\label{sec:algorithm}

In this section, we solve the optimality conditions~\eqref{eq:kktq} and evaluate
the sensitivity~\eqref{eq:dEMS}. We first compute the gradient of the landing
function by a direct--adjoint loop (\S\,\ref{sec:dal}) and use it in the simplest
algorithm, a projected gradient descent with restoration (\S\,\ref{sec:pgd}).
Since we integrate forward in time along a repelling manifold, the landing
function is only informative in a thin band around the manifold
(\S\,\ref{sec:forward}), which also restricts the choice of the horizon
(\S\,\ref{sec:horizon}). Next, we make the descent fast and robust
(\S\,\ref{sec:descent}). Finally, a Newton iteration brings the seed to round-off
(\S\,\ref{sec:newton}), and we evaluate the sensitivity (\S\,\ref{sec:senscomp}).

We write the algorithm for a saddle point. It is the same for travelling waves and
periodic orbits, once the phases of the edge object have been eliminated
(appendix~\ref{sec:extension}). For an orbit of period $T_\Gamma$ with an unstable
Floquet multiplier $\mu_u$, the rate $\lambda_u$ is $\ln\mu_u/T_\Gamma$. The second-order condition of
\S\,\ref{sec:quadratic} also carries over (supplementary material, \S\,S1).

\subsection{The gradient of the landing function: direct--adjoint looping}
\label{sec:dal}

We compute the gradient $\nabla h_T(\q_0)=\mathrm D\Fl_T(\q_0)^{\dagger}\bm w$ as
in the classical approach, without forming $\mathrm D\Fl_T$. To derive it, we also
adjoin the governing equations to the objective, as in optimal control. Let
$\q(t)$ be a trajectory on $[0,T]$ and $\bm p(t)$ a multiplier field, which we call
the adjoint field. We define
\begin{align}
  \mathcal L(\q_0,\q,\bm p,\nu)&=E(\q_0)-\nu\,\ell(\q_0,\q,\bm p),
  \label{eq:lag}\\
  \ell(\q_0,\q,\bm p)&=\underbrace{\bigl\langle\bm w,\q(T)-\q_e\bigr\rangle}_{\text{landing condition}}
  -\underbrace{\int_0^T\bigl\langle\bm p,\,\dot\q-\f(\q;\bm\gamma)\bigr\rangle\,\mathrm dt}_{\text{dynamics}},
  \qquad \q(0)=\q_0 .
  \label{eq:ell}
\end{align}
The function $\ell$ gathers the two constraints. We write the multiplier of the
governing equations as $\nu\bm p(t)$. Without the factor $\nu$, the adjoint field
would simply be $\nu$ times larger. For the trajectory that solves the governing
equations from $\q_0$, we have $\ell=h_T(\q_0)$ for any $\bm p$, and~\eqref{eq:lag}
reduces to~\eqref{eq:lagred}.

Next, we perturb the initial condition by $\delta\q_0$. The solution of the
governing equations then changes by $\delta\q(t)$, with $\delta\q(0)=\delta\q_0$.
We denote by $\delta\ell$ the resulting variation of $\ell$ at fixed $\bm p$, i.e.\
its change to first order in the perturbation. Integrating the term in $\delta\dot\q$ by parts
yields
\begin{equation}
  \delta\ell=\bigl\langle\bm w-\bm p(T),\delta\q(T)\bigr\rangle
  +\bigl\langle\bm p(0),\delta\q_0\bigr\rangle
  +\int_0^T\bigl\langle\dot{\bm p}+\J(t)^{\dagger}\bm p,\,\delta\q\bigr\rangle\,\mathrm dt,
  \label{eq:dell}
\end{equation}
where $\J(t)=\mathrm D\f(\q(t))$ is the Jacobian of $\f$ with respect to the state.
The perturbation $\delta\q(t)$ solves the linearized equations, so that computing
it would take one integration for each $\delta\q_0$. We therefore choose $\bm p$ such
that the dependence on $\delta\q(t)$ vanishes for $t>0$. This is the case if $\bm p$
solves the adjoint equations
\begin{equation}
  -\dot{\bm p}=\J(t)^{\dagger}\bm p,\qquad \bm p(T)=\bm w,
  \label{eq:adjoint}
\end{equation}
whose solution is $\bm p(t)=\mathrm D\Fl_{T-t}(\q(t))^{\dagger}\bm w$. Then,
$\delta h_T=\delta\ell=\langle\bm p(0),\delta\q_0\rangle$ for every $\delta\q_0$, and
therefore
\begin{equation}
  \nabla h_T(\q_0)=\bm p(0)=\mathrm D\Fl_T(\q_0)^{\dagger}\bm w .
  \label{eq:gradh}
\end{equation}
Hence, we first integrate the governing equations forward from $\q_0$ and store the
trajectory. We then integrate the adjoint equations~\eqref{eq:adjoint} backward
along it, from $\bm p(T)=\bm w$ to $\bm p(0)$. This is a direct--adjoint loop, as in
the classical approach. The difference lies in the terminal value of the adjoint
field. Here, it is the gradient $\bm w$ of the landing condition with respect to the
terminal state, whereas in the classical maximization it is the final state
$\Fl_T(\q_0)$ itself. Combining~\eqref{eq:kktq} and~\eqref{eq:gradh}, we obtain
$\q_0=\nu\bm p(0)$ at the seed, which is therefore parallel to the initial adjoint
field.

We call a time integration over $[0,T]$ a \emph{sweep}. A gradient thus costs one
forward sweep and one adjoint sweep. While the trajectory is near the edge state, we
have $\J(t)\simeq\J$ and, since $\J^{\dagger}\bm w=\lambda_u\bm w$, $\bm
p(t)\simeq\mathrm e^{\lambda_u(T-t)}\bm w$. In words, near the edge state, the adjoint
field keeps the direction $\bm w$ and grows backward in time at the rate $\lambda_u$.
For a travelling wave or a periodic orbit, the forward sweep also gives the point of the
edge object closest to the terminal state. The adjoint sweep then starts from the adjoint
vector at this point, with a small correction given in appendix~\ref{sec:extension}.

In our implementation (appendix~\ref{app:implementation}), all sweeps are obtained by
automatic differentiation of the time stepper, written with the JAX
library~\citep{jax2018}. The discrete adjoint is therefore exact, and no matrix of
size $n$ is formed. The method also requires the edge state and its adjoint unstable
vector, which we compute by edge tracking, a Newton--Krylov iteration and one Arnoldi
iteration on the adjoint map (appendix~\ref{sec:terminal}).

\begin{figure}
  \centering
  \begin{minipage}[t]{0.49\textwidth}
    \vspace{0pt}\includegraphics[width=\textwidth]{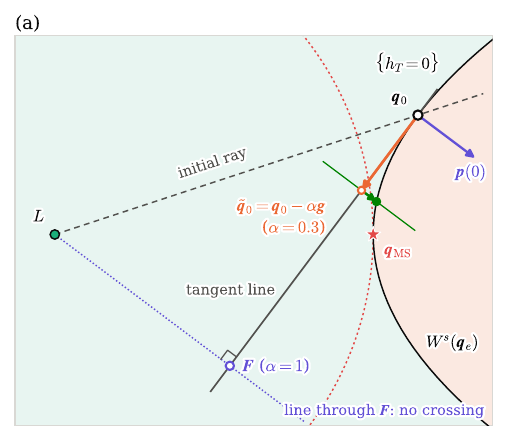}
  \end{minipage}\hfill
  \begin{minipage}[t]{0.49\textwidth}
    \vspace{0pt}\includegraphics[width=\textwidth]{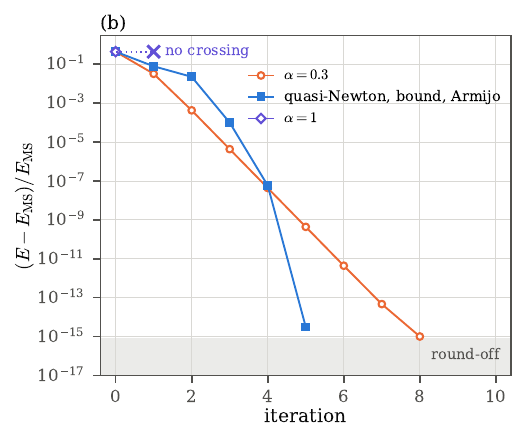}
  \end{minipage}
  \caption{The simplest algorithm on the planar model~\eqref{eq:planar} ($T=3.5$). (a)~One
    step, from the point $\q_0$ at which the initial ray (dashed) crosses $W^s_T$. The approximate stable manifold $W^s_T=\{h_T=0\}$, which at this horizon
    cannot be told from $W^s(\q_e)$, has at $\q_0$ the tangent line shown,
    normal to $\bm p(0)=\nabla h_T(\q_0)$; $\bm F$ is the foot of the
    perpendicular from the laminar state $L$, the point of least energy of the
    tangent line. The step $\alpha=0.3$ takes $\q_0$ to $\tilde\q_0$, and the
    restoration (green) brings it back onto $W^s_T$ along $\bm p(0)$, from
    $0.12$ away. The line through $\bm F$ along $\bm p(0)$, which contains
    $L$, does not cross $W^s(\q_e)$. Dotted circle:
    $E=\EMS$. (b)~Energy of the iterates relative to that of the seed, from
    the start of (a): with the fixed steps $\alpha=0.3$ and $\alpha=1$ of
    \S\,\ref{sec:pgd}, and with the descent of \S\,\ref{sec:descent}
    (quasi-Newton steps, bound on the step and line search).}
  \label{fig:step}
\end{figure}

\subsection{Projected gradient descent with restoration}
\label{sec:pgd}

Having discussed how to obtain $\nabla h_T(\q_0)$ efficiently, we now aim to solve the
optimality conditions~\eqref{eq:kktq}. The simplest algorithm descends the energy
along $W^s_T$ (figure~\ref{fig:step}a). Each iteration consists of a gradient step in
the tangent space of $W^s_T$, followed by a restoration that brings the iterate back
onto $W^s_T$. This predictor--corrector structure is similar to that of the projection
methods for differential equations on manifolds~\citep[chapter~IV]{hairer2006}. To
start, we choose an initial direction $\bm d$ and take the point $\q_0=r\bm d$ at which its ray
crosses $W^s_T$ (dashed in figure~\ref{fig:step}a). The radius $r$ is a root of $h_T(r\bm d)$, which we
find by bisection and Newton's method, as in step~3 below. The ray only provides this first point.
{\renewcommand{\labelenumi}{\theenumi.\enspace}%
\begin{enumerate}[3.\enspace]
\item \emph{Gradient.} One forward and one adjoint sweep give $\nabla
  h_T(\q_0)=\bm p(0)$.
\item \emph{Descent along the manifold.} The gradient of the energy, $\q_0$, has a
  component normal to the level set $\{h_T=0\}$, along $\bm p(0)$, and a component
  tangent to it, the projected gradient
  \begin{equation}
    \bm g=\q_0-\nu_g\,\bm p(0),\qquad
    \nu_g=\frac{\langle\q_0,\bm p(0)\rangle}{\|\bm p(0)\|^2} .
    \label{eq:pg}
  \end{equation}
  We move to $\tilde\q_0=\q_0-\alpha\bm g$, with a fixed step length $\alpha>0$. This
  step lowers the energy, but it departs from $W^s_T$ at second order, because $W^s_T$
  is curved and the step is straight.
\item \emph{Restoration.} We move $\tilde\q_0$ back onto $W^s_T$ along the normal $\bm
  p(0)$ at the previous iterate. With $\bm n=\bm p(0)/\|\bm p(0)\|$, we search for a
  root $\xi$ of $h_T(\tilde\q_0+\xi\bm n)$ and set $\q_0=\tilde\q_0+\xi\bm n$. As
  long as the trial point is far from the root, we bisect on whether its trajectory decays or
  escapes. Once it is close enough (\S\,\ref{sec:forward}), we switch to Newton's method,
  $\xi\leftarrow\xi-h_T/\partial_\xi h_T$. A bisection step costs one forward sweep.
  A Newton step costs one forward sweep and one tangent sweep, i.e.\ an integration of the
  linearized equations forward in time along the trajectory, which gives the slope
  $\partial_\xi h_T=\langle\nabla h_T,\bm n\rangle=\langle\bm w,\mathrm
  D\Fl_T(\tilde\q_0+\xi\bm n)\,\bm n\rangle$.
\end{enumerate}}
\noindent At the current iterate, $h_T$ varies fastest along $\bm n$, with the slope $\|\bm
p(0)\|$. For a short step, the line of the restoration is therefore never tangent to
$W^s_T$, whatever the shape of the manifold.

The iteration stops when $\bm g=\bm 0$, i.e.\ when $\q_0$ is parallel to
$\bm p(0)$, which is~\eqref{eq:kktq} with $\nu=\nu_g$. Since every iterate lies on
$W^s_T$, its energy alone measures the progress.

The stepped point lies on the hyperplane tangent to $W^s_T$ at $\q_0$. The point of least
energy of this hyperplane is the foot $\bm F=\nu_g\,\bm p(0)$ of the perpendicular from
the laminar state (figure~\ref{fig:step}a), which the step $\alpha=1$ reaches. If $W^s_T$
were flat, $\bm F$ would be the seed. On the curved $W^s_T$ of the planar model at
$T=3.5$, however, the line through $\bm F$ along $\bm p(0)$ does not cross the manifold,
and the step $\alpha=1$ fails at the first iteration. In contrast, $\alpha=0.3$, a value
chosen by hand, reaches the seed to round-off in eight iterations. The
convergence is linear, since each iteration divides the distance to the seed by about ten
(figure~\ref{fig:step}b, appendix~\ref{app:qn}).

\subsection{Integrating forward in time along a repelling manifold: the band}
\label{sec:forward}

\begin{figure}
  \centering
  \includegraphics[width=\textwidth]{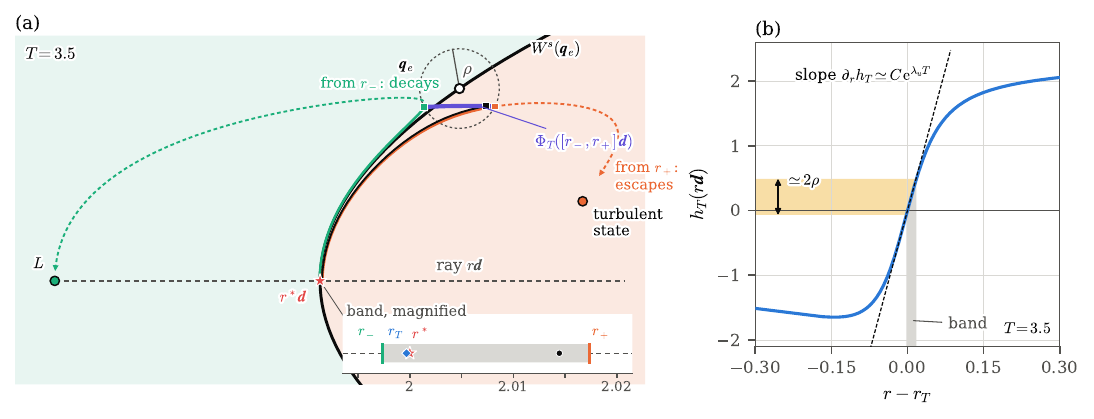}
  \caption{The band on the planar model~\eqref{eq:planar}, at $T=3.5$. (a)~Trajectories from
    the edges $r_-$ and $r_+$ of the band on the ray of the seed reach the
    circle $\|\dv\|=\rho$ around $\q_e$ at time $T$, then decay (green) or
    escape (orange); the image of the band by the flow map (violet) spans
    the circle. Inset: the band, of width $0.020$, with the seed at $r^\ast$,
    the root $r_T$ of $h_T$ and a point inside the band (black) whose
    trajectory is shown. (b)~The landing function along the ray, against the
    distance to its root. Across the band (grey, below the curve) it is
    nearly linear, of slope $\partial_rh_T$~\eqref{eq:band}, and spans about
    $2\rho$ (yellow, left of the curve); away from the band it saturates, and
    on the laminar side, below $r-r_T=-0.14$, its slope has the wrong sign,
    so that a Newton step on the radius started there moves away from the
    root (\S\,\ref{sec:start}).}
  \label{fig:band}
\end{figure}

Every iteration relies on integrations forward in time, along which the stable manifold
repels. Integrating backward, along which it attracts, is not an option, since this is ill-posed for the
dissipative equations of fluid flow. An offset from the stable manifold is therefore amplified exponentially. As a
consequence, $h_T$ measures this offset only in a thin layer of initial conditions
around the manifold, whose width shrinks exponentially with the horizon. We call this layer the
band (figure~\ref{fig:band}a).

\paragraph{\textit{The band.}}
\label{sec:band}
Consider a direction $\bm d$ whose ray crosses $W^s(\q_e)$ at the radius $r^\ast$. The
trajectory from an initial condition $r\bm d$ near $r^\ast\bm d$ enters the neighbourhood
$\|\dv\|<\rho$ of $\q_e$ with an offset from the manifold proportional to $r-r^\ast$.
There, the unstable coordinate $u$ of~\eqref{eq:us} grows like $\mathrm
e^{\lambda_ut}$. Along the ray, we therefore have, with a constant $C$,
\begin{equation}
  h_T(r\bm d)\simeq C\,(r-r^\ast)\,\mathrm e^{\lambda_uT},\qquad
  \partial_rh_T\simeq C\,\mathrm e^{\lambda_uT},
  \label{eq:band}
\end{equation}
as long as the trajectory is still in the neighbourhood at time $T$. The \emph{band} is
the interval of radii $[r_-,r_+]$ from which the trajectory is within a distance $\rho$
from $\q_e$ at time $T$. Across it, $h_T$ spans about $2\rho$. Its width is this span
divided by the slope (figure~\ref{fig:band}b),
\begin{equation}
  r_+-r_-\simeq\frac{2\rho}{|\partial_rh_T|}\simeq\frac{2\rho}{|C|}\,\mathrm e^{-\lambda_uT},
  \label{eq:bandwidth}
\end{equation}
which shrinks exponentially with the horizon. Along the normal to $W^s_T$, the slope is
$\|\nabla h_T\|$ and the width follows in the same way. The two widths are equal at the
seed, where the ray is normal to $W^s_T$. Outside the band, the trajectory has left
the neighbourhood before $T$, towards the laminar or the turbulent state. There, $h_T$
saturates, and its slope is small or even has the wrong sign.

\paragraph{\textit{Restoration by bisection and Newton's method.}}
\label{sec:start}
Outside the band, neither $h_T$ nor its gradient carries information on the manifold.
Every direct--adjoint loop must therefore start on $W^s_T$, which the restoration ensures.
The restoration itself can use Newton's method only close to the root, where $h_T$ is
nearly linear. Farther out, a Newton step divides a saturated value of $h_T$ by a small
slope, or by one of the wrong sign, and moves the iterate far from the root. We therefore
proceed in two stages, both for the initial point, on its ray, and for the later ones, on
the normal. As long as the terminal state is farther than $\rho$ from $\q_e$, we
bisect along this line between a point whose trajectory decays and one whose trajectory
escapes. This is edge tracking restricted to the line. Once the terminal state lies within
$\rho$ of $\q_e$, the trial point is in the band. We then switch to Newton's method,
which converges in a few steps. Since the bisection halves the bracket at every forward
sweep, the number of sweeps needed to reach the band grows only linearly with the horizon.

\subsection{Choosing the horizon}
\label{sec:horizon}

The horizon must be long enough for the trajectory from the seed to reach the
neighbourhood of the edge state, so that $W^s_T$ approximates $W^s(\q_e)$ near the seed.
It must also be short enough for the band to be wider than the spacing of floating-point
numbers. Otherwise, no floating-point radius leads to the neighbourhood of $\q_e$ at time
$T$, and $h_T$ has no root numerically. Between these two bounds, the error of the landing
condition decays exponentially.

\paragraph{\textit{A lower bound on the horizon and the acceptance test.}}
\label{sec:close}
Let $T_{\min}$ be the time that the trajectory from the seed takes to enter the
neighbourhood $\|\dv\|<\rho$ of the edge state. At a shorter horizon, its terminal
deviation is not small, and in general $h_T(\qms)\neq0$. The approximate stable manifold
then deviates from $W^s(\q_e)$, and its point of least energy can be far from the seed.
Figure~\ref{fig:landing}(a) shows this on the planar model~\eqref{eq:planar}, for which
$T_{\min}=3.1$ with $\rho=0.3$. A local minimum of the energy near the seed exists on $W^s_T$
only for $T\ge0.62$. Moreover, up to $T=2.42$, the least energy is reached near the laminar
state, on a branch of $W^s_T$ that does not resemble $W^s(\q_e)$ (dashed). Like all
trajectories from $W^s_T$, those from this branch end on the landing hyperplane at time $T$,
but they land far from $\q_e$, at $\|\dv\|\approx3.5$. Their terminal deviation is orthogonal
to $\bm w$ without being small. We call such points \emph{spurious roots} of $h_T$. For
instance, at $T=0.3$, the descent converges to a spurious root, with the energy
$0.12\,\EMS$.

We exclude spurious roots by the \emph{acceptance test}. Values and roots of $h_T$ are
accepted only if the terminal state lies within $\rho$ of $\q_e$. This rejects the whole
dashed branch in figure~\ref{fig:landing}(a). If the horizon is shorter than $T_{\min}$, as
for the three curves of the figure, the points of $W^s_T$ near the seed are rejected as well,
which indicates that the horizon has to be increased. The test remains necessary at longer
horizons, where the spurious branch still exists, but at higher energies. On the planar model,
its energy exceeds $4.2\,\EMS$ at $T=3.5$ and $40\,\EMS$ at $T=5$. In many dimensions,
spurious roots can be closer to the seed.

The acceptance test ensures that the trajectory lands near the edge state. However, it does not
tell whether the edge is already crossed at a smaller radius on the same ray. We check this
separately, once the descent has converged (\S\,\ref{sec:descent}).

\paragraph{\textit{An upper bound on the horizon.}}
The rounding of an initial condition is an offset from the manifold, and is amplified as
such. Let $\epsilon$ be the relative spacing of the floating-point numbers
($2.2\times10^{-16}$ in double precision), and let $T_{\max}$ be the horizon at which the
band~\eqref{eq:bandwidth} is as narrow as their spacing $\epsilon r^\ast$ near $r^\ast$.
Beyond $T_{\max}$, one of two adjacent floating-point radii leads to decay and the other to
escape. The computed $h_T$ then jumps across zero without a root, and Newton's method
diverges. On the planar model, $T_{\max}=36.7$. Multiple shooting~\citep{keller1968}, which
divides the horizon into segments, would push this bound back, but none of our examples needs it.

\paragraph{\textit{The error of the landing condition.}}
At $r=r^\ast$, the trajectory lies on $W^s(\q_e)$, but $h_T$ does not vanish exactly. The
terminal state is at a distance of order $\rho\,\mathrm e^{\lambda_1(T-T_{\min})}$ from
$\q_e$, where $\lambda_1$ is the slowest stable rate. Since the manifold is tangent to the
landing hyperplane at $\q_e$, the terminal state is off the hyperplane by a gap that is
quadratic in this distance. Therefore, $h_T(r^\ast\bm d)$ is of order $\rho^2\,\mathrm
e^{2\lambda_1(T-T_{\min})}$ (figure~\ref{fig:schematic}b). Linearizing $h_T$ along the ray
with the slope~\eqref{eq:band} gives its root $r_T$:
\begin{equation}
  |r_T-r^\ast|\simeq\frac{|h_T(r^\ast\bm d)|}{|\partial_rh_T|}
  =O\Bigl(\frac{\rho^2}{|C|}\,\mathrm e^{2\lambda_1(T-T_{\min})}\,\mathrm e^{-\lambda_uT}\Bigr)
  \propto\mathrm e^{(2\lambda_1-\lambda_u)T}.
  \label{eq:rterr}
\end{equation}
The relative error on $\EMS$ is $2|r_T-r^\ast|/r^\ast$. The stable deviation enters $h_T$
only at second order because $\bm w$ is orthogonal to every stable eigenvector. With
another vector in its place, the error would decay only like $\mathrm
e^{(\lambda_1-\lambda_u)T}$.

The classical threshold also converges as the horizon grows, but more slowly. A trajectory
from the turbulent side of $W^s(\q_e)$ can only have become turbulent by time $T$ if its
initial offset from the manifold exceeds a fixed fraction of the band. The excess of the
classical threshold over $\EMS$ therefore decays like the width of the band, i.e.\ like
$\mathrm e^{-\lambda_uT}$. Each further digit costs a horizon $\ln10/\lambda_u$ in the
classical approach, plus the time needed to become turbulent, against
$\ln10/(\lambda_u-2\lambda_1)$ here.

Moreover, the error is only a fraction of order $\rho\,\mathrm e^{2\lambda_1(T-T_{\min})}$
of the width of the band. When the band is one floating-point spacing wide, the error is
therefore already below one spacing. Hence, there are horizons at which the landing
condition is exact to round-off. On the planar model, the relative error on the radius
falls to $10^{-8}$ at $T=8.0$ and to one spacing at $T=15.4$, well below $T_{\max}=36.7$.

\paragraph{\textit{A second-order landing condition.}}
\label{sec:quadratic}
The error~\eqref{eq:rterr} comes from the gap between the landing hyperplane and the
manifold. We can reduce it by replacing the hyperplane by the quadratic approximation of
$W^s(\q_e)$ along the $n_s$ slowest stable directions (figure~\ref{fig:schematic}b), whose
coefficients follow from the second derivatives of the vector field at $\q_e$
(appendix~\ref{app:quadratic}). The gap is then cubic in the stable deviation, and the
error decays like $\mathrm e^{(3\lambda_1-\lambda_u)T}$. A given precision is therefore
reached at a shorter horizon, which matters when the slowest stable modes are slow
compared with the unstable one. On the Waleffe model, the horizon is roughly halved
(\S\,\ref{sec:waleffe}). However, this requires second derivatives at the edge state, and in all
our examples the linear condition reaches the desired precision before $T_{\max}$. We therefore use
the linear condition unless stated otherwise.

\paragraph{\textit{In practice.}}
We first choose a horizon longer than the time that the trajectory from the first crossing
of the initial ray takes to reach the neighbourhood of the edge state. We then increase it,
starting each descent from the previous seed, until $\EMS$ no longer changes to the desired
precision (figure~\ref{fig:waleffe}a). The width of the band, $2\rho/|\partial_rh_T|$ with
$\partial_rh_T=\langle\bm p(0),\bm d\rangle$, must remain large compared
with the spacing $\epsilon r_{\rm MS}$.

\subsection{A fast and robust second-order variant}
\label{sec:descent}

With a fixed step length, the descent of \S\,\ref{sec:pgd} is slow or diverges, and a
suitable step length has to be found by hand. We therefore add three ingredients, the first
for speed and the other two for robustness. The full algorithm converges superlinearly
(figure~\ref{fig:step}b). It reaches round-off in five iterations on the planar model, in
eight on each of the three models of \S\,\ref{sec:results}, and in twelve in plane Couette flow.

\paragraph{\textit{Quasi-Newton steps.}}
The best step length depends on the curvature of $W^s_T$, and differs from one direction to
another. A quasi-Newton method learns it from the successive iterates. It replaces $\alpha$
by a matrix $\mathsfbi B$, built from the successive steps and changes of the projected
gradient, which approximates the inverse of the Hessian of the energy along $W^s_T$
(appendix~\ref{app:newton}). The step becomes $\bm s=-\mathsfbi B\bm g$, within the tangent
hyperplane of $W^s_T$. We use L-BFGS~\citep{nocedal2006}, whose first step goes to $\bm F$,
and return to $\bm s=-\bm g$ whenever $-\mathsfbi B\bm g$ is not a descent direction. On our
examples, L-BFGS needs $1.6$ to $4$ times fewer iterations than the step $-\bm g$
(appendix~\ref{app:qn}).

\paragraph{\textit{A bound on the step.}}
The manifold $W^s_T$ departs from its tangent hyperplane quadratically in the length of the
step. After a long step, the restoration therefore starts outside the band and has to
bisect. Moreover, the line of the restoration may cross the manifold on another sheet
(\S\,\ref{sec:closest}), or not cross it at all (figure~\ref{fig:step}a). We therefore impose
$\|\bm s\|\le\Delta$. As in a trust-region method~\citep{nocedal2006}, the bound $\Delta$, a
fraction of $\|\q_0\|$, is doubled after an accepted step that reached it and halved after a
rejected one (appendix~\ref{app:qn}).

\paragraph{\textit{Sufficient decrease.}}
A step can raise the energy, either because it overshoots the minimum along the curved
manifold or because its restoration converges to a spurious root. Since every iterate
satisfies the constraint, the energy itself serves as the merit function. We accept a step if
the restored point $\q_0'$ satisfies the Armijo condition $E(\q_0')\le
E(\q_0)+10^{-4}\langle\bm g,\bm s\rangle$. Otherwise, we halve the step and repeat the
restoration. A restoration that finds no crossing, or whose terminal state is rejected by the
acceptance test of \S\,\ref{sec:close}, counts as $E=\infty$.

We stop the descent when the decrease predicted to first order, $-\langle\bm g,\bm
s\rangle$, falls below the round-off level of the energy, $10^{-13}E$. At convergence,
$\q_0=\nu_g\,\bm p(0)$ and $\nu=\nu_g$. The result is the local minimum selected by the
initial direction (\S\,\ref{sec:discussion}).

\paragraph{\textit{First crossing.}}
\label{sec:firstcrossing}
Once the descent has stopped, we check that the edge is not crossed closer to the laminar state on
the ray of the seed. Since the restoration moves the iterates along $\bm p(0)$ and not along their
rays, it may bring them onto a sheet of the stable manifold that lies behind another one. We show such a case in \S\,\ref{sec:pcf}, where a ray first
crosses the edge and then a further sheet. The trajectories from such a sheet also land near the edge
state, so that the acceptance test does not reject them. We therefore integrate the trajectories from
a set of smaller radii on the ray. If they all decay directly, the seed is the first crossing of the
edge. Otherwise, we find the first crossing by bisection and restart the descent from this
point, which has a lower energy. The check costs one forward sweep per radius. Only two descents needed a
restart, both in plane Couette flow and from initial directions far from that of the seed
(appendix~\ref{app:pcfdirs}).

Table~\ref{tab:algo} summarizes the algorithm.

\begin{table}
\caption{The algorithm, for an edge state that is a saddle point.
Appendix~\ref{sec:extension} gives the changes for travelling waves and periodic orbits.}
\label{tab:algo}
\centering
\begin{tabular}{@{}rp{0.92\textwidth}@{}}
\toprule
 & \emph{Given}: the edge state $\q_e$, its adjoint unstable vector $\bm w$, a horizon $T$ and an initial direction $\bm d$.\\
0 & \emph{Initial restoration} (\S\,\ref{sec:forward}). On the ray of $\bm d$, bisect between decaying and escaping trajectories until the terminal state is within $\rho$ of $\q_e$, then apply Newton's method on the radius to $h_T(r\bm d)=0$. Set $\q_0=r\bm d$.\\
1 & \emph{Gradient} (\S\,\ref{sec:dal}). Integrate forward from $\q_0$ and the adjoint backward from $\bm w$: $\bm p(0)=\nabla h_T(\q_0)$.\\
2 & \emph{Projected gradient}~\eqref{eq:pg}: $\bm g=\q_0-\nu_g\,\bm p(0)$.\\
3 & \emph{Step} (\S\,\ref{sec:descent}): $\bm s=-\mathsfbi B\bm g$ (L-BFGS), or $-\bm g$ if this is not a descent direction, shortened to $\|\bm s\|\le\Delta$. If $-\langle\bm g,\bm s\rangle<10^{-13}E$, the descent has converged: go to line~6.\\
4 & \emph{Restoration} (\S\S\,\ref{sec:pgd}--\ref{sec:forward}). With $\bm n=\bm p(0)/\|\bm p(0)\|$, set $\q_0'=\q_0+\bm s+\xi\bm n$, where $\xi$ is a root of $h_T(\q_0+\bm s+\xi\bm n)$, found as in line~0; reject the root if its terminal state is farther than $\rho$ from $\q_e$ (\S\,\ref{sec:horizon}).\\
5 & \emph{Sufficient decrease}. If $E(\q_0')\le E(\q_0)+10^{-4}\langle\bm g,\bm s\rangle$, set $\q_0\leftarrow\q_0'$, update $\mathsfbi B$ and $\Delta$ and return to line~1; otherwise halve $\bm s$ and $\Delta$ and return to line~4.\\
6 & \emph{First crossing} (\S\,\ref{sec:descent}). Integrate forward from smaller radii on the ray of $\q_0$. If a trajectory does not decay directly, bisect on the radius to the first crossing of the edge, apply Newton's method as in line~0, set $\q_0$ to this point and return to line~1.\\
7 & \emph{Optional} (\S\,\ref{sec:newton}): Newton's method on~\eqref{eq:kktq} for $\q_0$ and $\nu$, from the end of the descent.\\
8 & \emph{Sensitivity} (\S\,\ref{sec:senscomp}): $\mathrm d\EMS/\mathrm d\bm\gamma$ from~\eqref{eq:envelope}, with $\nu=\nu_g$.\\
\bottomrule
\end{tabular}
\end{table}

\subsection{A final Newton iteration}
\label{sec:newton}

Since the energy along $W^s_T$ is stationary at the seed, the descent brings $\EMS$ to round-off, but
the minimizer $\q_0$ and the multiplier $\nu$ only to about the square root of
round-off. The sensitivity~\eqref{eq:dEMS}, however, depends on both. We can therefore
finish with Newton's method on the optimality conditions~\eqref{eq:kktq}, for the $n+1$
unknowns $\q_0$ and $\nu$. It converges quadratically, but only from within the band. Hence, we start it from the end
of the descent. The linear system of each iteration involves the Hessian $\nabla^2h_T$ only through its products with vectors. Each product
costs one tangent sweep and one second-order adjoint
sweep~\citep{ledimet2002}, so that the Hessian is never formed for large systems
(appendix~\ref{app:newton}). For the Waleffe and MFE models, we use a single Newton iteration. For the
Barkley model and plane Couette flow, the descent alone is accurate enough: the
sensitivities agree with recomputed seeds to $4\times10^{-8}$ and $2\times10^{-5}$
(\S\,\ref{sec:results}).

\subsection{Evaluating the sensitivity}
\label{sec:senscomp}

The sensitivity~\eqref{eq:dEMS} requires the derivative of $h_T$ with respect to the
parameters at fixed initial condition. As in \S\,\ref{sec:dal}, we use that $h_T=\ell$ for
the trajectory that solves the governing equations, with $\ell$ given by~\eqref{eq:ell}. A
change of the parameters also changes this trajectory. However, if $\bm p$ solves the
adjoint equations~\eqref{eq:adjoint}, this change does not contribute to $\ell$ to first
order~\eqref{eq:dell}. Therefore, only the explicit dependence of $\ell$ on the parameters
remains, through $\f$, $\q_e$ and $\bm w$, and we obtain
\begin{align}
  \frac{\mathrm d\EMS}{\mathrm d\bm\gamma}
  &=-\nu\,\frac{\partial h_T}{\partial\bm\gamma}\bigg|_{\q_0}
  =-\nu\,\frac{\partial\ell}{\partial\bm\gamma}\bigg|_{\q_0,\q,\bm p}\nonumber\\
  &=-\nu\biggl[\,
  \underbrace{\int_0^T\bigl\langle\bm p(t),\partial_{\bm\gamma}\f\bigl(\q(t);\bm\gamma\bigr)\bigr\rangle\,\mathrm dt}_{\text{flow map}}
  \;\underbrace{-\;\bigl\langle\bm w,\partial_{\bm\gamma}\q_e\bigr\rangle
  +\bigl\langle\partial_{\bm\gamma}\bm w,\dv\bigr\rangle}_{\text{terminal data}}\,\biggr],
  \label{eq:envelope}
\end{align}
where $\q(t)$ is the trajectory that starts from the minimal seed, $\bm p(t)$ the adjoint
field along it, and $\dv=\q(T)-\q_e$. The multiplier decreases like $\mathrm
e^{-\lambda_uT}$ with the horizon, and the bracket grows like $\mathrm e^{\lambda_uT}$.
Their product does not depend on $T$, up to the error of the landing condition, because
$\EMS$ itself does not.

\paragraph{\textit{Evaluation.}}
\label{sec:evaluation}
The integral only involves the trajectory and the adjoint field of the last direct--adjoint
loop. If $\f$ is affine in a parameter, as in the inverse of the Reynolds number or in the
gains of a linear feedback, $\partial_{\bm\gamma}\f$ is known in closed form, and we
accumulate the integral during the adjoint sweep. In general, automatic differentiation of
the time stepper with respect to $\bm\gamma$ gives the integral for all parameters in the
same sweep (appendix~\ref{app:sweeps}).

The terminal-data terms do not require the derivatives of $\q_e$ and $\bm w$ with
respect to each parameter (appendix~\ref{app:dw}). For the first term, differentiating
$\f(\q_e;\bm\gamma)=\bm 0$ gives $\langle\bm
w,\partial_{\bm\gamma}\q_e\rangle=-\langle\bm
w,\partial_{\bm\gamma}\f(\q_e;\bm\gamma)\rangle/\lambda_u$. This term does not depend on
the horizon, so that its share of the sensitivity decays like $\nu$, i.e.\ like $\mathrm
e^{-\lambda_uT}$. The share of the second term is even smaller, since it is also proportional to
$\|\dv\|$. We either drop this term or obtain it for all parameters from two linear systems
of the size of the state. Hence, the sensitivity to any number of parameters costs one
backward sweep and, if we keep the last term, two linear systems. We solve these systems for the
Waleffe model only, and use central differences of the recomputed edge object in the other examples.
Appendix~\ref{app:dw} also treats edge objects with phases.

\section{Results}
\label{sec:results}

In this section, we apply the method to three models and then to plane Couette flow. We write
each system in the notation of its source, so that a few letters have a different meaning than
in \S\S\,\ref{sec:method}--\ref{sec:algorithm} within one subsection. For instance, $u$, $v$ and
$w$ are amplitudes in the Waleffe model, and $r$ is the control parameter of Barkley's model.
The bold symbols of the method ($\q$, $\bm v$, $\bm w$, $\dv$, $\bm p$, $\bm g$) keep their
meaning throughout.

\begin{table}
\caption{Accuracy and cost of the minimal-seed energy: present method versus
the classical approach, DAL with bisection (tolerance $10^{-6}$ for the Waleffe and MFE models,
$10^{-5}$ for the Barkley model), from the same initial direction. Relative error: for the
classical approach, the difference with the value of the present method; for the present
method, the difference with its own value at a longer horizon ($T=800$, $1400$ and $150$
respectively). Sweeps: forward /
tangent / adjoint over the horizon $T$; the classical approach uses one forward and one adjoint
sweep per ascent iteration. Products: Hessian--vector products of the final Newton iteration,
each of one tangent, one adjoint and one second-order adjoint sweep. Total: all sweeps, a
product counting for three.}
\label{tab:cost}
\centering
\begin{tabular}{llrlrrrr}
\toprule
model & method & $T$ & rel.\ error & sweeps & products & total & time (s)\\
\midrule
Waleffe & classical & 800 & $+2\times10^{-5}$ & 4678/--/4678 & -- & 9356 & 137\\
        & classical & 1600 & $<10^{-6}$ & 13\,136/--/13\,136 & -- & 26\,272 & 699\\
        & present & 600 & $3\times10^{-14}$ & 113/35/11 & 5 & 174 & 3\\
MFE     & classical & 400 & $+5.4\times10^{-2}$ & 2124/--/2124 & -- & 4248 & 282\\
        & classical & 800 & $+9.2\times10^{-4}$ & 1741/--/1741 & -- & 3482 & 467\\
        & present & 800 & $3\times10^{-11}$ & 110/40/11 & 12 & 197 & 22\\
Barkley & classical & 50 & $+3.1\times10^{-4}$ & 1392/--/1392 & -- & 2784 & 222\\
        & classical & 100 & $<10^{-5}$ & 1532/--/1532 & -- & 3064 & 544\\
        & present & 100 & $2\times10^{-15}$ & 155/33/9 & -- & 197 & 20\\
\bottomrule
\end{tabular}
\end{table}

Table~\ref{tab:cost} compares the accuracy and the cost of the two approaches
for the three models, in sweeps over the horizon. The present method spends
most of its forward sweeps on the bisections that bring a radius
into the band (\S\,\ref{sec:forward}), along the initial ray and after
the first steps, namely $72\%$ of them in the Waleffe model and $85\%$ in the
Barkley model. The thresholds of the classical approach converge from above
and never beyond the bisection tolerance. Counting every sweep of the descent, the present method needs $15$
to $150$ times fewer sweeps than the classical approach at the horizon where the latter meets
its tolerance (in the MFE model, at its longest horizon). The final check of the first crossing
(\S\,\ref{sec:descent}) is not counted. We make it with $64$ radii, which can be integrated at once.
With these sweeps, the factor is still $12$ to $110$. Moreover, its error is several orders of
magnitude below that tolerance.

\begin{figure}[t]
  \centering
  \includegraphics[width=0.88\textwidth]{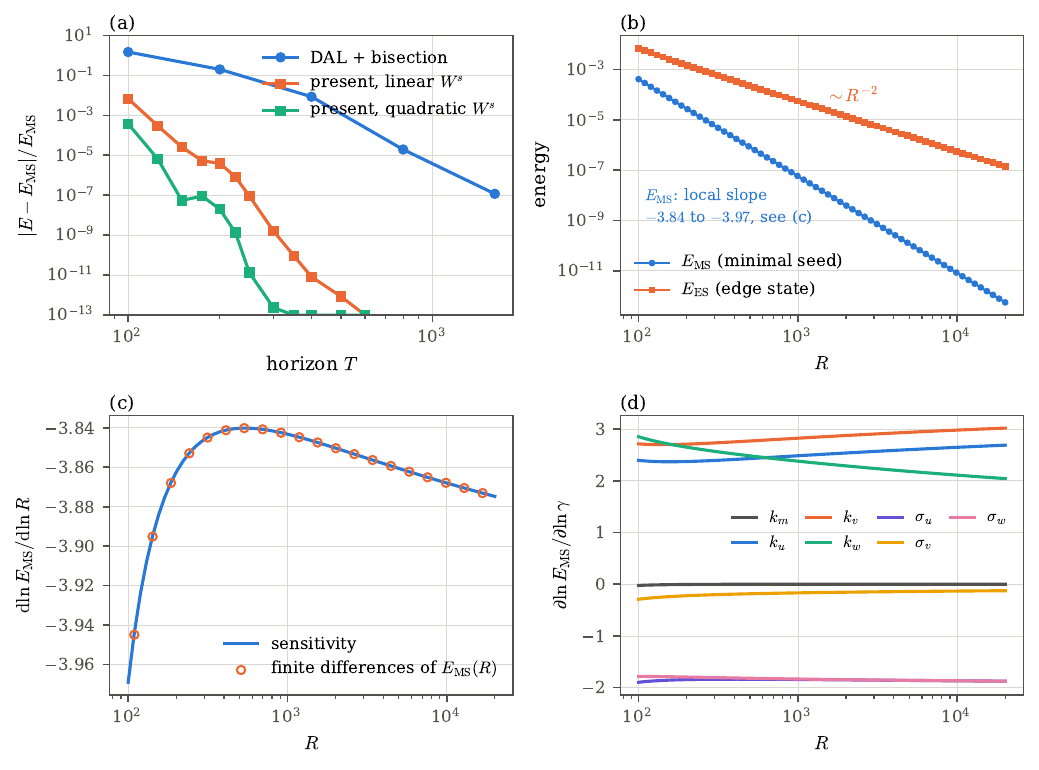}
  \caption{Waleffe model, edge state = fixed point.
    (a)~Relative error of the minimal-seed energy versus the horizon $T$:
    classical approach (DAL with bisection, threshold at horizon $T$), and the present method
    with the linear and the second-order landing conditions.
    (b)~Minimal-seed and edge-state energies versus $R$ ($61$ values of $R$,
    markers); the local exponent of $\EES$ tends to $-2$, that of $\EMS$ is
    shown in (c).
    (c)~Local exponent $\mathrm d\ln\EMS/\mathrm d\ln R$ from the
    sensitivity~\eqref{eq:envelope} (line) and from finite differences of the computed curve
    (circles).
    (d)~Logarithmic sensitivities $\partial\ln\EMS/\partial\ln\gamma$ of $\EMS$ to the seven
    other coefficients $\gamma$ of the model
    ($\sigma_u$ and $\sigma_w$ nearly coincide; that to $k_m$ is close to zero).}
  \label{fig:waleffe}
\end{figure}

\subsection{A steady edge state: the Waleffe model}
\label{sec:waleffe}

The four-mode model of \citet{waleffe1997} describes the
self-sustaining process by the amplitudes $\q=(m,u,v,w)$ of the mean-shear
correction, the streaks, the streamwise rolls and the streak instability,
\begin{equation}
\dot\q=
\begin{pmatrix}
-k_m^2m/R+\sigma_m w^2-\sigma_u uv\\
-k_u^2u/R+\sigma_u v-\sigma_w w^2+\sigma_u mv\\
-k_v^2v/R+\sigma_v w^2\\
-(k_w^2/R+\sigma_m)w+(\sigma_w u-\sigma_m m-\sigma_v v)w
\end{pmatrix},
\label{eq:waleffe}
\end{equation}
where $\q$ is the deviation from the laminar state and $R$ the Reynolds number. The energy is
$E=\tfrac12\|\q\|^2$, i.e.\ $\M$ is the identity. The wavenumbers $k_m$, $k_u$, $k_v$ and $k_w$ are $1.57$,
$2.28$, $2.77$ and $2.67$, and the coupling coefficients $\sigma_m$, $\sigma_u$, $\sigma_v$ and
$\sigma_w$ are $0.31$, $1.29$, $0.22$ and $0.68$.
The coefficient $\sigma_m$ damps the streak instability through the laminar
mean shear and couples it to the mean-shear
correction~\citep{waleffe1997,cossu2005}. Except where stated otherwise, we set
$\sigma_m=0$, a variant also studied by \citet{cossu2004} and \citet{cossu2011}. The
model is equivariant under $w\mapsto-w$. Therefore, every solution with $w\neq0$,
in particular the edge state and the minimal seed, has a mirror image of the
same energy. The laminar state $\q=\bm 0$ is linearly stable for
all $R$ and coexists with an upper-branch (`turbulent') fixed point, and the
lower-branch fixed point is the edge state. We checked that it has a single
unstable eigenvalue and that the two branches of its unstable manifold lead to the
laminar and the turbulent states at each of the $61$ Reynolds numbers of the continuation
below, from $R=100$ to $20\,000$. At
$R=300$, $\EES=6.496\times10^{-4}$, $\lambda_u=0.0152$, and the stable
eigenvalues are $-0.0082$ and $-0.029\pm0.023\,\mathrm i$. We discretize the flow map with the
fourth-order Runge--Kutta scheme and $\Delta t=0.25$.

\begin{figure}[t]
  \centering
  \includegraphics[width=0.88\textwidth]{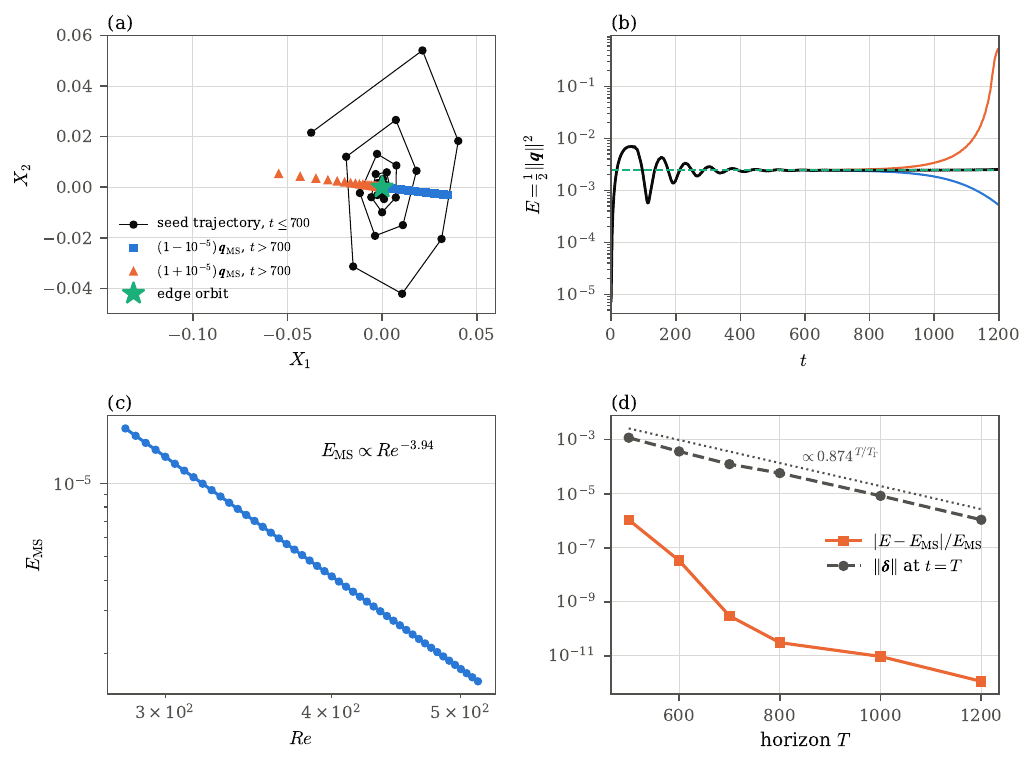}
  \caption{MFE model, edge state = unstable periodic orbit ($Re=345$).
    (a)~Poincar\'e section through a point of the edge orbit, normal to the
    orbit there. $X_1,X_2$ are the coordinates along the two leading
    principal axes of the set of crossings (the leading right singular vectors
    of the matrix of their deviations from the orbit, projected on the
    section). The orbit appears as a fixed point (star). Black: crossings of the trajectory from the minimal seed,
    $t\le700$, spiralling in; blue and orange: crossings of the trajectories
    from $(1\mp10^{-5})\,\qms$ for $t>700$, leaving along the unstable
    direction towards the laminar and the turbulent states.
    (b)~Energy of the same trajectories; dashed: mean energy of the orbit.
    (c)~Minimal-seed energy versus $Re$ ($48$ values).
    (d)~Convergence with the horizon: relative difference of $\EMS$ with its value at
    $T=1400$, and terminal distance $\|\dv\|$ to the orbit; dotted: slope of
    $0.874^{\,T/T_\Gamma}$, the decay of the complex pair of Floquet multipliers.}
  \label{fig:mfe}
\end{figure}

\paragraph{\textit{Accuracy and cost.}}
From a generic initial direction, $\bm d\propto(1,1,1,1)$, the
descent and one Newton iteration converge to
$\EMS=5.858\times10^{-6}$. The values obtained at $T=600$ and $T=800$ agree to thirteen digits. A
direct time integration with an adaptive eighth-order scheme confirms that
$(1-10^{-7})\,\qms$ relaminarizes and that $(1+10^{-7})\,\qms$
reaches the turbulent state.

Figure~\ref{fig:waleffe}(a) compares the
convergence with the horizon to that of the classical approach, DAL with bisection, from the
same initial direction and with a bisection tolerance of $10^{-6}$. With the
linear landing condition~\eqref{eq:h}, the relative error is $3\times10^{-5}$
at $T=150$, $2\times10^{-9}$ at $T=300$ and below $10^{-12}$ at $T=500$. With
the second-order condition of \S\,\ref{sec:quadratic}, it is below
$10^{-7}$ already at $T=150$ and at round-off from $T=300$ on. For a
given accuracy, the second-order condition thus roughly halves the horizon. Both
errors decay faster over this range than the asymptotic rates
$\mathrm e^{(2\lambda_1-\lambda_u)T}$ and $\mathrm e^{(3\lambda_1-\lambda_u)T}$ of
\S\,\ref{sec:horizon}, with $\lambda_1=-0.0082$ and $\lambda_u=0.0152$,
because the curvature of the stable manifold along the slowest stable
direction is small ($\Psi_{11}=0.011$, against $0.15$ to $3.0$ for the
coefficients that involve the faster complex pair). In contrast, the bias of the classical
threshold depends on the horizon, not on the
bisection tolerance (\S\S\,\ref{sec:classical} and~\ref{sec:horizon}). It
falls below that tolerance only at $T=1600$, after some $13\,000$
forward and as many adjoint sweeps.

At $T=600$, the present method needs $113$ forward, $35$ tangent and
$11$ adjoint sweeps in eight descent iterations, and one Newton iteration of five
Hessian--vector products
(table~\ref{tab:cost}). Of the forward sweeps, $36$ locate the first crossing along the initial ray,
and $45$ bring the stepped point into the band after the first
three steps (\S\,\ref{sec:start}).
The seed also satisfies the necessary condition of \citet{cossu2004},
$\mathrm dE/\mathrm dt=0$ at $t=0$, to $10^{-8}$ relative to the viscous
decay rate. Indeed, its trajectory stays on $W^s(\q_e)$, so that the energy along this trajectory must be
minimal at $t=0$.

\paragraph{\textit{Dependence on the Reynolds number.}}
We continue the seed in $R$, converging the edge state again and starting from the previous seed
at every step. This gives $\EMS(R)$ for $100\le R\le20\,000$ in
$61$ steps of $3$ to $30$ seconds each (figure~\ref{fig:waleffe}b). The edge-state
energy tends to $R^{-2}$, since its local exponent increases from $-2.37$ at $R=100$
to $-2.00$ at $R=20\,000$. However, the minimal seed does not follow a single power
law. Its local exponent $\mathrm d\ln\EMS/\mathrm d\ln R$
(figure~\ref{fig:waleffe}c) increases from $-3.97$ at $R=100$ to a maximum of
$-3.84$ near $R=550$, and drifts back to $-3.87$ at $R=20\,000$. We obtain this exponent at every
$R$ from the sensitivity~\eqref{eq:envelope}, and it agrees
with finite differences of the computed curve to within their accuracy
($2\times10^{-4}$). For $R>500$, \citet{cossu2004}
fitted a threshold amplitude $\sqrt{2\EMS}=194\,R^{-1.92}$. A fit of our
results for $500<R\le1000$ gives $196\,R^{-1.921}$. With
$\sigma_m=0.31$, the threshold amplitude approaches $R^{-1}$
instead~\citep{cossu2004,cossu2005}, so that this coupling changes the scaling
of the threshold and not only its value.

\paragraph{\textit{Sensitivity to all parameters.}}
The same calculation gives the derivative of $\EMS$ with respect to every coefficient $\gamma$
of the model. Figure~\ref{fig:waleffe}(d) shows the logarithmic sensitivities
$\partial\ln\EMS/\partial\ln\gamma$, i.e.\ the relative change of $\EMS$ per
relative change of $\gamma$. They involve no finite difference in the parameters. At $R=300$,
they agree to $1\times10^{-10}$ with central differences of recomputed minimal-seed
energies.
Further checks, based on the scaling symmetries of the model and on the horizon, are given in
the supplementary material, \S\,S3.
The threshold is most sensitive to the
damping of the streaks, rolls and streak instability, with logarithmic
sensitivities of $+2.4$ to $+2.7$ at $R=300$, and insensitive to the damping of the mean-shear
correction ($-0.002$). A stronger lift-up ($\sigma_u$) or a stronger coupling of the streak
instability to the streaks ($\sigma_w$) lowers it in equal measure ($-1.84$ and $-1.81$).

\subsection{A periodic edge state: the nine-mode MFE model}
\label{sec:mfe}

The model of \citet{moehlis2004} is a
nine-mode Galerkin truncation of sinusoidal shear flow between free-slip
walls. We use the minimal flow unit $L_x=1.75\pi$, $L_z=1.2\pi$. The deviation $\q$ from the
laminar profile has the components $a_1-1,a_2,\dots,a_9$, where $a_i$ are the amplitudes of the nine
modes, and $E=\tfrac12\|\q\|^2$. We discretize the flow map with the fourth-order Runge--Kutta
scheme and $\Delta t=0.1$.

At $Re=345$, a turbulent attractor coexists with the laminar state. \citet{kim2008} report such an
attractor for $335\lesssim Re\lesssim515$ in this domain, chaotic up to $Re\approx355$, and our
long time integrations at $Re=345$ are consistent with this (appendix~\ref{app:software}). However, some trajectories
visit the turbulent region for several thousand time units and then relaminarize. The
edge (\S\,\ref{sec:intro}) is therefore not everywhere the boundary of a basin of attraction. The edge
state found by edge tracking is an unstable periodic orbit~\citep{kim2008}, which we converge by multiple
shooting (appendix~\ref{sec:terminal}). Its period is $T_\Gamma=13.65$. It has a
single unstable Floquet multiplier, $\mu_u=1.148$, and the next ones are
$0.908$ and the complex pair $0.322\pm0.813\,\mathrm i$, of modulus $0.874$. The model is equivariant under two
sign changes of the modes. The orbit is invariant under one of them, and the
other maps it to a distinct orbit with the same properties. Edge tracking from
eight random directions always converged to one of the two orbits.

From the direction of the streamwise rolls, the descent ($8$
iterations) and one Newton iteration give
$\EMS=7.428\times10^{-6}$ at $T=800$, i.e.\
$\|\qms\|=3.854\times10^{-3}$. The seed is
dominated by the roll mode $a_3$ ($96\%$ of its energy), with smaller
contributions of the spanwise-modulated modes $a_5$, $a_7$ and $a_8$. Its
trajectory first undergoes transient growth, then
approaches the orbit along its stable manifold and stays close to it until the end of
the horizon (figure~\ref{fig:mfe}b). In a Poincar\'e section (figure~\ref{fig:mfe}a), its crossings
spiral into the orbit by about $68^\circ$ per period. The trajectories from the seed perturbed by
$\pm10^{-5}$ of its amplitude leave the orbit after
$t\approx800$ along the unstable direction, towards the laminar state and towards
turbulence.

The complex pair sets the convergence with the horizon over the range shown in
figure~\ref{fig:mfe}(d), where the terminal distance $\|\dv\|$ decays like
$0.874^{\,T/T_\Gamma}$. Indeed, the trajectory from the seed excites this pair
much more than the slower mode of multiplier $0.908$, whose share of $\dv$ is $17$ times
smaller at $T=500$ and would dominate only beyond $T\approx1450$. The energy at $T=800$ differs
from that at $T=1400$ by $3\times10^{-11}$ in relative value, so that it is converged to ten digits.

\citet{arxiv2508} recently computed the minimal seed of this model by a penalty
formulation of the nonlinear optimal perturbation at horizon $200$, refined by
bisection. They report a perturbation of amplitude
$4.59\times10^{-3}$ along a direction almost purely in $a_3$. Our landing
condition reproduces this amplitude when imposed along their direction, with a
crossing at $4.5850\times10^{-3}$. The two calculations thus describe the same
edge. However, the minimal seed, at an angle of $11^\circ$ from their direction, lies
$16\%$ closer to the laminar state, i.e.\ $29\%$ lower in energy. The finite
horizon of a nonlinear optimal perturbation biases the seed towards the
directions of largest transient growth, here the pure roll.

Continuation in $Re$ gives $\EMS(Re)$ for $280\le Re\le515$ (figure~\ref{fig:mfe}c). This range
starts below the appearance of the turbulent attractor and ends where it
disappears~\citep{kim2008}, but the edge orbit and the minimal seed vary smoothly throughout. A
fit gives $\EMS\propto Re^{-3.94}$, close to the exponents of the Waleffe
model. The mean energy of the edge state scales like
$Re^{-2}$~\citep{kim2008}, also as in the Waleffe model, and the unstable multiplier of the orbit falls from
$1.186$ to $1.097$.

\paragraph{\textit{Sensitivity.}}
At $Re=345$ and $T=800$, one backward sweep gives the flow-map term
of~\eqref{eq:envelope} for the three parameters. We obtain the terminal-data terms, which contribute less than
$10^{-3}$ of the total here, from central differences of the orbit recomputed at
perturbed parameters (appendix~\ref{app:dw}). The logarithmic sensitivities are
\begin{equation}
  \frac{\partial\ln\EMS}{\partial\ln Re}=-3.928,\qquad
  \frac{\partial\ln\EMS}{\partial\ln L_x}=-0.264,\qquad
  \frac{\partial\ln\EMS}{\partial\ln L_z}=-1.548 .
  \label{eq:mfesens}
\end{equation}
As a check, we recomputed the edge orbit and the minimal seed with each
parameter changed by $\pm0.1\%$ and $\pm0.2\%$. The central differences of
these energies, extrapolated to zero step, agree with~\eqref{eq:mfesens} to
$7\times10^{-9}$, $5\times10^{-8}$ and $2\times10^{-8}$ in relative value. The
local exponent in $Re$ is close to the fitted one. Moreover, the threshold is six
times more sensitive to the spanwise period of the minimal flow unit than to
its streamwise period, so that a wider box lowers it much more than a
longer one.

\subsection{A travelling edge state: Barkley's model of puffs}
\label{sec:barkley}

Barkley's two-variable model of transitional pipe flow~\citep{barkley2011,barkley2016}
reduces the flow to the turbulence intensity $q(x,t)$ and the centreline
velocity $u(x,t)$ along the pipe,
\begin{subequations}
\label{eq:barkley}
\begin{align}
  \partial_tq+(u-\zeta)\partial_xq&=q\bigl(r+u-U_0-(r+\delta)(q-1)^2\bigr)+D\,\partial_x^2q,\\
  \partial_tu+u\,\partial_xu&=\epsilon_1(U_0-u)+\epsilon_2(\bar U-u)\,q,
\end{align}
\end{subequations}
with $\zeta=0.8$, $D=0.5$, $\delta=0.1$, $\epsilon_1=0.1$, $\epsilon_2=0.2$,
$U_0=2$ and $\bar U=1$~\citep{barkley2016,frishman2022}. The parameter $r$ plays the role of the
Reynolds number. The laminar state is $q=0$, $u=U_0$. We write the
perturbation $\q=(q,\,u-U_0)$ with $E=\tfrac12\int_0^L(q^2+(u-U_0)^2)\,\mathrm
dx$ on a periodic domain of length $L=100$. In the deterministic model, puffs
are stable travelling waves over a range of $r$, and the boundary of their
basin is the stable manifold of an unstable travelling wave, the `decay
edge'~\citep{frishman2022}. We obtain it by edge tracking from a localized
bump of $q$ and converge it by Newton's method in the comoving frame. The speed
$c$ is an additional unknown, and a phase condition fixes the position of the wave.
At $r=0.6$, it travels at $c=0.9385$ with a single unstable eigenvalue
$\lambda_u=0.1627$ and energy $0.3296$. The next eigenvalue is zero, with
eigenvector $\partial_x\q_e$ (translation), and the next ones form a stable
pair with real part $-0.097$.

\begin{figure}[t]
  \centering
  \includegraphics[width=0.88\textwidth]{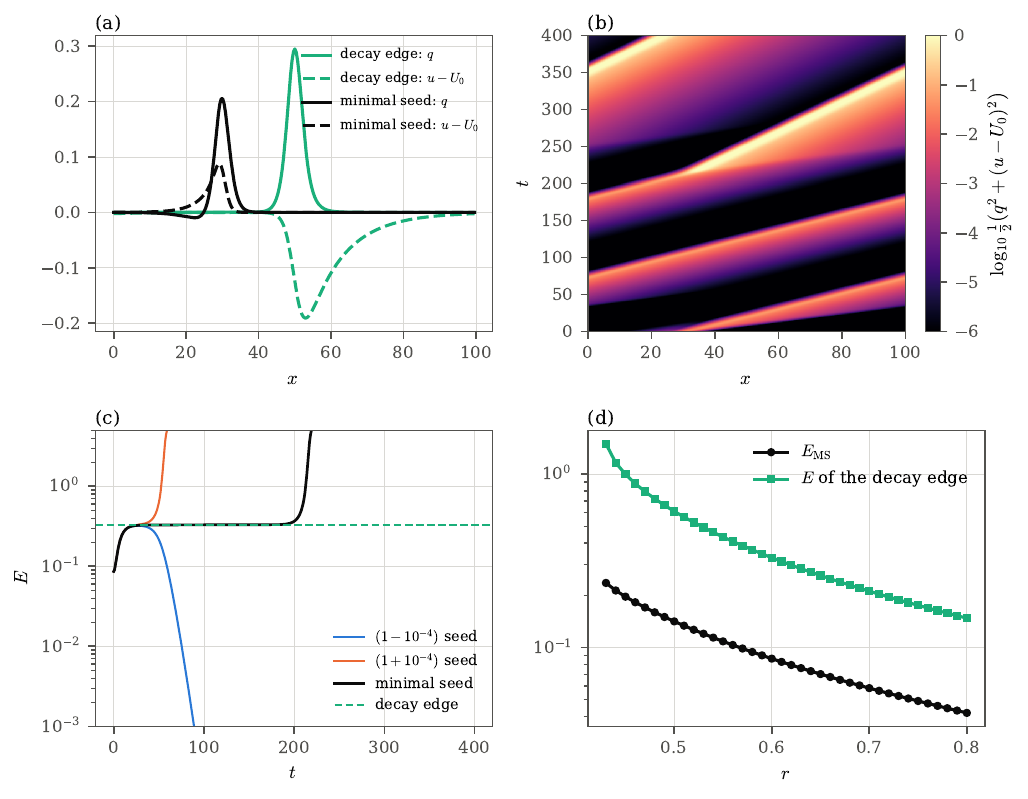}
  \caption{Barkley model, edge state = travelling wave (the decay edge), $r=0.6$.
    (a)~Profiles of the minimal seed and of the decay edge, the latter
    translated along $x$ for clarity.
    (b)~Space--time diagram of the local perturbation energy
    $\tfrac12\bigl(q^2+(u-U_0)^2\bigr)$, in logarithmic scale, from the minimal
    seed, which settles on the decay edge by $t\approx75$ and travels with it
    until round-off error takes it to a puff near $t=210$ (the domain is
    periodic).
    (c)~Energy of the trajectories from the seed and from $(1\pm10^{-4})$
    times the seed; dashed: energy of the decay edge.
    (d)~Minimal-seed energy (black) and energy of the decay edge (green)
    versus $r$ ($38$ values).}
  \label{fig:barkley}
\end{figure}

The terminal object is the group orbit of the decay edge, with the translation as its single phase.
With the linear landing condition and
$T=150$, starting from a Gaussian bump of $q$,
the descent converges in $8$
iterations to
$\EMS=0.08630$ (figure~\ref{fig:barkley}). The energy is the same to $10^{-13}$ for every horizon
between $75$ and $200$, and at $T=250$ the terminal state has already left the edge. The minimal
seed is a localized bump of turbulence of peak $0.205$ and width $\approx10$, which
carries $83\%$ of the energy. It is accompanied by a local \emph{increase} of the
centreline velocity of up to $0.087$, which carries the rest. Since the local
growth rate of $q$ increases with $u$, accelerating the flow where the
turbulence is seeded is cheaper than seeding more turbulence. For comparison,
the threshold amplitude of a Gaussian bump of $q$ of the same width
corresponds to $E=0.1068$, which is $24\%$ higher. The trajectory from the seed
reaches the decay edge by $t\approx75$ and stays close to it until round-off,
amplified by $\mathrm e^{\lambda_ut}$, takes it away near $t=210$
(figure~\ref{fig:barkley}b,c).

At $T=100$, the same descent needs a tenth of the forward sweeps that DAL
with bisection needs to reach its tolerance of $10^{-5}$ from the same
direction (table~\ref{tab:cost}). The large unstable
eigenvalue of the decay edge makes this model favourable to the classical
approach, since trajectories that cross the edge leave it quickly. Refining
the grid to $N=384$ changes $\EMS$ in the twelfth digit, and halving the time step
changes it by $2\times10^{-8}$.

Continuation in $r$
(figure~\ref{fig:barkley}d) follows the seed from $r=0.43$ to $r=0.80$, in steps of $0.01$,
six of which we subdivide, with four to eight descent iterations per step. The lower end is close to the
saddle-node bifurcation at which the decay edge and the puff are born and
where $\lambda_u\to0$. Over this range, $\EMS$ decreases by a factor of
$5.6$, while the energy of the decay edge decreases by a factor of $10$. The
minimal-seed energy does not follow a power law, since its local exponent $\mathrm d\ln\EMS/\mathrm d\ln r$
varies from $-4.4$ near the saddle-node to $-2.4$ at $r=0.8$.

\paragraph{\textit{Sensitivity.}}
The logarithmic sensitivities of $\EMS$ to the
eight coefficients of~\eqref{eq:barkley}, at $r=0.6$ and $T=100$, are
\begin{equation}
  \setlength{\arraycolsep}{4.5pt}
  \begin{array}{ccccccccc}
    \gamma & r & \zeta & D & \delta & \epsilon_1 & \epsilon_2 & U_0 & \bar U\\[3pt]
    \dfrac{\partial\ln\EMS}{\partial\ln\gamma} & -2.595 & -0.365 & 0.639 & 0.730 & -0.078 & 0.981 & 2.050 & -1.025
  \end{array}
  \label{eq:barkleysens}
\end{equation}
One backward sweep gives the flow-map term of~\eqref{eq:envelope} for the eight coefficients. We obtain the
terminal-data terms, which are $10^{-7}$ of the total, from central differences of the recomputed
wave. Each sensitivity agrees to $4\times10^{-8}$ with central differences of recomputed
minimal-seed energies. A Galilean invariance of the model provides a further check
(supplementary material, \S\,S3).

The threshold rises with whatever strengthens the action of
turbulence on the mean flow. Indeed, $\epsilon_2$ and $U_0-\bar U$ enter mostly
through their product, and both logarithmic sensitivities are close to one. The threshold
also rises with the decay rate $\delta$ of weak turbulence in laminar flow and
with its diffusion $D$. It falls with $r$, with the local exponent $-2.595$,
and with the offset $\zeta$ between the advection speeds of the mean flow and
of the turbulence. It hardly depends on the relaxation rate $\epsilon_1$
of the mean flow.

\subsection{Plane Couette flow}
\label{sec:pcf}

\begin{figure}[t]
  \centering
  \includegraphics[width=\textwidth]{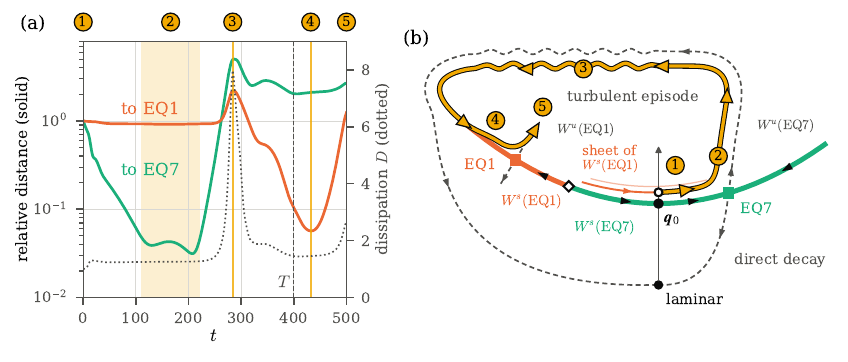}
  \caption{Plane Couette flow, $Re=400$: the descent with the edge state EQ1 as terminal object.
    (a)~Trajectory from its last iterate ($24\times33\times24$, $T=400$): distances to the closest copies of EQ7
    and EQ1, relative to the norm of each equilibrium, and dissipation $D$. The numbers mark the start of the
    trajectory~(1), its stay near EQ7 (2, shaded), the turbulent episode~(3), the closest approach to EQ1~(4) and the
    departure from it~(5), beyond the horizon~$T$.
    (b)~Two-dimensional sketch, without scale, of the edge near the minimal seed, in the
    $S$-invariant subspace, with the trajectory of (a) (yellow, same numbers). Hypersurfaces are drawn as curves. The primary
    sheet of the edge, which separates direct decay (below) from a turbulent
    episode (above), consists of the stable manifolds of EQ7 (green) and of EQ1
    (thick orange). The diamond marks the boundary between these two parts. Dashed:
    unstable manifolds; both branches of that of EQ7 lead to the laminar state,
    the upper one through an episode and around the end of the sheet. The thin
    orange curve is a further sheet of $W^s(\mathrm{EQ1})$ and, at the same
    time, the trajectory from any of its points (another sheet is drawn faintly above it). The trajectory of (a) follows
    this curve, but it passes EQ1 without converging to it and leaves along its unstable manifold, since the descent has not converged. Along
    the ray from the laminar state, the minimal seed $\q_0$ (black dot) is the
    first crossing of the edge, and the last iterate of (a) lies at the next
    crossing (open circle). Points of the ray between the two
    go through an episode and decay without converging to EQ1.}
  \label{fig:folds}
\end{figure}

\begin{figure}[t]
  \centering
  \includegraphics[width=\textwidth]{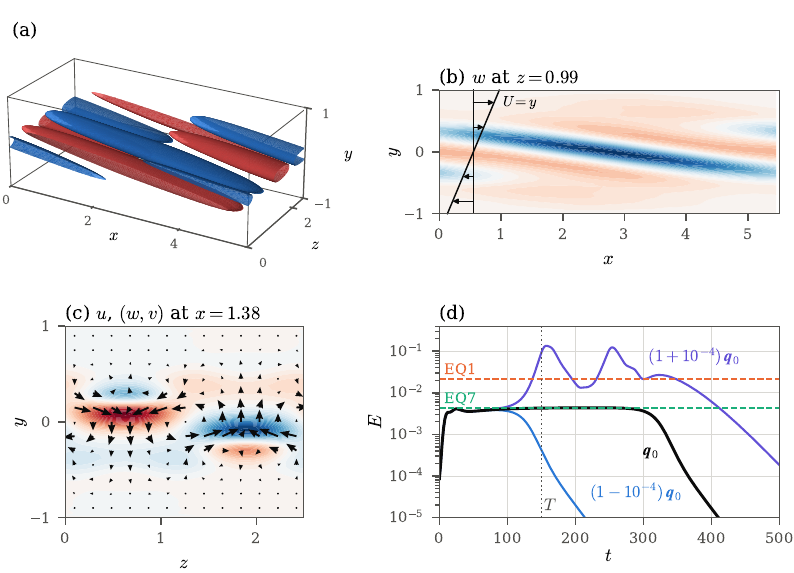}
  \caption{Plane Couette flow, $Re=400$: the minimal seed ($32\times33\times32$
    grid). (a)~Isosurfaces of the spanwise velocity, $w=\pm0.45\max|w|$ (red,
    blue), in the domain $[0,2\pi/1.14]\times[0,2\pi/2.5]\times[-1,1]$.
    (b)~Spanwise velocity in the plane $z=0.99$, where $|w|$ is largest, with
    the laminar profile $U=y$ sketched on the left. The structure is tilted
    against the shear. (c)~Streamwise velocity (colour) and in-plane velocity
    $(w,v)$ (arrows) in the cross-section of largest energy. Colour scales are
    symmetric, with $\max|w|=0.041$ and $\max|u|=0.029$. (d)~Energy of the trajectories from
    the minimal seed $\q_0$ and from $(1\pm10^{-4})\,\q_0$. Dashed: energies of EQ7 and EQ1. Dotted: horizon $T=150$.}
  \label{fig:pcfseed}
\end{figure}

We consider plane Couette flow at $Re=400$ in the domain of
\citet{gibson2009}, $[0,2\pi/1.14]\times[-1,1]\times[0,2\pi/2.5]$. Energy is the
volume average $E=\tfrac1{2V}\int|\bm u|^2\,\mathrm dV$ of the perturbation of
the laminar profile. We use $24\times33\times24$ and
$32\times33\times32$ grid points (before dealiasing), with $\Delta t=1/32$
(appendix~\ref{app:software}).
Norms and distances are measured in the energy norm of \S\,\ref{sec:method},
$\|\q\|=\sqrt{2E(\q)}$, which is the norm $\|\tilde{\bm u}\|$ of the velocity
field used by \citet{gibson2009}.

In this small domain, turbulence is transient~\citep{gibson2008,gibson2009}. The
laminar state is the only attractor, and turbulent episodes are carried by a chaotic
saddle~\citep{lai2011}. During an episode, the dissipation $D$, normalized by its laminar
value, exceeds about $2$ and reaches $8$. Therefore, there is no basin
boundary, and the surface that matters is the edge of \citet{skufca2006}
(\S\,\ref{sec:intro}). Arbitrarily close initial conditions on either side of the edge
either decay directly or first go through a turbulent episode, and the lifetime of a
trajectory, i.e.\ the time before it relaminarizes, diverges at the edge. The edge is
made of the stable sets of the edge states~\citep{skufca2006,vollmer2009}, and
the minimal seed is its lowest point. We count a trajectory
as turbulent once $D>2$ and as decaying once its energy falls below
$1\%$ of its initial value. Minimal seeds of plane
Couette flow have been computed in larger domains, at the same Reynolds number
in the domain $4\upi\times2\times2\upi$ by \citet{cherubini2015}, and at higher
Reynolds numbers by \citet{monokrousos2011}, \citet{rabin2012} and
\citet{duguet2013}. We are not aware of a computation in this domain.

\paragraph{\textit{The edge state.}}
Edge tracking converges to EQ1, the lower-branch equilibrium of
\citet{nagata1990}, as in the larger domain of \citet{schneider2008}. EQ1 is the only known
equilibrium of this domain with a single unstable eigenvalue~\citep{gibson2009}, $\lambda_u=0.0501$. The two branches
of its unstable manifold lead to direct decay and to a turbulent episode, so that EQ1 is an edge state. Like the laminar
state, it is invariant under the group $S=\{e,s_1,\allowbreak s_2,s_3\}$
of \citet{gibson2009}, where $e$ is the identity and
\begin{equation}
  \begin{aligned}
    s_1[u,v,w](x,y,z)&\!=\![u,v,-w](x+L_x/2,y,-z),\\
    s_2[u,v,w](x,y,z)&\!=\![-u,-v,w](L_x/2-x,-y,z+L_z/2),\\
    s_3[u,v,w](x,y,z)&\!=\![-u,-v,-w](-x,-y,-z+L_z/2),
  \end{aligned}
  \label{eq:S}
\end{equation}
a shift-reflection, a shift-rotation, and an inversion through the origin combined
with a half-period shift in $z$. The group is generated by the commuting involutions $s_1$ and
$s_2$, with $s_3=s_1s_2$. The $S$-invariant fields form a subspace that is
invariant under the dynamics. Restricting a computation to this subspace, as we did for the edge tracking,
reduces the number of unknowns about fourfold and removes the continuous translations.

\paragraph{\textit{A first attempt with the edge state.}}
As for the three models, we first look for the lowest point of the stable manifold of the edge
state. We therefore impose the landing condition on EQ1, with the horizon $T=400$. The iterates of a first descent, in
the full state space, became nearly $S$-invariant. From one of them, we therefore also ran the descent within the
$S$-invariant subspace. Both descents end in the same region, at the energies $8.795\times10^{-5}$ and $8.765\times10^{-5}$, but neither has
converged after $12$ hours on one GPU (appendix~\ref{app:pcfedge}). In the subspace, the terminal deviation is
still equal to $10\%$ of $\|\bm a\|$, and the root along the ray frequently jumps between
neighbouring crossings of the stable manifold.

The trajectory from the last iterate shows that something is wrong (figure~\ref{fig:folds}a). On the
three models, the trajectory from the seed settles on the edge state without becoming turbulent
before. Here, in contrast, it first comes within about $3\%$ of another state, and stays close to it for
$110\lesssim t\lesssim220$. It then goes through a turbulent episode, in which $D$ reaches $8$, and
approaches EQ1 only afterwards, to within $6\%$ near $t=430$. Newton's method, started from this
trajectory, identifies the other state as the equilibrium EQ7 of \citet{gibson2009}.

\paragraph{\textit{The geometry of the edge.}}
EQ7 has one fifth of the energy of EQ1. It is also $S$-invariant and, within the
$S$-invariant subspace, it has a single unstable direction, with $\lambda_u=0.0707$. Why does a trajectory
that ends near EQ1 first visit EQ7? A first explanation would be a heteroclinic orbit
from EQ7 to EQ1 within the edge, which the trajectory would follow. However, the
unstable manifold of EQ7 rules out this connection in the subspace. One of its two branches decays
directly. The other goes through a turbulent episode, and then decays without coming closer to EQ1 than
$88\%$ of its norm. Hence, the two branches of EQ7 leave the edge on either side, as those of EQ1 do.
Within the subspace, EQ7 is thus an edge state as well. The edge contains the stable
manifolds of both equilibria, which meet along a set of lower dimension, and our edge tracking only
found one of them.

Figure~\ref{fig:folds}(b) sketches the resulting geometry. Along the rays near the
last iterate, the first crossing of the edge is $W^s(\mathrm{EQ7})$. Below it, trajectories decay
directly. Above it, they leave EQ7 along the upper branch of its unstable manifold and go
through a turbulent episode. Almost all of these trajectories then
relaminarize. However, some of them converge to EQ1. Their initial conditions form further
sheets of $W^s(\mathrm{EQ1})$, behind $W^s(\mathrm{EQ7})$ as seen from the laminar state. These sheets belong to the same smooth hypersurface as the
primary sheet of $W^s(\mathrm{EQ1})$. Indeed, followed backward in time from EQ1, this hypersurface
is stretched and folded by its passages through the turbulent part of state space, and
therefore crosses a given region many times (supplementary material, \S\,S4.1). Two sheets are
connected through such a passage. In the sketch, the thin orange curve is at once a sheet
and the trajectory that starts from it. The trajectory of figure~\ref{fig:folds}(a) runs along this curve (yellow).

The last iterate of the descent with EQ1 lies on such a sheet, just behind $W^s(\mathrm{EQ7})$. This explains
both observations. First, the landing condition on EQ1 has to be met through a chaotic episode, so that
the descent converges slowly and irregularly. Second, a point of a further sheet lies
farther along its ray than the first crossing. In this region, the
lowest point of the edge therefore lies on $W^s(\mathrm{EQ7})$, and the landing condition has to be imposed
on EQ7.

\paragraph{\textit{The minimal seed.}}
In the full state space, however, EQ7 has three unstable directions~\citep{gibson2009}. A trajectory converges to EQ7
only if it has no component along any of them. These three conditions define a manifold of codimension
three, and not a hypersurface such as the edge (supplementary material, \S\,S4.2). In contrast, the two additional unstable directions are absent
from the $S$-invariant subspace. The restriction to this subspace was only a convenience so far. It now makes
EQ7 an edge state, with a stable manifold of codimension one, so that the formulation of
\S\,\ref{sec:method} applies without change. The seed is also invariant under a further symmetry of EQ7, the
shift by half a period in both $x$ and $z$, which we impose as well (appendix~\ref{app:pcfval}).

With EQ7 as terminal object, the horizon no longer contains a turbulent episode, and $T=150$ is
sufficient. Started from the last iterate of the descent with EQ1, the descent now converges to the round-off level
of the energy in $12$ iterations, i.e.\ in seven minutes on one GPU. The seed
satisfies~\eqref{eq:kktq} to $7\times10^{-8}$ in the energy norm, and the trajectories from
$64$ smaller radii on its ray all decay. The energy changes by $2\times10^{-10}$ in relative value with $T=200$, and by
$1.7\times10^{-4}$ on the finer grid. Hence
\begin{equation}
  \EMS=8.690\times10^{-5},\qquad \|\tilde{\bm u}_0\|=\sqrt{2\EMS}=0.01318,
  \label{eq:pcfems}
\end{equation}
to within $2\times10^{-4}$. This is $2\%$ of the energy of EQ7 and $0.4\%$ of
that of EQ1, and $0.9\%$ below the energy of the last iterate with
EQ1. Direct numerical simulation on the finer grid confirms the seed. The perturbation
$(1-10^{-k})\,\q_0$ decays directly and $(1+10^{-k})\,\q_0$ goes through a turbulent episode for
$k=2$, $3$ and $4$ (figure~\ref{fig:pcfseed}d).

The minimal seed is concentrated in the core of the
channel, with $79\%$ of its energy in $|y|<0.3$ (figure~\ref{fig:pcfseed}a--c). It is
dominated by the oblique modes of the fundamental wavenumbers,
$(k_x,k_z)=(1.14,\pm2.5)$, which carry $74\%$ of its energy, while the
streamwise-invariant modes $(0,\pm5)$ carry $17\%$. The spanwise
velocity carries half of the energy, the wall-normal and streamwise ones
$29\%$ and $23\%$. In the $x$--$y$ plane, the structures are thin sheets tilted
against the shear, which the mean flow rotates through
the vertical. The energy grows fortyfold in $20$ time units by the Orr
mechanism, as for minimal seeds of other shear
flows~\citep{pringle2012,rabin2012}. The trajectory then settles on EQ7, to
within $0.3\%$ near $t=230$, and leaves it for the laminar state near $t=300$
(figure~\ref{fig:pcfseed}d).

\paragraph{\textit{Is it the lowest point?}}
We checked this in two ways. First, this descent starts from the direction found with EQ1. We
therefore repeated it from eight other directions, four of them random
(appendix~\ref{app:pcfdirs}). Three of the random starts never come close enough to EQ7 for the
landing condition to be imposed. The other five descents all lead to the same seed, two of them after
a restart from the first crossing of the edge (\S\,\ref{sec:descent}). We have thus found no lower
minimum, although eight directions do not prove that the seed is the global one. Second, the
restriction to the $S$-invariant subspace could hide lower points of the edge. We therefore added to the
seed small perturbations outside the subspace, and located the edge by bisection between direct decay and
turbulent episodes, which needs no landing condition. The energy of the edge increases in every direction tested
(appendix~\ref{app:pcfval}). This indicates that the seed is also a local minimum in the full state space.

\paragraph{\textit{Sensitivity to the Reynolds number.}}
On the $24\times33\times24$ grid, the multiplier gives, by~\eqref{eq:envelope},
\begin{equation}
  \frac{\mathrm d\ln\EMS}{\mathrm d\ln Re}=-3.36\qquad\text{at }Re=400,
  \label{eq:pcfsens}
\end{equation}
so that the threshold amplitude varies locally like $Re^{-1.68}$. Two independent checks agree with this value
to within $2\times10^{-5}$ (appendix~\ref{app:pcfsens}). The first one uses minimal seeds recomputed at $Re=398$ and
$402$. The second one, based on~\eqref{eq:frozen}, uses neither the landing condition nor EQ7. It locates the edge
at these two Reynolds numbers along the fixed direction of the seed, by bisection between direct decay and
turbulent episodes. For comparison,
\citet{duguet2013} found a threshold energy scaling like $Re^{-2.7}$ for
$750\le Re\le3000$ in a domain $4\pi\times2\times2\pi$. The value~\eqref{eq:pcfsens} is a
local exponent, in a smaller domain at a lower Reynolds number.

\section{Limitations and extensions}
\label{sec:discussion}

\paragraph{\textit{Local minima.}}
Like every optimization-based calculation of the minimal seed, the descent
converges to a local minimum of the energy on the stable manifold, which depends on the initial
direction. The global minimum has to be found by trying several of them. Different local minima can
have different origins. For instance, trajectories of low energy can reach the edge state after different
transients or, if it is a periodic orbit, at different phases. A manifold that folds back on itself, as in
plane Couette flow (\S\,\ref{sec:pcf}), can provide further ones. On the
three models, descents from $20$ initial directions for the Waleffe model and $6$ for each of the two
others always lead to the same seed. In plane Couette flow, two descents ended on further sheets and had to be restarted
(appendix~\ref{app:pcfdirs}). When we follow the minimal seed in a parameter, two families of
local minima can exchange the role of the global one. $\EMS$ is the lower of two
smooth functions of the parameter, and has a corner where they cross. If $\EMS$ is maximized over parameters, for instance over
the gains of a feedback law, the optimum may lie at such a corner, where
$\EMS$ is not differentiable. The sensitivities of both families are then needed,
as in nonsmooth optimization.

\paragraph{\textit{Chaotic edge states.}}
We have assumed that the edge state is an equilibrium, a travelling wave, a periodic orbit or a
relative periodic orbit. It can also be chaotic, as in pipe flow~\citep{schneider2007,duguet2008}. Like every
edge state, it then has a single unstable direction transverse to the edge. However, neighbouring
trajectories also separate from one another within the edge. The edge state is then a chaotic saddle, and the minimal
seed is the closest point of its stable set, i.e.\ of the set of all initial conditions whose trajectories
approach the saddle. Unstable periodic orbits are dense in such a saddle~\citep{lai2011}. The stable
manifold of each orbit belongs to the stable set, and together these manifolds come arbitrarily close to
every point of it. In shear flows, such orbits are
computed by Newton--Krylov methods from close returns of the chaotic
dynamics~\citep{kawahara2012}. Our formulation could be applied to one of these orbits. Since the orbit
is also unstable within the edge, one landing condition is needed for each of its unstable
directions, with its own multiplier and its own adjoint sweep. The result is the closest point of
the stable manifold of this orbit, which only gives an upper bound on $\EMS$. This is
only practical for orbits with few unstable directions, and we have not tested it.

\paragraph{\textit{Minimal seed for relaminarization.}}
The laminar state and the energy norm only enter the optimality conditions through
$E(\q_0)$. The same method therefore computes the point of the edge closest to a given
turbulent state, i.e.\ the smallest perturbation, in any norm, that brings this state onto the edge.
\citet{arxiv2508} call it the minimal seed for relaminarization and compute it in
the energy norm. In our formulation, the multiplier would also give the sensitivity of its energy to the parameters. If
the energy is replaced by the action of a noise along a path, the same landing condition could
constrain the end of the minimum-action paths of noise-driven
transitions~\citep{lecoanet2018} to the stable manifold. We leave both to future work.

\section{Conclusions}
\label{sec:conclusions}

We have formulated the minimal seed of a subcritical flow as the solution of
a smooth constrained problem. It is the point of the stable manifold of the edge
state (an equilibrium, a travelling wave or a periodic orbit) closest to the
laminar state. A landing condition on the
unstable component of the trajectory at a finite horizon imposes that the seed lies on this manifold.

We solve this problem by a projected gradient descent, which restores the landing
condition at every iteration (table~\ref{tab:algo}). The gradient costs one forward and one adjoint
integration, as in the classical approach, but with another terminal
condition, and quasi-Newton steps make the convergence superlinear. The main difficulty is that we
integrate forward in time along a manifold that repels the trajectories. The
landing function therefore measures the offset from the manifold only in a band around it, whose
width shrinks exponentially with the horizon. This has two consequences. First, every
direct--adjoint loop must start on the approximate
stable manifold. The restoration ensures this. It uses bisection only
to reach the band, and Newton's method then locates the manifold to round-off. Second, the horizon must lie in a
window. It must be long enough for the trajectory from the seed to reach the
neighbourhood of the edge state, after which the error of the landing
condition decays like $\mathrm e^{(2\lambda_1-\lambda_u)T}$, faster than the
bias of the classical threshold. It must also be short enough for the band to remain
wider than the spacing of floating-point numbers.

On the three models, we obtain the minimal-seed energy of the discretized problem
to ten to thirteen digits, with $15$ to $150$ times fewer time
integrations than the classical approach needs for three to six digits. Most importantly,
the minimal-seed energy becomes a differentiable function of the
parameters, and the multiplier of the landing condition gives its gradient. This gradient agrees
with finite differences of recomputed seeds in the three models, whose edge states are an equilibrium, a
periodic orbit and a travelling wave, and in plane Couette flow, where $\EMS$
varies locally like $Re^{-3.36}$. Hence, scaling exponents and
sensitivities to the domain size or to every coefficient of a model
follow from one computation instead of repeated searches, and
gradient-based methods can optimize the threshold itself over parameters.
Finally, plane Couette flow shows that the edge state found by edge tracking does not necessarily
determine the lowest point of the edge. The trajectory from the seed that we find there approaches EQ7, an equilibrium of lower
energy that is an edge state only within a symmetry subspace of the flow.

\begin{bmhead}[Supplementary material.]
The supplementary material (ancillary file \texttt{supplement.pdf}) extends the second-order landing condition to periodic
orbits and travelling waves (\S\,S1), compares the steps of the descent with
simpler ones (\S\,S2), and gives further checks of the sensitivities (\S\,S3)
and results on the edge of plane Couette flow (\S\,S4).
\end{bmhead}

\begin{bmhead}[Acknowledgements.]
A substantial part of this work, from the development of the method and of the
software to the computations, the figures and the drafting of the manuscript,
was carried out between July and December 2026 using successive versions of
Claude (up to Opus 5.6 and Fable 5.2), a family of artificial-intelligence
models developed by Anthropic and available at \url{https://claude.ai}, under
the direction of the authors, who checked the results and take full
responsibility for the content of the paper.
\end{bmhead}

\begin{bmhead}[Funding.]
This research was funded in part by ONERA (C.L.) and in part by the Swiss
National Science Foundation (SNSF) under grant number 10002977 (J.K.). For the purpose of open
access, a CC BY public copyright licence (CC BY 4.0,
\url{https://creativecommons.org/licenses/by/4.0/}) has been applied by the
authors to the present document and will be applied to all subsequent versions up
to the Author Accepted Manuscript arising from this submission, in accordance
with the open-access conditions of the SNSF grant.
\end{bmhead}

\begin{bmhead}[Declaration of interests.]
The authors report no conflict of interest.
\end{bmhead}

\begin{bmhead}[Data availability statement.]
The data that support the findings of this study, and the code that produces
them (appendix~\ref{app:software}), will be made openly available in a public
repository when the paper is published, the data under a
Creative Commons Attribution (CC BY 4.0) licence and the code under an
open-source licence.
\end{bmhead}

\begin{appen}
\renewcommand{\theHsection}{appendix.\Alph{section}}
\renewcommand{\theHsubsection}{\theHsection.\arabic{subsection}}
\renewcommand{\theHequation}{\theHsection.\arabic{equation}}
\section{Generalization to travelling waves, periodic orbits and relative periodic orbits}
\label{sec:extension}

We give the details of the generalization outlined in \S\,\ref{sec:othertypes}.
Let $\Gamma$ be an edge object, i.e.\ an invariant set lying in the edge that has
a single unstable direction. If the direction is single only within an invariant
subspace, such as a symmetry subspace, the computation has to be restricted to
that subspace, as in \S\,\ref{sec:pcf}. Besides fixed points, we consider
{\renewcommand{\theenumi}{\roman{enumi}}\renewcommand{\labelenumi}{(\theenumi)\enspace}%
\begin{enumerate}[(iii)\enspace]
\item a travelling wave $\q_e(x-ct)$ of a system invariant under
  translations, i.e.\ a fixed point in the frame moving with the wave. Its
  translates $\{\mathcal T_{\theta}\q_e\}$ form a curve of fixed points of the
  comoving system (or a torus, with two homogeneous directions), called its group
  orbit;
\item a periodic orbit $\q_\Gamma(t)=\q_\Gamma(t+T_\Gamma)$;
\item a relative periodic orbit $\q_\Gamma(t+T_\Gamma)=\mathcal
  T_{\sigma}\q_\Gamma(t)$, which is periodic in a frame that is translated by
  $\sigma$ over each period. Its translates form a torus of dimension one plus the
  number of homogeneous directions.
\end{enumerate}}
We parametrize $\Gamma$ by phases $\thetav\in[0,2\pi)^{n_\theta}$, which are
translations in case~(i), $2\pi t/T_\Gamma$ in case~(ii) and both in case~(iii).
We write $\bm a(\thetav)$ for the point of $\Gamma$ with phase $\thetav$ and $\bm
t_i(\thetav)=\partial\bm a/\partial\theta_i$ for its tangents. At every point of
$\Gamma$, the linearized dynamics has a single unstable direction, with vector
$\bm v(\thetav)$ and adjoint vector $\bm w(\thetav)$, normalized by $\langle\bm
w,\bm v\rangle=1$. For a periodic orbit, these are the unstable Floquet vectors,
transported along the orbit. For a travelling wave, they are the unstable
eigenvectors of the comoving Jacobian, translated with the wave. For a relative
periodic orbit, they are the Floquet vectors in the comoving frame, also
translated. The adjoint vector is orthogonal to the tangent space of
$W^s(\Gamma)$ along $\Gamma$, which is spanned by the stable directions and the
tangents $\bm t_i$ (figure~\ref{fig:schematic_po}).

\begin{figure}[tb]
  \centering
  \includegraphics[width=0.76\textwidth]{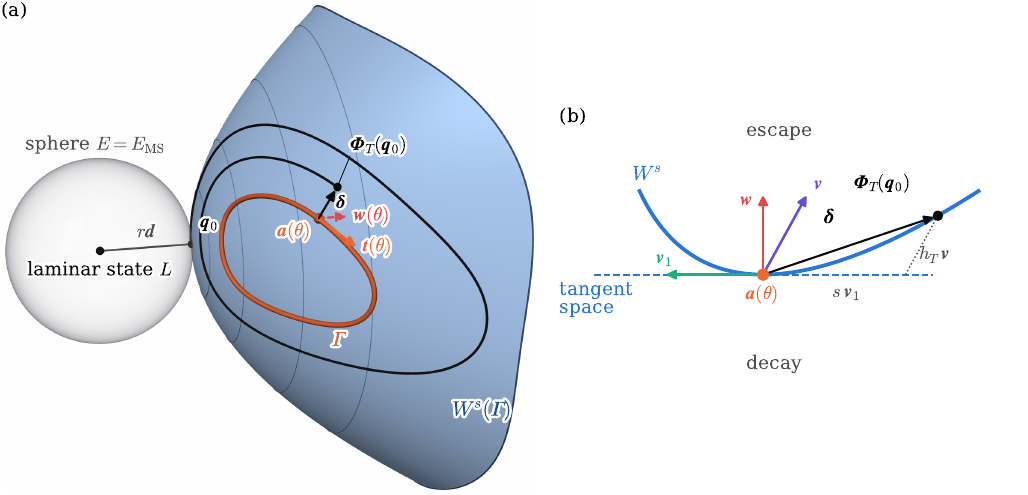}
  \caption{Geometry for an edge state $\Gamma$ that is a periodic orbit
    (one phase, $n_\theta=1$), sketched in three dimensions. (a)~The sphere $E=\EMS$
    (transparent) touches the stable manifold $W^s(\Gamma)$ (blue) at the
    minimal seed $\q_0$, its point closest to the laminar state $L$ (thin
    lines: level sets of $E$ on $W^s(\Gamma)$). The trajectory from $\q_0$
    stays in $W^s(\Gamma)$ and spirals onto $\Gamma$. At the horizon $T$,
    $\bm a(\theta)$ is the point of $\Gamma$ closest to $\Fl_T(\q_0)$, so that
    the deviation $\dv=\Fl_T(\q_0)-\bm a(\theta)$ is orthogonal to the tangent
    $\bm t(\theta)$ (gauge condition $\phi=0$). The landing condition
    $h_T=\langle\bm w,\dv\rangle=0$ removes its component along the escape
    direction ($\bm w(\theta)$ is dashed because it points behind
    $W^s(\Gamma)$). (b)~Cross-section through $\bm a(\theta)$, transverse to
    $\Gamma$ (the tangent $\bm t$ is normal to the page), spanned by the
    unstable Floquet vector $\bm v$ and the slowest stable one $\bm v_1$, as
    in figure~\ref{fig:schematic}(b). The adjoint vector $\bm w$ is orthogonal
    to $\bm v_1$, and $h_T$ is the coordinate of $\dv$ along $\bm v$ (dotted),
    of second order for a point of $W^s(\Gamma)$. The curvature is exaggerated,
    since $h_T$ is too small to be seen at the scale of (a).}
  \label{fig:schematic_po}
\end{figure}

With the deviation $\dv=\Fl_T(\q_0)-\bm a(\thetav)$, the landing condition becomes
\begin{align}
  h_T(\q_0,\thetav)&=\bigl\langle\bm w(\thetav),\,\Fl_T(\q_0)-\bm a(\thetav)\bigr\rangle=0,
  \label{eq:hgen}\\
  \phi_i(\q_0,\thetav)&=\bigl\langle\bm t_i(\thetav),\,\Fl_T(\q_0)-\bm a(\thetav)\bigr\rangle=0,
  \quad 1\le i\le n_\theta.
  \label{eq:g}
\end{align}
The gauge conditions~\eqref{eq:g} make $\bm a(\thetav)$ the closest point of
$\Gamma$ and define $\thetav$ as a function of $\q_0$. We collect them in the
vector $\bm\phi=(\phi_1,\ldots,\phi_{n_\theta})$ and introduce a vector
$\bm\eta\in\mathbb R^{n_\theta}$ of multipliers. The Lagrangian
\begin{equation}
  \mathcal L(\q_0,\thetav,\nu,\bm\eta)=E(\q_0)-\nu\,h_T(\q_0,\thetav)-\bm\eta^{\top}\bm\phi(\q_0,\thetav)
  \label{eq:laggen}
\end{equation}
has the stationarity conditions
\begin{equation}
  \q_0=\mathrm D\Fl_T(\q_0)^{\dagger}\Bigl[\nu\,\bm w(\thetav)+\textstyle\sum_i\eta_i\,\bm t_i(\thetav)\Bigr],
  \quad
  \nu\,\partial_{\thetav}h_T+\bigl(\partial_{\thetav}\bm\phi\bigr)^{\!\top}\bm\eta=\bm 0,
  \quad h_T=0,\quad \bm\phi=\bm 0 .
  \label{eq:kktrest}
\end{equation}
These are $n+1+2n_\theta$ equations for as many unknowns
$(\q_0,\thetav,\nu,\bm\eta)$. The derivatives of the constraints with respect to the phases are
$\partial_{\theta_j}h_T=\langle\partial_{\theta_j}\bm w,\dv\rangle-\langle\bm w,\bm
t_j\rangle$ and $\partial_{\theta_j}\phi_i=\langle\partial_{\theta_j}\bm
t_i,\dv\rangle-\langle\bm t_i,\bm t_j\rangle$. Since $\bm w$ is orthogonal to
the tangents of $\Gamma$, the first one is of order $\|\dv\|$. The second one is
minus the invertible Gram matrix of the tangents, to within $O(\|\dv\|)$. The
second condition then gives $\bm\eta=-\nu(\partial_{\thetav}\bm
\phi)^{-\top}\partial_{\thetav}h_T=O(\nu\|\dv\|)$. Hence, the tangential correction in the
first condition vanishes with the terminal deviation. Nevertheless, we keep $\bm\eta$, so
that~\eqref{eq:kktrest} are the exact first-order conditions of the discrete
problem and Newton's method converges quadratically.

Eliminating the phases brings the problem back to the form of
\S\,\ref{sec:kkt}. With the phases $\thetav(\q_0)$ that satisfy the gauge
conditions, $H_T(\q_0)=h_T(\q_0,\thetav(\q_0))$ is a landing function of the
initial condition alone. Differentiating $\bm\phi(\q_0,\thetav(\q_0))=\bm 0$ gives
$\partial\thetav/\partial\q_0=-(\partial_{\thetav}\bm\phi)^{-1}\partial_{\q_0}\bm\phi$.
Since $\partial_{\q_0}h_T=\mathrm D\Fl_T^{\dagger}\bm w$ and
$\partial_{\q_0}\phi_i=\mathrm D\Fl_T^{\dagger}\bm t_i$, we obtain
\begin{equation}
  \nabla H_T=\mathrm D\Fl_T^{\dagger}\Bigl[\bm w-\textstyle\sum_i\chi_i\bm t_i\Bigr],
  \qquad
  \bm\chi=(\partial_{\thetav}\bm\phi)^{-\top}\partial_{\thetav}h_T ,
  \label{eq:gradH}
\end{equation}
which replaces $\nabla h_T$ in the optimality conditions~\eqref{eq:kktq}, with
$\bm\eta=-\nu\bm\chi$ at convergence. The sensitivity~\eqref{eq:dEMS} becomes
$\mathrm d\EMS/\mathrm d\bm\gamma=-\nu\,\partial_{\bm\gamma}h_T-\bm\eta^{\top}\partial_{\bm\gamma}\bm\phi$
at fixed $\q_0$ and $\thetav$, which is $-\nu\,\partial_{\bm\gamma}H_T$ at
fixed $\q_0$. Similarly, the frozen-direction relation~\eqref{eq:frozen} holds
with $H_T$ in place of $h_T$. Therefore, the algorithm of \S\,\ref{sec:algorithm}
applies to every edge object.

\section{Implementation}
\label{app:implementation}

\subsection{Sweeps}
\label{app:sweeps}

The method uses four kinds of time
integration over $[0,T]$, which we call \emph{sweeps}. A forward sweep
integrates the nonlinear equations from $\q_0$. A tangent sweep integrates the
linearized equations forward along the stored forward trajectory, and returns
$\mathrm D\Fl_T(\q_0)\,\bm x$ for a given $\bm x$. An adjoint sweep integrates
the adjoint equations backward from $t=T$ to $t=0$, and returns $\mathrm
D\Fl_T(\q_0)^{\dagger}\bm y$ for a given terminal datum $\bm y$. A second-order
adjoint sweep returns $(\mathrm D^2\Fl_T(\q_0)[\bm x,\cdot\,])^{\dagger}\bm y$, the
product of the Hessian of the scalar $\langle\bm y,\Fl_T(\q_0)\rangle$ with
$\bm x$. We obtain the last three by automatic differentiation of the time stepper
(\S\,\ref{sec:dal}), in forward-over-reverse mode for the second-order adjoint. The forward
trajectory is stored at checkpoints and recomputed between them, so that the
memory needed grows like the square root of the number of time steps.

\paragraph{\textit{The flow-map term of the sensitivity.}}
This term of~\eqref{eq:envelope} is the
derivative $\langle\bm w,\partial_{\bm\gamma}\Fl_T(\q_0)\rangle$ of the landing
function at fixed initial condition. It can be obtained in three ways. First, we can
differentiate the time stepper $\q_{k+1}=\Fl_{\Delta t}(\q_k;\bm\gamma)$
with respect to $\bm\gamma$ as well as to the state. The integral
in~\eqref{eq:envelope} is then
$\sum_k\langle\bm p_{k+1},\partial_{\bm\gamma}\Fl_{\Delta t}(\q_k;\bm\gamma)\rangle$, where the
derivative of each time step is taken at fixed $\q_k$. The backward pass that gives $\bm p(0)$ also
returns this sum, for all the parameters at once. In the Barkley model, one backward
sweep thus gives the derivatives with respect to the eight coefficients
(\S\,\ref{sec:barkley}). Second, with few parameters, the
same derivative of the time stepper can be propagated forward, with one
tangent sweep per parameter that gives $\partial_{\bm\gamma}\Fl_T(\q_0)$. Third, we can use
central differences of $h_T(\q_0;\bm\gamma)$ in each parameter at fixed $\q_0$,
with $\q_e$ and $\bm w$ recomputed for the perturbed parameters. They cost two
forward sweeps per parameter and need no derivative of the code. However, their step is constrained. By~\eqref{eq:frozen}, a change
$\delta\gamma$ of a
parameter displaces the crossing radius by $\partial_\gamma r_T\,\delta\gamma$,
and the perturbed trajectories must stay well inside the band, whose width
shrinks exponentially with the horizon. We only use them for the Reynolds number
in plane Couette flow (\S\,\ref{sec:pcf}), and elsewhere as a check of
the backward sweep. On the Waleffe model, with a relative step of $10^{-6}$,
their error grows from $3\times10^{-7}$ at $T=400$ to $2\times10^{-3}$ at
$T=700$. On the MFE model at $T=800$, it is $2\times10^{-7}$ with a relative
step of $10^{-7}$ and $0.2\%$ with $10^{-5}$. In the Barkley
model at $T=100$, the band is only $4\times10^{-8}\,r_{\rm MS}$ wide, and they are impractical. For the coefficient $r$, the error is $23\%$ with a relative
step of $10^{-7}$ and $2\%$ with $10^{-8}$, and the smallest error over the
steps tested, $4\times10^{-6}$, is reached with $10^{-10}$.

\subsection{The Newton iteration}
\label{app:newton}

Newton's method on the optimality conditions~\eqref{eq:kktq}
(\S\,\ref{sec:newton}) solves at each step
\begin{equation}
  \begin{pmatrix}\mathsfbi I-\nu\nabla^2h_T & -\nabla h_T\\ -\nabla h_T^{\dagger} & 0\end{pmatrix}
  \begin{pmatrix}\delta\q_0\\ \delta\nu\end{pmatrix}
  =-\begin{pmatrix}\q_0-\nu\nabla h_T\\ -h_T\end{pmatrix}.
  \label{eq:newton}
\end{equation}
The matrix is the Hessian of the Lagrangian~\eqref{eq:lagred}, which is self-adjoint and
indefinite. At an iterate of the descent, we have $h_T=0$ and $\nu=\nu_g$. The second row
then makes $\delta\q_0$ tangent to $W^s_T$, and projecting the first row onto the tangent
hyperplane yields
\begin{equation}
  \mathsfbi H\,\delta\q_0=-\bm g,\qquad
  \mathsfbi H=\mathsfbi P\bigl(\mathsfbi I-\nu_g\nabla^2h_T\bigr)\mathsfbi P,
  \label{eq:Hproj}
\end{equation}
where $\mathsfbi P$ is the orthogonal projection onto this hyperplane. The matrix $\mathsfbi
H$ is the Hessian of the energy along $W^s_T$. The identity is the curvature of the energy
itself, and $-\nu_g\nabla^2h_T$ accounts for the curvature of the manifold. The tangent part
of Newton's step is thus the quasi-Newton step of \S\,\ref{sec:descent} with the exact matrix.

The Hessian is the derivative of the gradient $\nabla h_T(\q_0)=\bm p(0)$, i.e.\
\begin{equation}
  \nabla^2h_T(\q_0)\,\bm x=\frac{\mathrm d}{\mathrm d\varepsilon}\bigg|_{\varepsilon=0}
  \nabla h_T(\q_0+\varepsilon\bm x)=\delta\bm p(0) .
\end{equation}
The change $\delta\bm p$ of the adjoint field follows from
differentiating~\eqref{eq:adjoint},
\begin{equation}
  \begin{gathered}
    \delta\dot\q=\J(t)\,\delta\q,\qquad \delta\q(0)=\bm x,\\
    -\delta\dot{\bm p}=\J(t)^{\dagger}\delta\bm p
    +\bigl(\mathrm D^2\f(\q(t))[\delta\q(t),\cdot\,]\bigr)^{\dagger}\bm p,\qquad
    \delta\bm p(T)=\bm 0 .
  \end{gathered}
  \label{eq:soa}
\end{equation}
The second equation is the \emph{second-order adjoint} equation of variational data
assimilation~\citep{ledimet2002}. Automatic differentiation in forward-over-reverse mode
gives its discrete counterpart, which is exact for the discrete flow map.

For an edge object with phases, Newton's method acts on all the unknowns
of~\eqref{eq:kktrest}. The adjoint starts from $\bm y=\nu\bm
w(\thetav)+\sum_i\eta_i\bm t_i(\thetav)$. In a direction $(\bm
x,\delta\thetav,\delta\nu,\delta\bm\eta)$, the second-order adjoint starts from
the change of this datum,
$\delta\bm p(T)=\delta\nu\,\bm w+\sum_i\delta\eta_i\,\bm t_i
+\sum_j\delta\theta_j\,\partial_{\theta_j}\bm y$, and the rest of~\eqref{eq:soa}
is unchanged. The rows of the phases and of the multipliers only need the
terminal value $\delta\q(T)$ of the tangent solution and derivatives of the
terminal data.

For the low-dimensional models, we form the matrix of~\eqref{eq:newton}
column by column, with one product per column, and solve for the Newton step
directly. For partial differential equations, we use MINRES~\citep{paige1975}, a
Krylov method for symmetric indefinite systems, which needs a few tens of products per Newton step.
The trajectory is eliminated through the flow map, so that the size of the system does not
depend on the number of time steps. In contrast, variational methods for
connecting orbits~\citep{ashtari2023} take the whole space--time trajectory as
unknown.

\subsection{Quasi-Newton steps and the bound on the step}
\label{app:qn}

\paragraph{\textit{The curvature factors.}}
Near the seed, let $y_i$ be coordinates along the principal directions of
curvature of $W^s_T$, which are orthogonal to the seed. The energy along
$W^s_T$ is
\begin{equation}
  E=\EMS+\tfrac12\textstyle\sum_i\Lambda_i\,y_i^2+O(|\bm y|^3),\qquad
  \Lambda_i=1-r_{\rm MS}\,\kappa_i,
  \label{eq:mu}
\end{equation}
where the principal curvatures $\kappa_i$ are counted positive when $W^s_T$
bends towards the laminar state. Indeed, along the principal direction $i$, the point of the tangent hyperplane at the distance $y_i$ from the seed has the squared radius
$r_{\rm MS}^2+y_i^2$. The manifold departs from the tangent hyperplane by
$\tfrac12\kappa_iy_i^2$, which lowers the squared radius by $\kappa_ir_{\rm MS}y_i^2$. Half of the
squared radius is then the energy~\eqref{eq:mu}. The $\Lambda_i$ are the eigenvalues of the
matrix $\mathsfbi H$ of~\eqref{eq:Hproj} at the seed. At a minimum, the
sphere $E=\EMS$ touches $W^s_T$ from inside, and $\Lambda_i\ge0$. A flat manifold gives
$\Lambda_i=1$, and the sphere itself $\Lambda_i=0$.

The planar model~\eqref{eq:planar} illustrates this with a single coordinate, the ordinate $y$ of
figure~\ref{fig:landing}. The parabola $W^s(\q_e)$
bends away from $L$, with $\kappa=-1$ and $r_{\rm MS}=2$. Hence, $\Lambda=3$, and
the energy along $W^s(\q_e)$ is $\EMS+\tfrac32y^2$ to
second order (figure~\ref{fig:landing}b).

Near the seed, the step $-\alpha\bm g$ multiplies each $y_i$ by $1-\alpha\Lambda_i$, and the
restoration only changes it at third order. On the planar model, $\alpha=1$
multiplies the error by $-2$ and $\alpha=0.3$ by $0.1$
(figure~\ref{fig:step}b), and $\alpha=1/\Lambda$ lands on the seed.

\paragraph{\textit{L-BFGS.}}
L-BFGS builds the matrix $\mathsfbi B$ of the quasi-Newton step (\S\,\ref{sec:descent})
from the successive steps $\bm s_k$ and changes $\bm z_k=\bm
g_{k+1}-\bm g_k$ of the projected gradient, by imposing $\mathsfbi B\bm z_k=\bm
s_k$. We take every product in the energy scalar product and store $20$
pairs. Since successive iterates have different tangent hyperplanes, we project the pairs
onto the hyperplane of the iterate at which they are formed, and
the step onto the current one.

These projections do not discard the curvature of
$W^s_T$. It enters $\mathsfbi H$ through $-\nu_g\nabla^2h_T$, and the pairs carry it, since the
tangent part of $\bm z_k$ is
$\mathsfbi H\bm s_k$ to first order, whereas its normal part vanishes at the seed.
However, no matrix acting on $\bm g$ can produce the departure of $W^s_T$ from
the tangent hyperplane, which is quadratic in the step. It is left to the restoration.

The initial matrix is $\beta\mathsfbi I$, with $\beta=\langle\bm s_k,\bm
z_k\rangle/\langle\bm z_k,\bm z_k\rangle$ from the last pair, and $\beta=1$
before any pair, so that the first step aims at $\bm F$. We do not store a pair with
$\langle\bm s_k,\bm z_k\rangle\le0$. If the step is not a
descent direction, we discard the stored pairs and take the step $-\bm g$.
Compared with the plain step $-\bm g$, under the same bound and line search, L-BFGS needs
$1.4$ to $2.4$ times fewer forward sweeps (supplementary material, \S\,S2).

\paragraph{\textit{The bound on the step.}}
The stepped point departs from $W^s_T$ by about $\frac12|\kappa|\,\|\bm s\|^2$
along its normal, where $\kappa$ is the curvature of $W^s_T$ in the direction of
the step. To keep it inside the band, we would have to bound the step by the
square root of the width of the band, which shrinks exponentially with the horizon. We
accept instead that a few restorations start with a bisection, whose cost only grows
linearly with the horizon. The bisection first brackets the crossing by moving away from
the starting point, by relative distances that double from $10^{-3}$, until one trajectory
decays and another escapes. On the Waleffe and Barkley models, it takes $31$ to $39$ forward
sweeps on the initial ray and $12$ to $26$ after a few of the first steps.

The bound is $\Delta=0.2\,\|\q_0\|$ at first. We double it, up to
$0.8\,\|\q_0\|$, after an accepted step that reached it, and halve it after a
rejected one.

\subsection{Edge states and their adjoint vectors}
\label{sec:terminal}

The method needs the edge object and its unstable adjoint direction. We converge a fixed
point or a travelling wave from the state delivered by edge tracking, by Newton's method on the steady
(comoving) equations or, for a large system, on the time-$\tau$ map with GMRES.
We converge a periodic orbit by
multiple shooting~\citep{keller1968,sanchez2010}. The period is divided into
segments, and Newton's method solves for
their initial states, the period and a phase condition such that the end of each segment
matches the start of the next. Short segments keep the growth of errors along
the unstable direction moderate, unlike a single integration over the whole
period. The tangent and adjoint equations transport the unstable Floquet vectors along the orbit,
$\bm v(t)=\mathrm e^{-\lambda_u t}\mathrm
D\Fl_t\bm v(0)$ and $\bm w(t)=\mathrm e^{\lambda_u t}(\mathrm
D\Fl_t^{\dagger})^{-1}\bm w(0)$, which preserves $\langle\bm w,\bm v\rangle=1$.
We interpolate samples of $\bm a(\thetav)$ and $\bm w(\thetav)$ on a uniform grid of phases
trigonometrically, which gives exact tangents. We compute the orbit with the same time stepper as the seed trajectory. The
orbit, its period and its Floquet vectors are then exact for the discrete flow
map that defines the landing condition. For a travelling wave, $\bm
a(\thetav)$ and $\bm w(\thetav)$ are the translates of $\q_e$ and $\bm w$,
which we apply exactly by Fourier phase factors. We find the closest phase $\thetav$ for a
given terminal state on a coarse grid and refine it by Newton's method
on~\eqref{eq:g}. In every example, the neighbourhood of the edge state used by
the restoration and the acceptance test of \S\,\ref{sec:close} is $\|\dv\|<\rho=0.3\,\|\bm
a(\thetav)\|$, relative to the norm of the edge object at the
terminal phase.

\subsection{Software and discretizations}
\label{app:software}

All computations use one Python library built on
JAX~\citep{jax2018} in double precision. The flow map of each model is a
loop over its time stepper, written with the loop primitive \texttt{lax.scan} of JAX.
The whole integration is thus compiled into a single
function that can be differentiated. This function can be split into checkpointed
blocks, so that the adjoint sweep stores $O(\sqrt{n_t})$ states. The functions
$h_T$, $\bm\phi$ and $\mathcal L$ are written once for all models. Automatic differentiation returns Euclidean transposes,
$\mathsfbi A^{\top}=\M\mathsfbi A^{\dagger}\M^{-1}$ in the notation of
\S\,\ref{sec:method}. The library therefore stores $\M\bm w$ rather than $\bm w$, so that $h_T$ is a
plain dot product. It also
solves~\eqref{eq:kktq} multiplied by $\M$, whose Jacobian is symmetric in the
Euclidean sense, which leaves the iterates of Newton's method unchanged. The gauge
condition~\eqref{eq:g} is implemented with the Euclidean dot product. This is
immaterial, since any condition transverse to $\Gamma$ fixes the phase without
changing the seed. The code that will be made available with the paper contains the library, the
model implementations and the scripts that produce every number and figure. The data contain the
edge states, the seeds, the edge-tracking snapshots and the scans of the peak dissipation of plane
Couette flow.

\paragraph{\textit{Waleffe and MFE models.}} We use the classical fourth-order Runge--Kutta scheme
with $\Delta t=0.25$ (Waleffe) and $\Delta t=0.1$ (MFE). The minimal-seed energy
is that of the discrete flow map. With $\Delta t=0.5$, that of the Waleffe
model at $R=300$ changes by $1.7\times10^{-9}$ in relative value. We compute edge fixed points by
Newton's method on the vector field, and the MFE edge orbit by multiple shooting with eight
segments and a phase condition. Its Floquet data come from the monodromy
matrix, and the variational equations integrated with the orbit transport the adjoint Floquet
vector over one period. Of $400$ random initial conditions of norm $0.2$
that we integrated in the MFE model at $Re=345$, $114$ were still turbulent at $t=2\times10^5$, a
number that no longer changed after $t=2\times10^4$.

\paragraph{\textit{Barkley model.}} We use a Fourier pseudo-spectral discretization on a
periodic domain of length $L=100$ with $N=256$ points. Products are dealiased by
the $2/3$ rule, i.e.\ the aliased modes are removed at every step. The time scheme is an
integrating-factor fourth-order Runge--Kutta scheme with $\Delta t=0.05$, in which the diffusion of
$q$ is integrated exactly. We compute the travelling wave by
Newton's method on $\f(\q)+c\,\partial_x\q=\bm 0$ with a phase condition, and its
unstable adjoint eigenvector from the eigen-decomposition of the comoving
Jacobian. The speed and the unstable eigenvalue of the decay
edge agree to eight digits for $N=256$, $384$ and $512$.

\paragraph{\textit{Plane Couette flow.}} We wrote our own solver in JAX, so
that it can be differentiated automatically, rather than use an existing code
such as Channelflow (\texttt{https://www.channelflow.org}), with which
\citet{gibson2008,gibson2009} computed the equilibria that we compare with. It
uses the wall-normal velocity and vorticity formulation of \citet{kim1987}, with Fourier expansions in $x,z$ ($2/3$ rule) and
Chebyshev collocation in $y$, and advances the mean flow separately. In the low-storage three-stage
scheme of \citet{spalart1991}, the
viscous terms are implicit and the advective terms, including those of the
laminar profile, explicit. The implicit operators of every Fourier mode and
substep are inverted once and applied as dense matrices. The state vector
contains the interior values of $\hat v$ (the two values next to each wall
being fixed by $\partial_y\hat v=0$), of $\hat\eta$ and of the mean flow, for
the independent Fourier modes. It has
$13\,502$ and $26\,462$ components on the $24\times33\times24$ and
$32\times33\times32$ grids. The projection on the $S$-invariant subspace is
$\tfrac14(e+s_1+s_2+s_3)$, applied in physical space.

We validated the solver in three ways. First, the
eigenvalues of the operator linearized about the laminar profile agree with
the Orr--Sommerfeld and Squire spectra, computed independently for each
wavenumber pair, to $7\times10^{-10}$. Second, one time step commutes with the
symmetries $s_1$, $s_2$ and $s_3$ of~\eqref{eq:S} to round-off. Third, the
equilibria EQ1 and EQ7, converged with this solver, reproduce the norm and
dissipation reported by \citet{gibson2009}. We find $\|\tilde{\bm u}\|=0.2091$ and
$D=1.429$ for EQ1, as they do, and $0.0936$ and $1.2525$ for EQ7, against $0.0935$
and $1.252$. The minimal-seed computations ran on one NVIDIA
H200 GPU. When a restoration needs a bisection, we integrate $64$ radii
simultaneously, so that the crossing is found in a few rounds of parallel sweeps.

\paragraph{\textit{Direct--adjoint looping.}} For the comparison of
\S\,\ref{sec:waleffe}, we maximize $E(\Fl_T(\q_0))$ on the sphere
$E(\q_0)=E_0$ by gradient ascent with rotation on the sphere~\citep{foures2013} and
an adaptive step. We declare $E_0$ above threshold as soon as an iterate reaches the
turbulent state ($E(\Fl_T(\q_0))>0.1$), and bisect the threshold to a
relative tolerance of $10^{-6}$.

\section{The landing condition as a truncated Lyapunov--Perron equation}
\label{app:quadratic}

The landing condition can also be derived from the Lyapunov--Perron equation, an
integral equation for the trajectories on the stable manifold that is used to prove the
stable manifold theorem~\citep[\S\,2.7]{perko2001}. Let $\dv(t)=\Fl_t(\q_0)-\q_e$ be the deviation
from the edge state and let $\bm N(\dv)=\f(\q_e+\dv)-\J\dv$ be the
nonlinear part of the vector field. Since
$\J^{\dagger}\bm w=\lambda_u\bm w$, the unstable coordinate $u(t)=\langle\bm w,\dv(t)\rangle$ obeys
$\dot u=\lambda_uu+\langle\bm w,\bm N(\dv)\rangle$. We multiply this equation by the integrating factor
$\mathrm e^{-\lambda_ut}$, which absorbs the linear term,
\begin{equation}
  \frac{\mathrm d}{\mathrm dt}\bigl(\mathrm e^{-\lambda_ut}\,u\bigr)
  =\mathrm e^{-\lambda_ut}\bigl(\dot u-\lambda_uu\bigr)
  =\mathrm e^{-\lambda_ut}\,\bigl\langle\bm w,\bm N(\dv(t))\bigr\rangle .
  \label{eq:lpode}
\end{equation}
Next, we integrate from $t=0$ to the horizon $T$. Since $u(T)=h_T(\q_0)$ by definition~\eqref{eq:h}, this gives, for
any initial condition,
\begin{equation}
  \mathrm e^{-\lambda_uT}\,h_T(\q_0)=\langle\bm w,\dv(0)\rangle
  +\int_0^T\mathrm e^{-\lambda_u\tau}\,\bigl\langle\bm w,\bm N(\dv(\tau))\bigr\rangle\,\mathrm d\tau .
  \label{eq:lp}
\end{equation}
On $W^s(\q_e)$, the left-hand side tends to zero as $T\to\infty$, which yields
\begin{equation}
  \langle\bm w,\dv(0)\rangle
  +\int_0^{\infty}\mathrm e^{-\lambda_u\tau}\,\bigl\langle\bm w,\bm N(\dv(\tau))\bigr\rangle\,\mathrm d\tau=0 .
  \label{eq:lpinf}
\end{equation}
This is the unstable component of the Lyapunov--Perron equation, evaluated at
$t=0$. By~\eqref{eq:lp}, the landing condition $h_T(\q_0)=0$ is the same condition with
the integral truncated at the horizon $T$. However, the left-hand side of~\eqref{eq:lp}
tends to zero for every bounded trajectory, including those that decay or become
turbulent. Equation~\eqref{eq:lpinf} thus characterizes the stable manifold
only for trajectories that stay close to $\q_e$ at large times, which the
acceptance test of \S\,\ref{sec:horizon} verifies at the horizon $T$.

\paragraph{\textit{The error of the truncation.}}
Subtracting~\eqref{eq:lpinf} from~\eqref{eq:lp} gives, on $W^s(\q_e)$,
\begin{equation}
  h_T(\q_0)=-\int_T^{\infty}\mathrm e^{-\lambda_u(\tau-T)}\,
  \bigl\langle\bm w,\bm N(\dv(\tau))\bigr\rangle\,\mathrm d\tau .
  \label{eq:lprem}
\end{equation}
This is the value that $h_T$ takes at a point of $W^s(\q_e)$, instead of zero. The exponential factor restricts
the integral to times of order $1/\lambda_u$ after the horizon.
Since $\bm N=O(\|\dv\|^2)$ and $\dv$ decays like $\mathrm e^{\lambda_1\tau}$, we have
$h_T=O(\mathrm e^{2\lambda_1T})$ on $W^s(\q_e)$. To convert this value into a distance between $W^s(\q_e)$ and
the approximate manifold, on which $h_T$ vanishes, we divide it by the slope of $h_T$ across the
manifold. This slope measures how much an initial offset is amplified between $t=0$ and
the horizon. It grows like $\mathrm e^{\lambda_uT}$~\eqref{eq:band}, whereas~\eqref{eq:lprem} only involves
times after the horizon. The distance is thus $O(\mathrm e^{(2\lambda_1-\lambda_u)T})$, which is the error
rate~\eqref{eq:rterr}.

\paragraph{\textit{The second-order landing condition.}}
To leading order, the
trajectory on the manifold is $\dv(\tau)=\sum_is_i\,\mathrm
e^{\lambda_i(\tau-T)}\bm v_i$, where $s_i$ are the stable coordinates~\eqref{eq:us}
of the terminal deviation, and $\bm N(\dv)=\tfrac12\mathrm
D^2\f(\q_e)[\dv,\dv]$. Inserting both into~\eqref{eq:lprem} gives
$h_T(\q_0)=\tfrac12\sum_{ij}\Psi_{ij}s_is_j$ up to terms of third order, with
\begin{equation}
  \Psi_{ij}=\frac{\langle\bm w,\,\mathrm D^2\f(\q_e)[\bm v_i,\bm v_j]\rangle}{\lambda_i+\lambda_j-\lambda_u},
  \label{eq:psi}
\end{equation}
whose denominators never vanish, since $\lambda_i+\lambda_j<0<\lambda_u$ for the
real parts. The second-order landing condition
$\langle\bm w,\dv\rangle-\tfrac12\sum_{ij}\Psi_{ij}s_is_j=0$ removes this term, so that the error on the seed decays like $\mathrm
e^{(3\lambda_1-\lambda_u)T}$. In the optimality conditions and in the terminal
datum of the adjoint, $\bm w$ is replaced by $\bm w-\sum_{ij}\Psi_{ij}s_j\bm w_i$.
The coefficients cost $n_s(n_s+1)/2$ second-order directional derivatives,
obtained once. Modes faster than $\lambda_1$ are smaller at the horizon by factors
$\mathrm e^{(\lambda_i-\lambda_1)(T-T_{\min})}$, which sets $n_s$. The extension to
periodic orbits and travelling waves is given in the supplementary material, \S\,S1.

\section{The terminal-data terms of the sensitivity}
\label{app:sens}\label{app:dw}

Two terms of~\eqref{eq:envelope} come from the landing condition,
$-\langle\bm w,\partial_{\bm\gamma}\q_e\rangle$ and
$\langle\partial_{\bm\gamma}\bm w,\dv\rangle$. They are not amplified along the trajectory, and neither of them requires the
derivative of the edge state or of its adjoint vector with respect to each
parameter. We first consider a saddle point.

\paragraph{\textit{The edge-state term.}}
Differentiating $\f(\q_e;\bm\gamma)=\bm 0$ gives
$\J\,\partial_{\bm\gamma}\q_e=-\partial_{\bm\gamma}\f(\q_e;\bm\gamma)$, where
the derivative on the right is taken at fixed state. Since
$\langle\bm w,\J\bm x\rangle=\lambda_u\langle\bm w,\bm x\rangle$ for every
$\bm x$, we obtain
\begin{equation}
  \bigl\langle\bm w,\partial_{\bm\gamma}\q_e\bigr\rangle
  =-\frac{1}{\lambda_u}\bigl\langle\bm w,\partial_{\bm\gamma}\f(\q_e;\bm\gamma)\bigr\rangle ,
  \label{eq:dqedp}
\end{equation}
without solving any linear system.

\paragraph{\textit{The adjoint-vector term.}}
Differentiating the eigenvalue problem $\J^{\dagger}\bm
w=\lambda_u\bm w$ with respect to one parameter $\gamma$ gives
\begin{equation}
  (\J^{\dagger}-\lambda_u\mathsfbi I)\,\partial_{\gamma}\bm w
  =-\bigl(\mathrm d_{\gamma}\J^{\dagger}-\mathrm d_{\gamma}\lambda_u\,\mathsfbi I\bigr)\bm w,
  \qquad
  \mathrm d_{\gamma}\J=\partial_{\gamma}\J+\mathrm D^2\f(\q_e)[\partial_{\gamma}\q_e,\cdot\,].
  \label{eq:dweig}
\end{equation}
Here $\partial_\gamma\J$ is the derivative of the Jacobian at fixed state, and
the last term is the change of the Jacobian with the displacement of the edge
state. Solving~\eqref{eq:dweig} directly requires two linear systems of the
size of the state for each parameter, one for $\partial_\gamma\q_e$ and one
for $\partial_\gamma\bm w$. However, the sensitivity only contains the scalar
product of $\partial_\gamma\bm w$ with the terminal deviation. Transposing the two systems gives this
scalar for all the parameters from two systems without any parameter.

Let $\bm\xi$ be the solution of
\begin{equation}
  (\J-\lambda_u\mathsfbi I)\,\bm\xi=\dv,\qquad\langle\bm w,\bm\xi\rangle=0 .
  \label{eq:xi}
\end{equation}
The operator $\J-\lambda_u\mathsfbi I$ is singular, with null vector $\bm v$.
The first equation therefore has solutions if and only if $\langle\bm
w,\dv\rangle=0$, which is the landing condition, and the second equation selects
one of them. In practice, we solve both together, as one regular system bordered
by $\bm v$ and $\bm w$. The scalar product
of~\eqref{eq:dweig} with $\bm\xi$ then gives
\begin{equation}
  \langle\partial_\gamma\bm w,\dv\rangle
  =\bigl\langle(\J^{\dagger}-\lambda_u\mathsfbi I)\,\partial_\gamma\bm w,\,\bm\xi\bigr\rangle
  =-\bigl\langle\bm w,(\mathrm d_\gamma\J)\,\bm\xi\bigr\rangle .
  \label{eq:dwxi}
\end{equation}
The derivative of the eigenvalue drops out because $\langle\bm
w,\bm\xi\rangle=0$. The normalization of $\bm w$ does not matter either. Indeed,
\eqref{eq:dweig} defines $\partial_\gamma\bm w$ up to a multiple of $\bm w$,
whose scalar product with $\dv$ is a multiple of $h_T=0$.

We transpose the part of $\mathrm d_\gamma\J$ that comes from the displacement of the edge state
in the same way. Let $\bm c$ be the gradient of
the scalar $\langle\bm w,\mathrm D\f(\q)\,\bm\xi\rangle$ with respect to the state at $\q_e$, so that
$\langle\bm c,\bm x\rangle=\langle\bm w,\mathrm D^2\f(\q_e)[\bm
x,\bm\xi]\rangle$ for every $\bm x$, and let $\bm\zeta$ be the solution of
\begin{equation}
  \J^{\dagger}\bm\zeta=\bm c .
  \label{eq:zeta}
\end{equation}
Then $\langle\bm w,\mathrm D^2\f(\q_e)[\partial_\gamma\q_e,\bm\xi]\rangle
=\langle\J^{\dagger}\bm\zeta,\partial_\gamma\q_e\rangle
=-\langle\bm\zeta,\partial_\gamma\f(\q_e;\bm\gamma)\rangle$, and \eqref{eq:dwxi}
becomes, for all the parameters,
\begin{equation}
  \langle\partial_{\bm\gamma}\bm w,\dv\rangle
  =\bigl\langle\bm\zeta,\partial_{\bm\gamma}\f(\q_e;\bm\gamma)\bigr\rangle
  -\bigl\langle\bm w,(\partial_{\bm\gamma}\J)\,\bm\xi\bigr\rangle .
  \label{eq:dwdelta}
\end{equation}
With~\eqref{eq:dqedp}, the two terminal-data terms of~\eqref{eq:envelope} add
up to
\begin{equation}
  -\langle\bm w,\partial_{\bm\gamma}\q_e\rangle+\langle\partial_{\bm\gamma}\bm w,\dv\rangle
  =\Bigl\langle\frac{\bm w}{\lambda_u}+\bm\zeta,\,\partial_{\bm\gamma}\f(\q_e;\bm\gamma)\Bigr\rangle
  -\bigl\langle\bm w,(\partial_{\bm\gamma}\J)\,\bm\xi\bigr\rangle .
  \label{eq:terminalterms}
\end{equation}
As in the integral of~\eqref{eq:envelope}, the parameters are now only differentiated at fixed
state, in the governing equations and in their Jacobian. Whatever the number of parameters, the
cost is the two linear systems~\eqref{eq:xi} and~\eqref{eq:zeta} and one product with the
second derivative of $\f$. With automatic
differentiation, the right-hand side of~\eqref{eq:terminalterms} is the
gradient of the scalar $\langle\bm
w/\lambda_u+\bm\zeta,\f(\q_e;\bm\gamma)\rangle-\langle\bm w,\mathrm
D\f(\q_e;\bm\gamma)\,\bm\xi\rangle$ with respect to $\bm\gamma$ at fixed vectors.

The vectors $\bm w/\lambda_u+\bm\zeta$ and $\bm\xi$ are also the multipliers of the two equations
that define the edge state and its adjoint vector. If we add $\langle\bm
w/\lambda_u+\bm\zeta,\f(\q_e;\bm\gamma)\rangle-\langle\bm\xi,\J^{\dagger}\bm
w-\lambda_u\bm w\rangle$ to $\ell$~\eqref{eq:ell}, then $\ell$ is also stationary with respect to
$\q_e$, $\bm w$ and $\lambda_u$, which can be held fixed like the trajectory
in \S\,\ref{sec:senscomp}, and~\eqref{eq:terminalterms} is the partial derivative of these two terms.

The same transposition applies when the edge state and its adjoint vector are
obtained from the time-$\tau$ map (\S\,\ref{sec:terminal}), as for a large
system. With $\mu_u=\mathrm e^{\lambda_u\tau}$, the two systems are $(\mathrm
D\Fl_\tau(\q_e)-\mu_u\mathsfbi I)\bm\xi=\dv$ and $(\mathrm
D\Fl_\tau(\q_e)^{\dagger}-\mathsfbi I)\bm\zeta=\bm c$, where a second-order adjoint sweep over
$[0,\tau]$ gives $\bm c$. In~\eqref{eq:dwdelta}, the derivatives of $\f$ and
$\J$ are replaced by those of $\Fl_\tau(\q_e;\bm\gamma)$
and of $\mathrm D\Fl_\tau(\q_e;\bm\gamma)$ at fixed state. Finally,
\eqref{eq:dqedp} is replaced by $\langle\bm w,\partial_{\bm\gamma}\q_e\rangle=-\langle\bm
w,\partial_{\bm\gamma}\Fl_\tau(\q_e;\bm\gamma)\rangle/(\mu_u-1)$.

\paragraph{\textit{Check and orders of magnitude.}}
On the Waleffe model at $R=300$, we compare \eqref{eq:dqedp} and~\eqref{eq:dwdelta}
with central differences of the edge state and of its adjoint vector,
recomputed at perturbed parameters. They agree to $2\times10^{-9}$ and $3\times10^{-8}$
for the eight parameters. The forms with the vector
field and with the time-$\tau$ map agree to round-off. If we also differentiate the integral
automatically, the evaluation of~\eqref{eq:envelope} contains no finite difference in the
parameters. The sensitivities at $T=400$ then
agree to $1\times10^{-10}$ with those from recomputed minimal seeds. In the three models, the recomputed seeds used as references have one parameter changed by
$\pm0.1\%$ and $\pm0.2\%$, and the central differences of their energies are extrapolated to
zero step.
Further checks are given in the supplementary material, \S\,S3.

The share of the edge-state term in the
sensitivity decays like $\mathrm e^{-\lambda_uT}$. For the parameter
for which it is largest, it is $4\times10^{-2}$ at $T=300$, $8\times10^{-3}$
at $T=400$ and $9\times10^{-5}$ at $T=700$, and the rate measured between
$T=400$ and $700$ is $\lambda_u$ to four digits. The adjoint-vector term is
proportional to $\|\dv\|$, which decays like $\mathrm e^{\lambda_1T}$.
Its share therefore decays like $\mathrm e^{(\lambda_1-\lambda_u)T}$, and
the rate measured between $T=500$ and $700$ is indeed $0.0239$, against
$\lambda_u-\lambda_1=0.0234$. Without this term, the logarithmic
sensitivities $\mathrm d\ln\EMS/\mathrm d\ln\gamma$, which lie between $-3.8$
and $2.7$, change by at most $1\times10^{-5}$ at $T=300$, $3\times10^{-7}$ at
$T=400$ and $4\times10^{-10}$ at $T=700$. In plane Couette flow at $Re=400$, the shares
of the two terms are $2\times10^{-5}$ and $6\times10^{-8}$
(\S\,\ref{sec:pcf}).

\paragraph{\textit{Dropping the adjoint-vector term.}}
The edge-state term costs nothing, and we always keep it. The adjoint-vector term is the
only part of the sensitivity that needs more than the computation of the seed
provides. Without it, \eqref{eq:envelope} only uses the trajectory and the adjoint
field of the last direct--adjoint loop, the edge state and $\bm w$. We then need no linear
system and no second derivative and, for a periodic edge
state, we do not have to differentiate the Floquet problem. The price is a relative
error of the order of $\mathrm e^{(\lambda_1-\lambda_u)(T-T_{\min})}$ on the
sensitivity, while the seed itself is unchanged. The term should be kept in two situations. First, it decays more slowly than the error of the landing
condition~\eqref{eq:rterr}. At $T=400$, the energy of the Waleffe seed
differs from that at $T=700$ by a fraction $8\times10^{-12}$ of its value,
while the term still changes the sensitivities by $3\times10^{-7}$. It is therefore needed if the
sensitivity is wanted as accurately as the seed. Second, its
share is not small when $(\lambda_u-\lambda_1)(T-T_{\min})$ is of order one, as
for a weakly unstable edge state approached over a short horizon.

\paragraph{\textit{Travelling waves and periodic orbits.}}
For a travelling wave, $\J$ is the Jacobian in the comoving frame.
Relation~\eqref{eq:dqedp} is unchanged, since the change of the wave speed
contributes a multiple of the tangent $\partial_x\q_e$, to which $\bm w$ is
orthogonal. This tangent is a null vector of $\J$. Therefore, \eqref{eq:zeta} and
the system for $\partial_\gamma\q_e$ have to be bordered by the phase condition, with the
derivative of the wave speed as an additional unknown. For a periodic orbit,
the eigenvalue problem is the Floquet problem, and the two systems become
boundary-value problems over one period, linearized about the orbit. We have
not implemented the transposed systems for these two cases. In
\S\,\ref{sec:results}, we obtain the adjoint-vector term from central differences of the adjoint
vector, recomputed with the edge state at perturbed parameters. This costs
two computations of the edge state per parameter.

\paragraph{\textit{Edge objects with phases.}}
For an edge object with phases (appendix~\ref{sec:extension}), the integral
in~\eqref{eq:envelope} uses the adjoint field that starts from $\bm
w-\sum_i\chi_i\bm t_i$~\eqref{eq:gradH}, and $\bm a(\thetav)$ replaces $\q_e$ in the
terminal data. Moreover, the term
$-\bm\eta^{\top}\partial\bm\phi/\partial\bm\gamma$ at fixed trajectory adds the
derivatives of the tangents.

Like the adjoint-vector term, the phase
derivative $\partial_{\thetav}h_T$, the correction $\bm\chi$
in~\eqref{eq:gradH} and the multiplier $\bm\eta$ are proportional to the
terminal deviation, which decays like $\mathrm e^{\lambda_1T}$. At long horizons, they can therefore
be dropped at the price of a relative error of order
$\|\dv\|$ on the gradient or on the sensitivity, while the seed is unchanged.
This saves most for periodic and relative periodic edge states of partial
differential equations. There, the derivatives of the Floquet vector with
respect to the phase or to the parameters would require differentiating the
computation of the orbit and of its Floquet problem. We keep these terms in
\S\,\ref{sec:results}, with exact phase derivatives (appendix~\ref{sec:terminal}).

\section{Further results on plane Couette flow}
\label{app:pcfE}

\subsection{The descents with EQ1}
\label{app:pcfedge}

Our EQ1 has $\|\tilde{\bm u}\|=0.2091$ and $D=1.4293$, as in \citet{gibson2009}. Besides the
unstable eigenvalue, its leading ones are those of two neutral translation modes and of five slow stable modes, from
$-0.0020$ to $-0.0136$. In the full state space, we therefore used the second-order landing condition
(appendix~\ref{app:quadratic}), with the three slowest stable modes. None of the five slow modes is $S$-invariant.
Hence, this condition reduces to the linear one in the
$S$-invariant subspace. There, the slowest stable mode decays at the rate $0.024$, and the
error of the linear condition decays like $\mathrm e^{-(2\times0.024+0.0501)T}
\approx\mathrm e^{-0.098T}$ (\S\,\ref{sec:horizon}).

These descents used an earlier version of the algorithm, with the same gradient, which steps on the sphere of directions
$\bm d$ rather than in the tangent hyperplane of $W^s_T$, and restores the iterates along their rays. In the full state
space, the energy is $8.795\times10^{-5}$ after about $65$ iterations, and the part of the last iterate that is not
$S$-invariant is less than $0.1\%$ of its norm. In the subspace, the energy is $8.765\times10^{-5}$ after $64$ iterations,
and a second run lowers it to $8.749\times10^{-5}$, which is still $0.7\%$ above the minimal seed. Since the trajectory of figure~\ref{fig:folds}(a) points to EQ7,
we did not repeat these computations with the final algorithm.

\subsection{Convergence and validation of the minimal seed}
\label{app:pcfval}

\paragraph{\textit{Symmetry and horizon.}}
EQ7 has $\|\tilde{\bm u}\|=0.0936$ and $D=1.2525$, against $0.0935$ and $1.252$ reported by \citet{gibson2009}. Its
isotropy group is $S\times\{e,\tau_{xz}\}$, where $\tau_{xz}$ is the
shift by half a period in both $x$ and $z$. The seed is invariant under $\tau_{xz}$ as well. Indeed, a descent in the
$S\times\{e,\tau_{xz}\}$-invariant subspace and one in the $S$-invariant
subspace converge to the same energy to within $10^{-6}$, and the asymmetry of the
latter decreases steadily from $0.75\%$ to $0.11\%$ of its norm. In the smaller subspace, the slowest stable eigenvalue
of EQ7 is $-0.0236$. The terminal deviation decays at this rate, from $1.6\%$ of $\|\bm a\|$ at $T=150$ to
$0.5\%$ at $T=200$, and the error of the linear landing condition decays like $\mathrm
e^{-(2\times0.0236+0.0707)T}\approx\mathrm e^{-0.118T}$. The linear condition is therefore sufficient.

\paragraph{\textit{Convergence and cost.}}
On the $24\times33\times24$ grid, the energy is $\EMS=8.6886\times10^{-5}$. From the last iterate of the descent with
EQ1, the descent takes $12$ iterations, with $250$ forward, $36$ tangent and $14$ adjoint sweeps. The initial
restoration takes $133$ of the forward sweeps, $128$ of them in two rounds of $64$ radii integrated at once. The first
step needs a third round. Afterwards, every restoration is done by Newton's method, and an iteration takes about
$20$ to $40$~seconds.

On the $32\times33\times32$ grid, the energy is $\EMS=8.6901\times10^{-5}$. Two descents, one from the seed of the coarser
grid and one from an earlier iterate on the finer grid, agree on this energy to within $4\times10^{-9}$ in relative value. Once normalized,
the seeds of the two grids differ by $4\times10^{-4}$ in the energy norm. Figure~\ref{fig:pcfseed} and the simulations
below use the earlier iterate. It also lies on $W^s(\mathrm{EQ7})$, its energy is $1.1\times10^{-4}$ higher in relative value, and it
differs from the converged seed by about $1\%$ in norm.

\paragraph{\textit{Direct numerical simulation.}}
On the $32\times33\times32$ grid, the
trajectories from $(1+10^{-k})\,\q_0$ become turbulent at $t=72$, $104$ and $136$ for $k=2$, $3$ and $4$,
i.e.\ $32$ time units later per decade of the offset. This is $\ln10/0.0707$, the time in which
the instability of EQ7 amplifies the offset tenfold ($46$ for EQ1). The
separation between decay and transition thus takes place at EQ7. The
trajectory from $(1+10^{-4})\,\q_0$ then passes within $13\%$ of EQ1 near $t=350$ and
relaminarizes (figure~\ref{fig:pcfseed}d), as all trajectories eventually do in this domain.
The trajectory from $\q_0$ itself leaves EQ7 near $t=300$, $196$ time units after those from
$(1\pm10^{-4})\,\q_0$. At the rate $0.0707$, this delay corresponds to six decades of
amplification. The seed therefore lies about $10^{-10}$ of its norm from the edge.

\paragraph{\textit{Minimality in the full state space.}}
We tilt the direction of the seed by an angle $\psi$ towards smooth random fields without any $S$-invariant component,
and locate the edge along each ray by bisection between direct decay and turbulent episodes. Without tilt, this gives the
radius of the seed to within $10^{-9}$. For four random fields and $\tan\psi=\pm10^{-3}$ to $\pm3\times10^{-2}$, the
energy of the edge is $\EMS(1+\Lambda\tan^2\psi)$, with $\Lambda$ between $1.007$ and $1.038$ independently
of $\psi$. It thus increases quadratically in every direction tested.

\subsection{Other initial directions}
\label{app:pcfdirs}

We repeated the descent with EQ7 in the $S\times\{e,\tau_{xz}\}$-invariant subspace from eight other
directions: two at $60^\circ$ and two at $80^\circ$ from that of the seed, and four random ones.
Along the four tilted rays, the edge lies at $4$ to $36$ times the energy of the seed. The random
rays cross it much higher, at $390$ to $910\,\EMS$. For three of them, the trajectory from the
crossing comes no closer to EQ7 than $66\%$ of its norm before round-off separates it from the edge,
so that the landing condition cannot be imposed. Three of the five other descents, all from
tilted directions, lead back to the seed, with the same energy to round-off and the same direction to
within $2\times10^{-7}$~rad. The last two, from a direction at $80^\circ$ and from a random one, end
$9.8\%$ and $23\%$ above $\EMS$. However, the check of the first crossing
(\S\,\ref{sec:descent}) rejects these two points, since the edge already lies $3.4\%$ and $9.5\%$
closer to the laminar state on their rays. They belong to further sheets, whose trajectories go through a
turbulent episode before they approach EQ7, or its translation by half a period in $z$. Restarted from the first
crossings, both descents converge to the seed as accurately as the three others, up to such a translation.

\subsection{Sensitivity to the Reynolds number}
\label{app:pcfsens}

We evaluate the flow-map term of~\eqref{eq:envelope} by central differences in $Re$ at fixed
$\q_0$, with a step $\delta Re=3\times10^{-5}$ (appendix~\ref{app:sweeps}),
and the terminal-data terms by central differences of EQ7 and of its adjoint
eigenvector, recomputed at $Re\pm\delta Re$. The displacement of EQ7
contributes $2\times10^{-5}$ of the total and the change of its adjoint eigenvector
$6\times10^{-8}$. The logarithmic sensitivity is $-3.36028$. The minimal seeds recomputed at $Re=398$ and $402$, from the seed at
$Re=400$, satisfy~\eqref{eq:kktq} to $1.5\times10^{-7}$ and give $-3.36030$. Along the fixed direction of the seed,
bisection locates the edge at the same Reynolds numbers to
$2.4\times10^{-7}$ of the radius, and the two crossing energies have the
logarithmic slope $-3.36030\pm0.00005$.

\end{appen}

\bibliographystyle{jfm}
\bibliography{references}

\begin{thebibliography}{65}
\expandafter\ifx\csname natexlab\endcsname\relax\def\natexlab#1{#1}\fi
\def\au#1{#1} \def\ed#1{#1} \def\yr#1{#1}\def\at#1{#1}\def\jt#1{\textit{#1}}
  \def\bt#1{#1}\def\bvol#1{\textbf{#1}} \def\vol#1{#1} \def\pg#1{#1}
  \def\publ#1{#1}\def\arxiv#1{#1}\def\org#1{#1}\def\st#1{\textit{#1}}

\bibitem[Ashtari \& Schneider(2023)]{ashtari2023}
{\sc \au{Ashtari, O.} \& \au{Schneider, T.~M.}} \yr{2023}  \at{Jacobian-free
  variational method for computing connecting orbits in nonlinear dynamical
  systems}.  \jt{Chaos}  \bvol{33},  \pg{073134}.

\bibitem[Baggett \& Trefethen(1997)]{baggett1997}
{\sc \au{Baggett, J.~S.} \& \au{Trefethen, L.~N.}} \yr{1997}
  \at{Low-dimensional models of subcritical transition to turbulence}.
  \jt{Phys. Fluids}  \bvol{9},  \pg{1043--1053}.

\bibitem[Barkley(2011)]{barkley2011}
{\sc \au{Barkley, D.}} \yr{2011}  \at{Simplifying the complexity of pipe flow}.
   \jt{Phys. Rev. E}  \bvol{84},  \pg{016309}.

\bibitem[Barkley(2016)]{barkley2016}
{\sc \au{Barkley, D.}} \yr{2016}  \at{Theoretical perspective on the route to
  turbulence in a pipe}.  \jt{J. Fluid Mech.}  \bvol{803},  \pg{P1}.

\bibitem[Beyn(1990)]{beyn1990}
{\sc \au{Beyn, W.-J.}} \yr{1990}  \at{The numerical computation of connecting
  orbits in dynamical systems}.  \jt{IMA J. Numer. Anal.}  \bvol{10},
  \pg{379--405}.

\bibitem[Bradbury {\em et~al.\/}(2018)Bradbury, Frostig, Hawkins, Johnson,
  Katariya, Leary, Maclaurin, Necula, Paszke, Vander{P}las, Wanderman-{M}ilne
  \& Zhang]{jax2018}
{\sc \au{Bradbury, J.}, \au{Frostig, R.}, \au{Hawkins, P.}, \au{Johnson,
  M.~J.}, \au{Katariya, Y.}, \au{Leary, C.}, \au{Maclaurin, D.}, \au{Necula,
  G.}, \au{Paszke, A.}, \au{Vander{P}las, J.}, \au{Wanderman-{M}ilne, S.} \&
  \au{Zhang, Q.}} \yr{2018} {JAX}: composable transformations of
  {P}ython+{N}um{P}y programs. \url{https://github.com/jax-ml/jax}.

\bibitem[Buzhardt \& Graham(2025)]{arxiv2508}
{\sc \au{Buzhardt, J.} \& \au{Graham, M.~D.}} \yr{2025} Identifying efficient
  routes to laminarization: an optimization approach. arXiv:2508.08519.

\bibitem[Cherubini \& De~Palma(2015)]{cherubini2015}
{\sc \au{Cherubini, S.} \& \au{De~Palma, P.}} \yr{2015}  \at{Minimal-energy
  perturbations rapidly approaching the edge state in {C}ouette flow}.  \jt{J.
  Fluid Mech.}  \bvol{764},  \pg{572--598}.

\bibitem[Cherubini {\em et~al.\/}(2010)Cherubini, De~Palma, Robinet \&
  Bottaro]{cherubini2010}
{\sc \au{Cherubini, S.}, \au{De~Palma, P.}, \au{Robinet, J.-C.} \& \au{Bottaro,
  A.}} \yr{2010}  \at{Rapid path to transition via nonlinear localized optimal
  perturbations in a boundary-layer flow}.  \jt{Phys. Rev. E}  \bvol{82},
  \pg{066302}.

\bibitem[Cherubini {\em et~al.\/}(2011)Cherubini, De~Palma, Robinet \&
  Bottaro]{cherubini2011}
{\sc \au{Cherubini, S.}, \au{De~Palma, P.}, \au{Robinet, J.-C.} \& \au{Bottaro,
  A.}} \yr{2011}  \at{The minimal seed of turbulent transition in the boundary
  layer}.  \jt{J. Fluid Mech.}  \bvol{689},  \pg{221--253}.

\bibitem[Chiang {\em et~al.\/}(1988)Chiang, Hirsch \& Wu]{chiang1988}
{\sc \au{Chiang, H.-D.}, \au{Hirsch, M.~W.} \& \au{Wu, F.~F.}} \yr{1988}
  \at{Stability regions of nonlinear autonomous dynamical systems}.  \jt{IEEE
  Trans. Autom. Control}  \bvol{33},  \pg{16--27}.

\bibitem[Cossu(2005{\natexlab{{\em a\/}}})]{cossu2004}
{\sc \au{Cossu, C.}} \yr{2005{\natexlab{{\em a\/}}}}  \at{Non-linear optimal
  perturbations in subcritical instabilities}.  \bt{In {\em IUTAM Symposium on
  Laminar-Turbulent Transition and Finite Amplitude Solutions\/} (ed.
  \ed{T.~Mullin \& R.~R. Kerswell})},  \st{Fluid Mechanics and its
  Applications},  \vol{vol.~77},  \pg{pp. 251--266}.  \publ{Dordrecht:
  Springer}.

\bibitem[Cossu(2005{\natexlab{{\em b\/}}})]{cossu2005}
{\sc \au{Cossu, C.}} \yr{2005{\natexlab{{\em b\/}}}}  \at{An optimality
  condition on the minimum energy threshold in subcritical instabilities}.
  \jt{C. R. M\'ec.}  \bvol{333},  \pg{331--336}.

\bibitem[Cossu {\em et~al.\/}(2011)Cossu, Brandt, Bagheri \&
  Henningson]{cossu2011}
{\sc \au{Cossu, C.}, \au{Brandt, L.}, \au{Bagheri, S.} \& \au{Henningson,
  D.~S.}} \yr{2011}  \at{Secondary threshold amplitudes for sinuous streak
  breakdown}.  \jt{Phys. Fluids}  \bvol{23},  \pg{074103}.

\bibitem[Duguet {\em et~al.\/}(2013)Duguet, Monokrousos, Brandt \&
  Henningson]{duguet2013}
{\sc \au{Duguet, Y.}, \au{Monokrousos, A.}, \au{Brandt, L.} \& \au{Henningson,
  D.~S.}} \yr{2013}  \at{Minimal transition thresholds in plane {C}ouette
  flow}.  \jt{Phys. Fluids}  \bvol{25},  \pg{084103}.

\bibitem[Duguet {\em et~al.\/}(2008)Duguet, Willis \& Kerswell]{duguet2008}
{\sc \au{Duguet, Y.}, \au{Willis, A.~P.} \& \au{Kerswell, R.~R.}} \yr{2008}
  \at{Transition in pipe flow: the saddle structure on the boundary of
  turbulence}.  \jt{J. Fluid Mech.}  \bvol{613},  \pg{255--274}.

\bibitem[Farano {\em et~al.\/}(2019)Farano, Cherubini, Robinet, De~Palma \&
  Schneider]{farano2019}
{\sc \au{Farano, M.}, \au{Cherubini, S.}, \au{Robinet, J.-C.}, \au{De~Palma,
  P.} \& \au{Schneider, T.~M.}} \yr{2019}  \at{Computing heteroclinic orbits
  using adjoint-based methods}.  \jt{J. Fluid Mech.}  \bvol{858},  \pg{R3}.

\bibitem[Foures {\em et~al.\/}(2013)Foures, Caulfield \& Schmid]{foures2013}
{\sc \au{Foures, D. P.~G.}, \au{Caulfield, C.~P.} \& \au{Schmid, P.~J.}}
  \yr{2013}  \at{Localization of flow structures using $\infty$-norm
  optimization}.  \jt{J. Fluid Mech.}  \bvol{729},  \pg{672--701}.

\bibitem[Frishman \& Grafke(2022)]{frishman2022}
{\sc \au{Frishman, A.} \& \au{Grafke, T.}} \yr{2022}  \at{Dynamical landscape
  of transitional pipe flow}.  \jt{Phys. Rev. E}  \bvol{105},  \pg{045108}.

\bibitem[Giannetti \& Luchini(2007)]{giannetti2007}
{\sc \au{Giannetti, F.} \& \au{Luchini, P.}} \yr{2007}  \at{Structural
  sensitivity of the first instability of the cylinder wake}.  \jt{J. Fluid
  Mech.}  \bvol{581},  \pg{167--197}.

\bibitem[Gibson {\em et~al.\/}(2008)Gibson, Halcrow \&
  Cvitanovi\'{c}]{gibson2008}
{\sc \au{Gibson, J.~F.}, \au{Halcrow, J.} \& \au{Cvitanovi\'{c}, P.}} \yr{2008}
   \at{Visualizing the geometry of state space in plane {C}ouette flow}.
  \jt{J. Fluid Mech.}  \bvol{611},  \pg{107--130}.

\bibitem[Gibson {\em et~al.\/}(2009)Gibson, Halcrow \&
  Cvitanovi\'c]{gibson2009}
{\sc \au{Gibson, J.~F.}, \au{Halcrow, J.} \& \au{Cvitanovi\'c, P.}} \yr{2009}
  \at{Equilibrium and travelling-wave solutions of plane {C}ouette flow}.
  \jt{J. Fluid Mech.}  \bvol{638},  \pg{243--266}.

\bibitem[Guckenheimer \& Holmes(1983)]{guckenheimer1983}
{\sc \au{Guckenheimer, J.} \& \au{Holmes, P.}} \yr{1983} {\em Nonlinear
  Oscillations, Dynamical Systems, and Bifurcations of Vector Fields\/},
  \st{Applied Mathematical Sciences},  \vol{vol.~42}.  \publ{New York:
  Springer}.

\bibitem[Hairer {\em et~al.\/}(2006)Hairer, Lubich \& Wanner]{hairer2006}
{\sc \au{Hairer, E.}, \au{Lubich, C.} \& \au{Wanner, G.}} \yr{2006} {\em
  Geometric Numerical Integration: Structure-Preserving Algorithms for Ordinary
  Differential Equations\/}, 2nd edn.  \publ{Berlin: Springer}.

\bibitem[Haller \& Ponsioen(2016)]{haller2016}
{\sc \au{Haller, G.} \& \au{Ponsioen, S.}} \yr{2016}  \at{Nonlinear normal
  modes and spectral submanifolds: existence, uniqueness and use in model
  reduction}.  \jt{Nonlinear Dyn.}  \bvol{86},  \pg{1493--1534}.

\bibitem[Hirsch {\em et~al.\/}(1977)Hirsch, Pugh \& Shub]{hirsch1977}
{\sc \au{Hirsch, M.~W.}, \au{Pugh, C.~C.} \& \au{Shub, M.}} \yr{1977} {\em
  Invariant Manifolds\/},  \st{Lecture Notes in Mathematics},  \vol{vol. 583}.
  \publ{Berlin: Springer}.

\bibitem[Juniper(2011)]{juniper2011}
{\sc \au{Juniper, M.~P.}} \yr{2011}  \at{Triggering in the horizontal {Rijke}
  tube: non-normality, transient growth and bypass transition}.  \jt{J. Fluid
  Mech.}  \bvol{667},  \pg{272--308}.

\bibitem[Kasz\'as \& Haller(2024)]{kaszas2024}
{\sc \au{Kasz\'as, B.} \& \au{Haller, G.}} \yr{2024}  \at{Capturing the edge of
  chaos as a spectral submanifold in pipe flows}.  \jt{J. Fluid Mech.}
  \bvol{979},  \pg{A48}.

\bibitem[Kawahara(2005)]{kawahara2005}
{\sc \au{Kawahara, G.}} \yr{2005}  \at{Laminarization of minimal plane
  {Couette} flow: going beyond the basin of attraction of turbulence}.
  \jt{Phys. Fluids}  \bvol{17},  \pg{041702}.

\bibitem[Kawahara \& Kida(2001)]{kawahara2001}
{\sc \au{Kawahara, G.} \& \au{Kida, S.}} \yr{2001}  \at{Periodic motion
  embedded in plane {Couette} turbulence: regeneration cycle and burst}.
  \jt{J. Fluid Mech.}  \bvol{449},  \pg{291--300}.

\bibitem[Kawahara {\em et~al.\/}(2012)Kawahara, Uhlmann \& van
  Veen]{kawahara2012}
{\sc \au{Kawahara, G.}, \au{Uhlmann, M.} \& \au{van Veen, L.}} \yr{2012}
  \at{The significance of simple invariant solutions in turbulent flows}.
  \jt{Annu. Rev. Fluid Mech.}  \bvol{44},  \pg{203--225}.

\bibitem[Keller(1968)]{keller1968}
{\sc \au{Keller, H.~B.}} \yr{1968} {\em Numerical Methods for Two-Point
  Boundary-Value Problems\/}.  \publ{Waltham, MA: Blaisdell}.

\bibitem[Kerswell(2018)]{kerswell2018}
{\sc \au{Kerswell, R.~R.}} \yr{2018}  \at{Nonlinear nonmodal stability theory}.
   \jt{Annu. Rev. Fluid Mech.}  \bvol{50},  \pg{319--345}.

\bibitem[Kerswell {\em et~al.\/}(2014)Kerswell, Pringle \&
  Willis]{kerswell2014}
{\sc \au{Kerswell, R.~R.}, \au{Pringle, C. C.~T.} \& \au{Willis, A.~P.}}
  \yr{2014}  \at{An optimization approach for analysing nonlinear stability
  with transition to turbulence in fluids as an exemplar}.  \jt{Rep. Prog.
  Phys.}  \bvol{77},  \pg{085901}.

\bibitem[Kim {\em et~al.\/}(1987)Kim, Moin \& Moser]{kim1987}
{\sc \au{Kim, J.}, \au{Moin, P.} \& \au{Moser, R.}} \yr{1987}  \at{Turbulence
  statistics in fully developed channel flow at low {R}eynolds number}.  \jt{J.
  Fluid Mech.}  \bvol{177},  \pg{133--166}.

\bibitem[Kim \& Moehlis(2008)]{kim2008}
{\sc \au{Kim, L.} \& \au{Moehlis, J.}} \yr{2008}  \at{Characterizing the edge
  of chaos for a shear flow model}.  \jt{Phys. Rev. E}  \bvol{78},
  \pg{036315}.

\bibitem[Krauskopf \& Osinga(2007)]{krauskopf2007}
{\sc \au{Krauskopf, B.} \& \au{Osinga, H.~M.}} \yr{2007}  \at{Computing
  invariant manifolds via the continuation of orbit segments}.  \bt{In {\em
  Numerical Continuation Methods for Dynamical Systems\/} (ed.
  \ed{B.~Krauskopf, H.~M. Osinga \& J.~Gal\'an-Vioque})},  \pg{pp. 117--154}.
  \publ{Dordrecht: Springer}.

\bibitem[Kreilos {\em et~al.\/}(2013)Kreilos, Veble, Schneider \&
  Eckhardt]{kreilos2013}
{\sc \au{Kreilos, T.}, \au{Veble, G.}, \au{Schneider, T.~M.} \& \au{Eckhardt,
  B.}} \yr{2013}  \at{Edge states for the turbulence transition in the
  asymptotic suction boundary layer}.  \jt{J. Fluid Mech.}  \bvol{726},
  \pg{100--122}.

\bibitem[Lai \& T\'el(2011)]{lai2011}
{\sc \au{Lai, Y.-C.} \& \au{T\'el, T.}} \yr{2011} {\em Transient Chaos: Complex
  Dynamics on Finite Time Scales\/},  \st{Applied Mathematical Sciences},
  \vol{vol. 173}.  \publ{New York: Springer}.

\bibitem[Le~Dimet {\em et~al.\/}(2002)Le~Dimet, Navon \& Daescu]{ledimet2002}
{\sc \au{Le~Dimet, F.-X.}, \au{Navon, I.~M.} \& \au{Daescu, D.~N.}} \yr{2002}
  \at{Second-order information in data assimilation}.  \jt{Mon. Weath. Rev.}
  \bvol{130},  \pg{629--648}.

\bibitem[Lecoanet \& Kerswell(2018)]{lecoanet2018}
{\sc \au{Lecoanet, D.} \& \au{Kerswell, R.~R.}} \yr{2018}  \at{Connection
  between nonlinear energy optimization and instantons}.  \jt{Phys. Rev. E}
  \bvol{97},  \pg{012212}.

\bibitem[Luchini \& Bottaro(2014)]{luchini2014}
{\sc \au{Luchini, P.} \& \au{Bottaro, A.}} \yr{2014}  \at{Adjoint equations in
  stability analysis}.  \jt{Annu. Rev. Fluid Mech.}  \bvol{46},  \pg{493--517}.

\bibitem[Marensi {\em et~al.\/}(2019)Marensi, Willis \& Kerswell]{marensi2019}
{\sc \au{Marensi, E.}, \au{Willis, A.~P.} \& \au{Kerswell, R.~R.}} \yr{2019}
  \at{Stabilisation and drag reduction of pipe flows by flattening the base
  profile}.  \jt{J. Fluid Mech.}  \bvol{863},  \pg{850--875}.

\bibitem[Marquet {\em et~al.\/}(2008)Marquet, Sipp \& Jacquin]{marquet2008}
{\sc \au{Marquet, O.}, \au{Sipp, D.} \& \au{Jacquin, L.}} \yr{2008}
  \at{Sensitivity analysis and passive control of cylinder flow}.  \jt{J. Fluid
  Mech.}  \bvol{615},  \pg{221--252}.

\bibitem[Moehlis {\em et~al.\/}(2004)Moehlis, Faisst \& Eckhardt]{moehlis2004}
{\sc \au{Moehlis, J.}, \au{Faisst, H.} \& \au{Eckhardt, B.}} \yr{2004}  \at{A
  low-dimensional model for turbulent shear flows}.  \jt{New J. Phys.}
  \bvol{6},  \pg{56}.

\bibitem[Monokrousos {\em et~al.\/}(2011)Monokrousos, Bottaro, Brandt, Di~Vita
  \& Henningson]{monokrousos2011}
{\sc \au{Monokrousos, A.}, \au{Bottaro, A.}, \au{Brandt, L.}, \au{Di~Vita, A.}
  \& \au{Henningson, D.~S.}} \yr{2011}  \at{Nonequilibrium thermodynamics and
  the optimal path to turbulence in shear flows}.  \jt{Phys. Rev. Lett.}
  \bvol{106},  \pg{134502}.

\bibitem[Nagata(1990)]{nagata1990}
{\sc \au{Nagata, M.}} \yr{1990}  \at{Three-dimensional finite-amplitude
  solutions in plane {C}ouette flow: bifurcation from infinity}.  \jt{J. Fluid
  Mech.}  \bvol{217},  \pg{519--527}.

\bibitem[Nocedal \& Wright(2006)]{nocedal2006}
{\sc \au{Nocedal, J.} \& \au{Wright, S.~J.}} \yr{2006} {\em Numerical
  Optimization\/}, 2nd edn.  \publ{New York: Springer}.

\bibitem[Paige \& Saunders(1975)]{paige1975}
{\sc \au{Paige, C.~C.} \& \au{Saunders, M.~A.}} \yr{1975}  \at{Solution of
  sparse indefinite systems of linear equations}.  \jt{SIAM J. Numer. Anal.}
  \bvol{12},  \pg{617--629}.

\bibitem[Perko(2001)]{perko2001}
{\sc \au{Perko, L.}} \yr{2001} {\em Differential Equations and Dynamical
  Systems\/}, 3rd edn.,  \st{Texts in Applied Mathematics},  \vol{vol.~7}.
  \publ{New York: Springer}.

\bibitem[Pershin {\em et~al.\/}(2022)Pershin, Beaume, Eaves \&
  Tobias]{pershin2022}
{\sc \au{Pershin, A.}, \au{Beaume, C.}, \au{Eaves, T.~S.} \& \au{Tobias,
  S.~M.}} \yr{2022}  \at{Optimizing the control of transition to turbulence
  using a {Bayesian} method}.  \jt{J. Fluid Mech.}  \bvol{941},  \pg{A25}.

\bibitem[Pringle \& Kerswell(2010)]{pringle2010}
{\sc \au{Pringle, C. C.~T.} \& \au{Kerswell, R.~R.}} \yr{2010}  \at{Using
  nonlinear transient growth to construct the minimal seed for shear flow
  turbulence}.  \jt{Phys. Rev. Lett.}  \bvol{105},  \pg{154502}.

\bibitem[Pringle {\em et~al.\/}(2012)Pringle, Willis \& Kerswell]{pringle2012}
{\sc \au{Pringle, C. C.~T.}, \au{Willis, A.~P.} \& \au{Kerswell, R.~R.}}
  \yr{2012}  \at{Minimal seeds for shear flow turbulence: using nonlinear
  transient growth to touch the edge of chaos}.  \jt{J. Fluid Mech.}
  \bvol{702},  \pg{415--443}.

\bibitem[Rabin {\em et~al.\/}(2012)Rabin, Caulfield \& Kerswell]{rabin2012}
{\sc \au{Rabin, S. M.~E.}, \au{Caulfield, C.~P.} \& \au{Kerswell, R.~R.}}
  \yr{2012}  \at{Triggering turbulence efficiently in plane {C}ouette flow}.
  \jt{J. Fluid Mech.}  \bvol{712},  \pg{244--272}.

\bibitem[Rabin {\em et~al.\/}(2014)Rabin, Caulfield \& Kerswell]{rabin2014}
{\sc \au{Rabin, S. M.~E.}, \au{Caulfield, C.~P.} \& \au{Kerswell, R.~R.}}
  \yr{2014}  \at{Designing a more nonlinearly stable laminar flow via boundary
  manipulation}.  \jt{J. Fluid Mech.}  \bvol{738},  \pg{R1}.

\bibitem[S\'anchez \& Net(2010)]{sanchez2010}
{\sc \au{S\'anchez, J.} \& \au{Net, M.}} \yr{2010}  \at{On the multiple
  shooting continuation of periodic orbits by {N}ewton--{K}rylov methods}.
  \jt{Int. J. Bifurcation Chaos}  \bvol{20},  \pg{43--61}.

\bibitem[Schneider {\em et~al.\/}(2007)Schneider, Eckhardt \&
  Yorke]{schneider2007}
{\sc \au{Schneider, T.~M.}, \au{Eckhardt, B.} \& \au{Yorke, J.~A.}} \yr{2007}
  \at{Turbulence transition and the edge of chaos in pipe flow}.  \jt{Phys.
  Rev. Lett.}  \bvol{99},  \pg{034502}.

\bibitem[Schneider {\em et~al.\/}(2008)Schneider, Gibson, Lagha, De~Lillo \&
  Eckhardt]{schneider2008}
{\sc \au{Schneider, T.~M.}, \au{Gibson, J.~F.}, \au{Lagha, M.}, \au{De~Lillo,
  F.} \& \au{Eckhardt, B.}} \yr{2008}  \at{Laminar-turbulent boundary in plane
  {C}ouette flow}.  \jt{Phys. Rev. E}  \bvol{78},  \pg{037301}.

\bibitem[Skufca {\em et~al.\/}(2006)Skufca, Yorke \& Eckhardt]{skufca2006}
{\sc \au{Skufca, J.~D.}, \au{Yorke, J.~A.} \& \au{Eckhardt, B.}} \yr{2006}
  \at{Edge of chaos in a parallel shear flow}.  \jt{Phys. Rev. Lett.}
  \bvol{96},  \pg{174101}.

\bibitem[Spalart {\em et~al.\/}(1991)Spalart, Moser \& Rogers]{spalart1991}
{\sc \au{Spalart, P.~R.}, \au{Moser, R.~D.} \& \au{Rogers, M.~M.}} \yr{1991}
  \at{Spectral methods for the {N}avier--{S}tokes equations with one infinite
  and two periodic directions}.  \jt{J. Comput. Phys.}  \bvol{96},
  \pg{297--324}.

\bibitem[Trefethen {\em et~al.\/}(1993)Trefethen, Trefethen, Reddy \&
  Driscoll]{trefethen1993}
{\sc \au{Trefethen, L.~N.}, \au{Trefethen, A.~E.}, \au{Reddy, S.~C.} \&
  \au{Driscoll, T.~A.}} \yr{1993}  \at{Hydrodynamic stability without
  eigenvalues}.  \jt{Science}  \bvol{261},  \pg{578--584}.

\bibitem[van Veen \& Kawahara(2011)]{vanveen2011}
{\sc \au{van Veen, L.} \& \au{Kawahara, G.}} \yr{2011}  \at{Homoclinic tangle
  on the edge of shear turbulence}.  \jt{Phys. Rev. Lett.}  \bvol{107},
  \pg{114501}.

\bibitem[Vollmer {\em et~al.\/}(2009)Vollmer, Schneider \&
  Eckhardt]{vollmer2009}
{\sc \au{Vollmer, J.}, \au{Schneider, T.~M.} \& \au{Eckhardt, B.}} \yr{2009}
  \at{Basin boundary, edge of chaos and edge state in a two-dimensional model}.
   \jt{New J. Phys.}  \bvol{11},  \pg{013040}.

\bibitem[Waleffe(1997)]{waleffe1997}
{\sc \au{Waleffe, F.}} \yr{1997}  \at{On a self-sustaining process in shear
  flows}.  \jt{Phys. Fluids}  \bvol{9},  \pg{883--900}.

\bibitem[Zammert \& Eckhardt(2014)]{zammert2014}
{\sc \au{Zammert, S.} \& \au{Eckhardt, B.}} \yr{2014}  \at{Periodically
  bursting edge states in plane {P}oiseuille flow}.  \jt{Fluid Dyn. Res.}
  \bvol{46},  \pg{041419}.

\end{thebibliography}

\end{document}